\documentclass{article}
\ifdefined\pdftrailerid\pdftrailerid{}\fi
\usepackage[T1]{fontenc}
\usepackage{microtype,graphicx,booktabs,hyperref}
\usepackage[preprint]{icml2027}
\usepackage{amsmath,amssymb,amsthm}
\newtheorem{thm}{Theorem}
\newtheorem{prop}{Proposition}
\newtheorem{lemma}{Lemma}
\newcommand{\B}{\mathcal B}
\newcommand{\T}{\mathcal T}

\newcommand{\hd}[1]{\par\noindent\textbf{#1}\enspace}
\newcommand{\EE}{\mathbb E}

\newcommand{\ind}{\mathbf 1}
\definecolor{query}{HTML}{00655E}
\definecolor{unread}{HTML}{D5DFE3}
\icmltitlerunning{How Many Rounds Does a Macro-F1 Comparison Need?}
\newcommand{\score}{\mathrm F}
\hypersetup{pdfsubject={Adaptive label requests for model comparison}}
\begin{document}
\urlstyle{same}
\twocolumn[
\icmltitle{How Many Rounds Does a Macro-F1 Comparison Need?}
\begin{icmlauthorlist}
\icmlauthor{Haojun Weng}{}
\quad \icmlauthor{Zijie Chen}{}
\quad \icmlauthor{Qing Yang}{}
\quad \icmlauthor{Qian Yu}{}
\quad \icmlauthor{Yuefu Zhou}{}
\quad \icmlauthor{Zhouting Mo}{}
\\
\icmlauthor{Xuenan Wang}{}
\quad \icmlauthor{Chuan Wu}{}
\quad \icmlauthor{Jin Xia}{}
\quad \icmlauthor{Haobin Pan}{}
\quad \icmlauthor{Hao Fu}{}
\end{icmlauthorlist}
\icmlkeywords{model evaluation, macro-F1, adaptive batching, decision certificates, query complexity}
\vskip 0.3in
]
\makeatletter
\global\icml@noticeprintedtrue
{\let\thefootnote\relax\footnotetext{\hspace*{-\footnotesep}\Notice@String}}
\makeatother
\begin{abstract}
Two classifiers have predicted on a fixed test set. How many rounds of labels suffice to certify the strict macro-F1 winner? We fix the order and bound the number of labels bought beyond the first decisive prefix on every answer path. One adaptive policy minimizes rounds on all paths. Its proof of safety may choose a different hypothetical continuation for each possible response. Requiring a common distribution over continuations costs a sharp worst-case factor of $b/\min\{b,a+1\}$ on long paths, with batch cap $b$ and excess allowance $a$. The exact binary policy takes linear total time. When the number of classes can grow, certifying a specified winner at a given prefix is polynomial for unrestricted labels and coNP-complete for per-row lists. On eight datasets at zero excess, adaptive search used 54 rounds against 72 for local search and 810 for optimal predetermined schedules, all at 1,081 labels. On eight further datasets, single continuations suffice to attain the minimum in all 192 configurations, though online search missed two.
\end{abstract}

\section{Introduction}
Two classifiers disagreed on 23 of 512 human activity records. Even after an evaluator read all 23 disagreement labels, either classifier could still win on macro-F1. A shared error can change the two score denominators by different proportions. In a fixed order with disagreements first, the 134th label finally settled the ranking.

Suppose each request can contain up to 32 consecutive records and the evaluator pays for the whole request. Always asking for 32 would take five rounds and cost 160 labels. What if the evaluator cannot afford to pass the first decisive label, whatever the answers? Given these predictions, \emph{every} position from 15 through 512 could have been the first decisive one. Any schedule fixed in advance must include all these positions as boundaries. It takes at least 120 rounds to reach 134. An adaptive procedure took 14, the fewest possible under this guarantee.

The key decision comes \emph{before} the next request. At position 22, can we already rule out a verdict through position 53? To answer yes, we have to show that every assignment of those 31 labels still leaves room for either model to lose or tie. A single hypothetical continuation that defeats a model for all 31-label answers certifies one side. Allowing the continuation to depend on the answers is stronger. We study the intermediate option of a common weighted average of continuations. The weights serve only as a proof. We make no distributional assumption about the true labels.

\hd{Interaction.}
The earliest possible decision determines the longest safe request. We quantify the cost of requiring a common continuation or mixture. With zero excess, the worst-case ratio approaches the full batch cap. Each extra label of allowance changes this rate until the gap disappears.

\hd{Computation.}
An exact binary policy takes linear time. For multiple classes we give a polynomial algorithm to verify a winner and a polynomial-size linear program for mixtures. Restricting the legal labels of each row can make even winner verification coNP-complete.

\hd{Evidence.}
A short schedule and a matching lower bound distinguish the cost of a weaker proof from the cost of finding one. On the last eight sources, the online procedure missed the minimum in two configurations. Both admit repairs without mixing.

\hd{Related questions.}
Sampling can guide evaluation and model choice \citep{kossen,okanovic}. We seek certainty on the given batch. For binary positive-class F1, \citet{f1} establish ambiguity after reading disagreements. \citet{tdc} group joint predictions at fixed prevalence for balanced accuracy. \citet{kuboyama} studies certificates for additive selective risks. Here the mean of classwise F1 scores couples all classes, and a block can contain unresolved disagreements. We fix the order to separate the cost of interaction from the cost of choosing which items to reveal \citep{kayal}. Work on batching tests in a given order optimizes expected costs \citep{tan}. Parallel query algorithms compare rounds with instance-dependent optima \citep{parallel}. We bound excess labels on every path and minimize rounds on each.
\section{From a verdict to the next request}\label{sec:orders}
Two fixed classifiers $A,B$ have predicted on the same $N$ rows. Each row has one true label in a fixed set of $C\ge2$ classes. For a complete labeling $y$ let $R_i$ be its count of class $i$, $p_i,q_i$ the two prediction counts, and $a_i(y),b_i(y)$ the corresponding numbers of hits. Our score difference is
\[
 g(y)=\frac{2}{C}\sum_i\left(\frac{a_i(y)}{p_i+R_i}
             -\frac{b_i(y)}{q_i+R_i}\right).
\]
We use the mean of classwise F1 scores \citep{opitz}, with $0/0=0$. Every unread row admits every label. An evaluator can certify $B$ precisely when $\max_y g(y)<0$ over all extensions of the observations. Swapping the models tests $A$. A possible tie prevents both strict verdicts.

The query order is chosen from predictions before seeing any labels. Each round buys the next $w$ labels, $1\le w\le b$, before any of them are returned. Let $\tau(y)$ be the first prefix length that forces a strict verdict, or $N$ if no prefix does. All policies must read all $N$ labels to report a tie, even if equality is already certain. We exclude identical predictions, which tie for free. Every policy must finish correctly and pay at most $\tau(y)+a$ on every path, for integers $b\ge1$ and $a\ge0$. The allowance covers the entire evaluation.

\subsection{An optimal adaptive policy}
At an unresolved prefix $p$ of length $k$, define
\[
 T(p)=\min_{y\text{ extending }p}\tau(y).
\]
An early hypothetical decision can limit our next request even if the actual answers will take much longer to settle the comparison.

\begin{thm}[Adaptive boundaries]\label{thm:jump}
For the fixed order, given exact $T$ and verdicts, request through
\[
 Q(p)=\min\{N,k+b,T(p)+a\}
\]
at each unresolved prefix. This minimizes the number of requests simultaneously on every answer path.
\end{thm}
\begin{proof}
Going further exceeds capacity or overpays on a minimizing extension. Reaching $Q(p)$ is safe since $\tau(y)\ge T(p)$ and we check for a verdict before continuing. If still unresolved, we have not yet reached $\tau(y)$. Along any fixed path the set of extensions shrinks, so $T$ and $Q$ are nondecreasing up to the first decision. Inductively, after each round the rule is at least as far along as any permissible policy, clipping both positions at $\tau(y)$. This includes any randomized policy satisfying the guarantee for every seed.
\end{proof}

\hd{Proving a lower bound on rounds.}
Suppose any policy has reached at most $k<\tau$ after some number of rounds on the path under study. Find a hypothetical extension of the first $k$ realized answers that forces a winner by position $m$. A policy still short of $k$ also faces that extension. Its next position, clipped at $\tau$, is at most
\begin{equation}\label{eq:progress}
                 \min\{\tau,k+b,m+a\}.
\end{equation}
Start at zero and iterate, dropping the last term whenever capacity suffices. A different witness can be used at each step. If the recursion first reaches $\tau$ in $s$ steps, every policy needs at least $s$ rounds. This certificate can be constructed after seeing the path.

\subsection{What if all boundaries are fixed in advance?}
A predetermined schedule can inspect both prediction vectors, use unequal widths and stop at a scheduled boundary. Let $\mathcal S$ be the attainable first stops. A schedule with exact verdicts respects the allowance precisely when it hits $[t,\min(t+a,N)]$ for each $t\in\mathcal S$.

\begin{lemma}[Moving a decisive label]\label{lem:mainmove}
If $t\in\mathcal S$ and $u>t$ has the same prediction pair, then $u\in\mathcal S$.
\end{lemma}
\begin{proof}
Take a prefix first forcing one side at $t$ and a completion defeating or tying that side at $t-1$. In this latter completion swap the labels at $t,u$. Through $u-1$ it still witnesses failure of strict victory. Now put the original decisive label at $u$. Swapping back maps every extension to one of the original strict prefix. This also rules out any earlier victory for the opposite side.
\end{proof}

If all positions from the first attainable $m$ onward are attainable, the first boundary crossing $m$ must land by $m+a$. Each subsequent gap is at most $a+1$. At zero excess the activity path therefore needs one request through 15 and another 119 through 134. Appendix~\ref{sec:blind} handles arbitrary attainable sets and caps.
\section{Three ways to exclude an early verdict}\label{sec:game}
At an unresolved prefix, consider buying $w$ more labels, within the cap and the remaining rows. Split the unread items into a \emph{head} of $h=\max(0,w-1-a)$ rows with answers $z$ and a \emph{tail} of $r=N-k-h$ rows with answers $t$. The tail includes at least the last requested row. Buying the block is safe if and only if no head can force a verdict. Indeed, the last forbidden first stop is $k+w-1-a$, and a strict verdict persists. At $h=0$ we already know the prefix is unresolved.

For one orientation write $g(z,t)$ for the gap given the paid answers. To rule out an early strict win by $A$, consider
\begin{align}
 L &= \max_z\min_t g(z,t),           \nonumber\\
 V &= \min_\mu\max_z \EE_{t\sim\mu}g(z,t),\label{eq:guard}\\
 U &= \min_t\max_z g(z,t).          \nonumber
\end{align}
Each test requires a nonpositive value for \emph{both} $g$ and $-g$, with separate choices for each sign. In general $V(-g)\ne -V(g)$. A tie is enough to block a strict win. We have $L\le V\le U$.

\hd{Contingent tails ($L$).}
Every head must admit some tail defeating or tying $A$. This is the exact condition. The two orientations need not use the same tail.

\hd{Mixed tails ($V$).}
Choose one distribution $\mu$ over complete tail labelings before seeing the head. A nonpositive mean for each head implies at least one nonpositive term for that head. The distribution may change after each paid batch. Conditioning its weights on an unchecked answer would give a different proof.

\hd{Single tails ($U$).}
A single tail must work against every head. With the tail fixed, only the $h$ head labels are unknown. The verifier can use the very same optimizer that decides when to stop.

In the activity example a pair of single tails protects the first 14 rows, and one hypothetical sequence of 15 labels forces a verdict. Thus $T(\emptyset)=15$. On the actual answers the next two earliest stops move to 19 and 22. At 22 two tails exclude any verdict through 53, so the evaluator can ask for 32 labels at once.

\subsection{Which loss can a better solver remove?}
Fix a path, cap and allowance. Let $R_L,R_V,R_U$ denote the smallest numbers of requests using the respective proofs at every step. We allow exact verdicts at paid boundaries and complete search within each format. An unsuccessful mixed or single-tail test alone cannot establish that a request would overpay.

\begin{prop}[Optimality within a proof format]\label{prop:format}
For each format, taking the longest provable request at every unresolved prefix minimizes rounds on every path. In particular $R_L\le R_V\le R_U$, and $R_L$ equals the unrestricted minimum.
\end{prop}
\begin{proof}
A shorter request frees some head positions. Fix them arbitrarily and prepend their labels to the old tails. This preserves a single tail or a mixture, and a contingent response can use the fixed labels as part of its head. Hence the set of protected widths is an initial interval.

Now keep the endpoint and advance the paid prefix. While the new answers lie inside the old head, restricting that head to agree with them preserves the proof. Once the paid prefix reaches the end of the old head, the new head is empty. Each orientation then has a blocking completion whenever the new prefix is unresolved. Thus the largest protected endpoint is nondecreasing along the path. Apply the induction in Theorem~\ref{thm:jump}. The inequalities follow from inclusion of the tests and the characterization by $L$.
\end{proof}

For an implementation using only single tails and taking $R$ rounds, the following terms separate the sources of extra rounds. We have
\[
 R-R_L=\underbrace{R-R_U}_{\text{search}}
       +\underbrace{R_U-R_V}_{\text{mixing}}
       +\underbrace{R_V-R_L}_{\text{conditioning}} .
\]
All terms are nonnegative. A finite search can miss a good initial tail, fail to optimize the head tightly enough to verify it, or skip a feasible width. All three affect the first term. To isolate the other terms we need round minima with complete tests. Comparing two heuristics alone cannot do this.

\hd{How to certify zero loss.}
Suppose we have a path of $s$ requests, each certified with a single tail in each direction. At every paid endpoint we must also verify whether a verdict is forced. If a chain of hypothetical early victories in Eq.~\eqref{eq:progress} requires at least $s$ rounds, all three minima equal $s$. This argument does not require solving a game at any prefix. Even if we found the requests after inspecting the answers, they give a valid upper bound. Follow the specified path only while the observed answers agree, switching to exact one-at-a-time checks after any deviation. Such a construction proves attainability without measuring the cost of finding the schedule online.

\subsection{What conditioning is worth}
Robust optimization already gives examples separating pure, randomized and scenario-dependent responses \citep{randrobust,kadapt}. Can these gaps arise from the denominators of two actual confusion matrices, with both signs protected? They can, even in a binary problem with just one unchecked label.

\begin{table}[t]
\caption{An unchecked binary answer indexes the rows. Columns count zeros in the last two labels. Entries are $10^4g$ rounded to two decimals. Each pure tail risks a strict $A$ win, yet averaging the first two protects both rows. A tail with two zeros blocks $B$. Exact counts are in Appendix~\ref{app:mixexamples}.}\label{tab:toy}
\centering\small
\begin{tabular*}{\columnwidth}{@{\extracolsep{\fill}}lrrrr@{}}
\toprule
Head & 0 & 1 & 2 & Mean of 0 and 1\\
\midrule
1 & 3.41 & $-9.85$ & 2.73 & $-3.22$\\
0 & $-9.85$ & 2.73 & 34.19 & $-3.56$\\
\bottomrule
\end{tabular*}
\end{table}

In Table~\ref{tab:toy} a mixture succeeds where no single tail works. Changing only the paid multiplicities gives the opposite limitation. Each head still admits a defeating tail, yet the average over the two heads is positive against every tail. For every mixture, at least one head has positive mean. Neither example involves a tie. This local obstruction can also accumulate across an entire evaluation.

\begin{thm}[The cost of a common distribution]\label{thm:mixgap}
Fix cap $b$ and allowance $a$. Put $\delta=\min\{b,a+1\}$. On every path from the empty prefix,
\[
 R_L\le R_V\le R_U\le\lceil bR_L/\delta\rceil.
\]
The factor $b/\delta$ is sharp on long paths. Even for binary macro-F1 with disagreements first and a strict final winner,
\[
 \lim_{n\to\infty}\ \sup_{R_L\ge n}\frac{R_X}{R_L}
       =\frac{b}{\delta},\qquad X\in\{V,U\}.
\]
Here the supremum ranges over instances and realized paths. All three minima coincide universally exactly when $a\ge b-1$.
\end{thm}

\hd{Proof idea.}
At an unresolved prefix we can buy up to $\delta$ labels with an empty head. Thus $R_U\le\lceil\tau/\delta\rceil$ and $\tau\le bR_L$. To attain the rate, we construct a short initial block of $K$ labels followed by agreements on class 1. Let $y$ count zeros among these agreements. After the first $K$ realized answers, $B$ wins only at one count $s$ and $A$ wins at all others. Every adjacent pair of gaps has positive sum.

For any first $s$ answers in the last block, a contingent tail can reach that count or go beyond it. On a path of zeros the first decision comes after $s+1$ further labels. But averaging over one unknown bit defeats every common distribution, even in a request starting before $K$. Such a request can cover at most $\delta$ critical labels. Taking $K/(s+1)\to0$ gives the matching limit. Appendix~\ref{app:budget} realizes these signs with two confusion matrices and shows why rounding matters on short paths. At cap 32 one constructed path needs 37 contingent versus 1,088 mixed requests at zero excess, and 36 versus 274 at allowance three. For $b=3m+3$, $m\ge8$, another family gives seven versus $b+5$ at zero excess (Appendix~\ref{app:mixrounds}).

\subsection{An exact binary policy}
\begin{thm}[Binary comparison]\label{th:binary}
For binary labels with aggregated counts, testing $L\le0$ or $U\le0$ takes $O(1)$ integer operations, including division, on $O(\log(N+2))$-bit words. The exact adaptive policy can run in $O(N)$ total word operations with $O(1)$ extra words beyond read-only predictions and streamed answers.
\end{thm}

On a disagreement the head can choose $A$'s prediction and the tail $B$'s. For agreements, count the mistakes of each type in each block. Relabel so the predicted zero totals satisfy $p\le q$. Write $e$ for $A$'s error count and $e+\Delta$ for $B$'s. Agreement errors leave $\Delta$ unchanged. At true zero count $R$, put $D_p=(p+R)(2N-p-R)$. When both denominators are positive, the sign of $g$ is that of
\[
       \Delta D_p + (q-p)e(2R+p+q-2N).
\]
For each sign of $\Delta$, moving one type of mistake in a known direction preserves success. The remaining variable enters a quadratic. Its bad integers form an interval, or its worst value over an interval occurs at an endpoint. Clipping and rounding a vertex then suffice. Scanning candidate widths in increasing order charges each successful increment to a purchased label and at most one failure to a round. Appendix~\ref{app:batchbinary} handles both inequalities and absent classes.
\section{Verifying multiclass comparisons}\label{sec:engine}
For multiple classes two choices affect the strength of a proof. One is how many tail labelings to consider. The other is whether two classes are allowed to claim the same head row when bounding the score. We first describe the latter choice, common to endpoint decisions and single-tail verification.

\subsection{One truth per row}
Fix any subset of labels, including a proposed tail if present. Write $u$ for the remaining number of free rows. A type $j$ groups rows with the same prediction pair $(A_j,B_j)$, and $h_j$ is its supply. A table $Z$ assigns $z_{ij}$ such rows to true class $i$. Let $n_i,a_i,b_i$ be known truth counts and known hits, and let $t_i=\sum_jz_{ij}$. The unscaled contribution is
\[
 f_i(z_i)=\frac{a_i+\sum_{j:A_j=i}z_{ij}}{p_i+n_i+t_i}
          -\frac{b_i+\sum_{j:B_j=i}z_{ij}}{q_i+n_i+t_i}.
\]
The exact endpoint $E$ maximizes $(2/C)\sum_i f_i$ over nonnegative integer tables with $\sum_i z_{ij}=h_j$. At fixed $t_i$ this is a transportation problem.

\hd{An inexpensive relaxation.}
Keep $z_{ij}\le h_j$ and $\sum_i t_i=u$, but drop the type equalities. Each class independently takes the best $t_i$ rows at that count. A dynamic program combines the class curves at total $u$. This gives an upper bound $D$ because classes may reuse rows. To discourage a violation, add
\[
                  \sum_j \pi_j\big(h_j-\textstyle\sum_i z_{ij}\big)
\]
inside the overall factor $2/C$. The term vanishes on every genuine labeling. Minimizing the bound over prices gives $H$, with $E\le H\le D$ \citep{geoffrion,guignard}. A verified bound at any price is valid. Strict negativity suffices for a verdict and nonpositivity for blocking one orientation of a proposed batch.

\hd{When does one price always work?}
Suppose contributions are affine at full class counts $R$, with within-class coefficient differences unchanged by further revelations at those counts. For types $j,k$ put $d_i=v_{ij}(R)-v_{ik}(R)$, where $v$ is the coefficient in the unscaled contribution. One price is exact after observing \emph{any subset} with arbitrary answers, at every feasible count vector, precisely when
\[
       \min(d_i,d_l)\le\pi_j-\pi_k\le\max(d_i,d_l)
\]
for each feasible $R$, every pair of distinct present types and every pair of distinct classes with unfilled slots at $R$. Necessity follows by leaving only two rows. For sufficiency, if a class prefers a different row after pricing, the class holding it can make a jointly improving exchange. Appendix~\ref{sec:model} gives a graph test and shows why truth-dependent weights may admit one price along an order yet fail this stronger requirement. State-specific prices may still work. For binary macro-F1 a common price exists, but even an exact optimizer at every fixed tail cannot make a single tail depend on the unknown head. Theorem~\ref{thm:mixgap} applies in precisely this setting.

\subsection{Which comparisons are tractable?}
\hd{Endpoint complexity.}
With explicitly listed rows and classes, unrestricted labels give a polynomial algorithm for $E$. With per-row lists, deciding $E<0$ is coNP-complete for variable $C$, even when every unread row is an agreement with two options including the common prediction (Theorems~\ref{thm:free} and~\ref{thm:lists}).

To maximize $A-B$, a disagreement never needs to be labeled with $B$'s prediction. It can still need a third label, making both classifiers miss. Group rows by $A$'s prediction and route these misses to their true classes. Two matching arguments and exchanges at fixed counts reduce feasibility to a dynamic program with four counters (Appendices~\ref{sec:domain} and~\ref{app:boundary}). The resulting cost is $O(N+C^2(u+1)^5)$ arithmetic and table operations. For fixed $C\ge3$, parametric transportation takes $O_C((u+1)^{C-2})$ operations after aggregation, even with lists (Theorem~\ref{thm:grid}). This is linear for three classes.

\hd{From endpoints to mixtures.}
To compute the mixed value $V$, build one graph of feasible dynamic program paths per block, reversing the model order for the tail. Keeping a best response to each pure opponent alone could discard a useful response to a mixture. The key property is stronger. For each omitted labeling there is a retained path at least as good against \emph{every} opposing labeling. At fixed class totals the exchanges improve hits independently of the opponent. When both hits vary together, the direction of improvement depends only on which model predicts the class more often.

A unit flow on the tail graph represents a mixture. Given the flow, a head arc's expected score needs only the probability of each tail class count and the two probability-weighted hit totals at that count. The worst head is a longest path. Bounding every arc by a difference of node potentials yields one linear program. This uses count-conditioned statistics from metric optimization \citep{demb,wang,apperf} and flow representations of games \citep{duels,blotto}. The dominance argument is specific to the shared labeling.

Proposition~\ref{prop:mixlp} gives size $O(C^2((h+1)^5+(r+1)^5))$ including nonzeros, and an optimal support bound of $\max\{1,3C\min(h,r)\}$. With a one-row head, $C$ tails suffice. For infinitely many $C$, even a one-row tail can require $C-2$ distinct labelings to pass (Appendix~\ref{app:mixsupport}). This bounds the size of a program for $V$. Solving it takes additional work. The complexity of $L$ with variable $C$ remains open here.
\subsection{A controller with verifiable payments}
We can separate the logic of placing requests from the cost of discovering a proof. At a paid prefix, a negative endpoint upper bound proves a strict sign. A legal completion with a nonpositive gap for each orientation proves that neither side has won. In particular one tie suffices for both directions. The latter evidence always permits a request of up to $a+1$ more labels, subject to capacity. No answers from a hypothetical tail enter the next paid prefix.

\begin{figure}[t]
\centering
\setlength{\unitlength}{1pt}
\begin{picture}(228,90)
\small
\put(0,82){\makebox(228,0)[l]{\textbf{After 22 answers}\hfill Cap 32, zero excess}}
\put(1,48){\color{black!14}\rule{62pt}{18pt}}
\put(63,48){\color{query}\rule{92pt}{18pt}}
\put(155,48){\color{unread}\rule{72pt}{18pt}}
\put(1,57){\makebox(62,0){Paid prefix}}
\put(63,57){\makebox(92,0){\color{white}\textbf{31 unknowns}}}
\put(155,57){\makebox(72,0){Tail}}
\put(155,48){\color{black}\linethickness{1pt}\line(0,1){18}}
\footnotesize
\put(1,43){\makebox(0,0)[tl]{1}}
\put(63,43){\makebox(0,0)[t]{22\,$|$\,23}}
\put(155,43){\makebox(0,0)[t]{53\,$|$\,54}}
\put(227,43){\makebox(0,0)[tr]{512}}
\put(63,25){\color{query}\linethickness{0.8pt}\line(1,0){104}}
\put(63,25){\color{query}\line(0,1){5}}
\put(167,25){\color{query}\line(0,1){5}}
\put(115,14){\makebox(0,0){\color{query}\textbf{Request rows 23 through 54}}}
\end{picture}
\caption{The fourth request on the activity path. The first 31 answers must leave the winner unresolved. The last answer in the request can be part of a hypothetical tail because a verdict at 54 would incur no excess. Widths are schematic.}
\label{fig:request}
\end{figure}
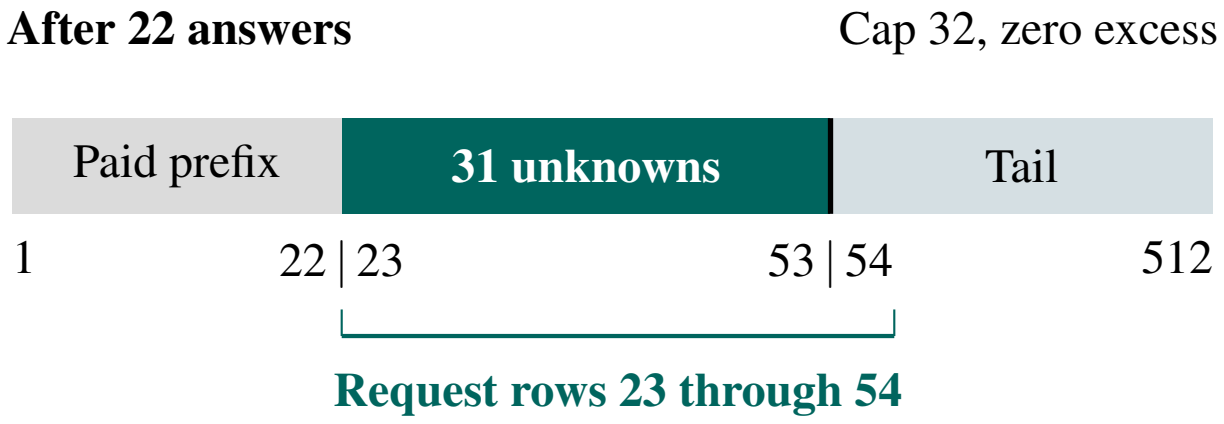

For any longer proposed request the following loop is sufficient. The choice of candidates and the order of trying widths can vary with the compute budget.
\begin{enumerate}
\item At the paid prefix check for a winner or a final tie. If neither is established, require blockers for both signs. Resolve any ambiguity exactly or suspend.
\item Initialize the endpoint at $\min\{N,k+b,k+a+1\}$. For a larger candidate endpoint $e$ split the unknown rows just before $e-a$ (Figure~\ref{fig:request}).
\item For each sign find a tail or a distribution on tails. Maximize the oriented score or its mean over the \emph{same} head labels across all mixture components. Increase the endpoint only if both verified bounds are nonpositive.
\item Buy through the furthest verified endpoint. Append the returned labels and repeat from step 1.
\end{enumerate}
If exact coupled head maximization is too costly, the count relaxation $D$ applies to the mixture. At fixed class count the order of the four hit patterns is common across tails. An $A$-only hit ranks first and a $B$-only hit last. The order of a joint hit and a joint miss depends only on $q_i-p_i$. We can therefore average the local best rewards at \emph{each count} before optimizing the count total. Averaging separate maxima over complete heads could lose the advantage of mixing. For $K$ proposed tails the relaxed game has an LP of size $O(C(h+1)^2+K C(h+1))$ after computing local rewards. Appendix~\ref{app:last} describes the finite search and the extra checks used for numerical proposals.
\section{Where do the round savings come from?}\label{sec:data}
In each online replay the evaluator sees the class set, both prediction vectors and only the answers it has bought. It receives no winner. We bill comparisons separately even when they share rows. Primary multiclass comparisons use 512 rows, cap 32, zero excess and a seeded shuffle with disagreements moved stably to the front. Models are logistic regression (LR), random forest (RF) and five-nearest neighbors (5NN).

\subsection{How much does adapting boundaries buy?}
The endpoint routine checks both signs using feasible completions and verified bounds. A tie completion or opposite outcomes prove the current prefix unresolved. To justify a request, \emph{reuse} tries existing tails. \emph{Local} search also changes individual hypothetical labels. \emph{Full} search further changes the initial tails and the search over widths. All three are finite searches. Even full search can miss a legal width. Without evidence for a single step, the implementation must solve exactly or suspend.

\begin{figure}[t]\centering
\setlength{\unitlength}{1pt}\begin{picture}(224,128)
\footnotesize
\put(20.00,25.84){\makebox(0,0)[r]{34}}
\put(24.00,25.84){\color{black!20}\line(1,0){193.13}}
\put(20.00,45.00){\makebox(0,0)[r]{64}}
\put(24.00,45.00){\color{black!20}\line(1,0){193.13}}
\put(20.00,66.00){\makebox(0,0)[r]{128}}
\put(24.00,66.00){\color{black!20}\line(1,0){193.13}}
\put(20.00,87.00){\makebox(0,0)[r]{256}}
\put(24.00,87.00){\color{black!20}\line(1,0){193.13}}
\put(20.00,108.00){\makebox(0,0)[r]{512}}
\put(24.00,108.00){\color{black!20}\line(1,0){193.13}}
\put(24.00,15.00){\makebox(0,0)[]{0}}
\put(24.00,22.00){\line(0,-1){2}}
\put(42.69,15.00){\makebox(0,0)[]{3}}
\put(42.69,22.00){\line(0,-1){2}}
\put(67.61,15.00){\makebox(0,0)[]{7}}
\put(67.61,22.00){\line(0,-1){2}}
\put(104.99,15.00){\makebox(0,0)[]{13}}
\put(104.99,22.00){\line(0,-1){2}}
\put(142.37,15.00){\makebox(0,0)[]{19}}
\put(142.37,22.00){\line(0,-1){2}}
\put(185.98,15.00){\makebox(0,0)[]{26}}
\put(185.98,22.00){\line(0,-1){2}}
\put(217.13,15.00){\makebox(0,0)[]{31}}
\put(217.13,22.00){\line(0,-1){2}}
\put(119.00,3.00){\makebox(0,0)[]{Allowed extra labels per comparison $a$}}
\put(24.00,122.00){\makebox(0,0)[l]{\textbf{Minimum total requests} (log scale)}}
{\color{black!65}\linethickness{1.05pt}
\qbezier(24.00,107.34)(27.12,97.29)(30.23,87.24)
\qbezier(30.23,87.24)(33.34,81.53)(36.46,75.82)
\qbezier(36.46,75.82)(39.58,71.94)(42.69,68.06)
\qbezier(42.69,68.06)(45.80,65.14)(48.92,62.22)
\qbezier(48.92,62.22)(52.04,59.75)(55.15,57.28)
\qbezier(55.15,57.28)(58.27,55.44)(61.38,53.60)
\qbezier(61.38,53.60)(64.50,51.90)(67.61,50.21)
\qbezier(67.61,50.21)(70.72,48.74)(73.84,47.28)
\qbezier(73.84,47.28)(76.96,46.37)(80.07,45.47)
\qbezier(80.07,45.47)(83.19,44.26)(86.30,43.04)
\qbezier(86.30,43.04)(89.42,42.00)(92.53,40.95)
\qbezier(92.53,40.95)(95.65,40.12)(98.76,39.29)
\qbezier(98.76,39.29)(101.88,38.70)(104.99,38.12)
\qbezier(104.99,38.12)(108.11,37.20)(111.22,36.28)
\qbezier(111.22,36.28)(114.34,35.64)(117.45,34.99)
\qbezier(117.45,34.99)(120.56,34.99)(123.68,34.99)
\qbezier(123.68,34.99)(126.80,33.97)(129.91,32.95)
\qbezier(129.91,32.95)(133.03,32.60)(136.14,32.24)
\qbezier(136.14,32.24)(139.25,32.24)(142.37,32.24)
\qbezier(142.37,32.24)(145.49,31.12)(148.60,29.99)
\qbezier(148.60,29.99)(151.72,29.99)(154.83,29.99)
\qbezier(154.83,29.99)(157.94,29.99)(161.06,29.99)
\qbezier(161.06,29.99)(164.18,29.60)(167.29,29.21)
\qbezier(167.29,29.21)(170.41,28.80)(173.52,28.40)
\qbezier(173.52,28.40)(176.63,27.56)(179.75,26.71)
\qbezier(179.75,26.71)(182.87,26.28)(185.98,25.84)
\qbezier(185.98,25.84)(189.10,25.84)(192.21,25.84)
\qbezier(192.21,25.84)(195.32,25.84)(198.44,25.84)
\qbezier(198.44,25.84)(201.56,25.84)(204.67,25.84)
\qbezier(204.67,25.84)(207.79,25.84)(210.90,25.84)
\qbezier(210.90,25.84)(214.02,25.84)(217.13,25.84)
\put(24.00,107.34){\circle*{3.5}}
\put(42.69,68.06){\circle*{3.5}}
\put(104.99,38.12){\circle*{3.5}}
\put(185.98,25.84){\circle*{3.5}}
}
{\color{query}\linethickness{1.05pt}
\qbezier(24.00,43.04)(27.12,41.45)(30.23,39.85)
\qbezier(30.23,39.85)(33.34,38.38)(36.46,36.91)
\qbezier(36.46,36.91)(39.58,35.28)(42.69,33.65)
\qbezier(42.69,33.65)(45.80,33.30)(48.92,32.95)
\qbezier(48.92,32.95)(52.04,32.60)(55.15,32.24)
\qbezier(55.15,32.24)(58.27,31.50)(61.38,30.76)
\qbezier(61.38,30.76)(64.50,29.58)(67.61,28.40)
\qbezier(67.61,28.40)(70.72,28.40)(73.84,28.40)
\qbezier(73.84,28.40)(76.96,28.40)(80.07,28.40)
\qbezier(80.07,28.40)(83.19,27.98)(86.30,27.57)
\qbezier(86.30,27.57)(89.42,27.57)(92.53,27.57)
\qbezier(92.53,27.57)(95.65,27.14)(98.76,26.71)
\qbezier(98.76,26.71)(101.88,26.28)(104.99,25.84)
\qbezier(104.99,25.84)(108.11,25.84)(111.22,25.84)
\qbezier(111.22,25.84)(114.34,25.84)(117.45,25.84)
\qbezier(117.45,25.84)(120.56,25.84)(123.68,25.84)
\qbezier(123.68,25.84)(126.80,25.84)(129.91,25.84)
\qbezier(129.91,25.84)(133.03,25.84)(136.14,25.84)
\qbezier(136.14,25.84)(139.25,25.84)(142.37,25.84)
\qbezier(142.37,25.84)(145.49,25.84)(148.60,25.84)
\qbezier(148.60,25.84)(151.72,25.84)(154.83,25.84)
\qbezier(154.83,25.84)(157.94,25.84)(161.06,25.84)
\qbezier(161.06,25.84)(164.18,25.84)(167.29,25.84)
\qbezier(167.29,25.84)(170.41,25.84)(173.52,25.84)
\qbezier(173.52,25.84)(176.63,25.84)(179.75,25.84)
\qbezier(179.75,25.84)(182.87,25.84)(185.98,25.84)
\qbezier(185.98,25.84)(189.10,25.84)(192.21,25.84)
\qbezier(192.21,25.84)(195.32,25.84)(198.44,25.84)
\qbezier(198.44,25.84)(201.56,25.84)(204.67,25.84)
\qbezier(204.67,25.84)(207.79,25.84)(210.90,25.84)
\qbezier(210.90,25.84)(214.02,25.84)(217.13,25.84)
\put(24.00,43.04){\circle*{3.5}}
\put(42.69,33.65){\circle*{3.5}}
\put(104.99,25.84){\circle*{3.5}}
\put(185.98,25.84){\circle*{3.5}}
}
\put(102.00,93.00){\color{black!65}\linethickness{1.05pt}\line(1,0){14}}
\put(121.00,93.00){\makebox(0,0)[l]{\textcolor{black!65}{\textbf{Predetermined}}}}
\put(102.00,78.00){\color{query}\linethickness{1.05pt}\line(1,0){14}}
\put(121.00,78.00){\makebox(0,0)[l]{\textcolor{query}{\textbf{Adaptive}}}}
\end{picture}
\caption{Fewest requests on six disagreement-first paths, with up to 32 labels per request. The adaptive policy reaches the floor of 34 requests at allowance 13. Predetermined schedules first reach it at 26. Each marked point and each intervening integer budget has a matching lower bound.}
\label{fig:cost}\end{figure}
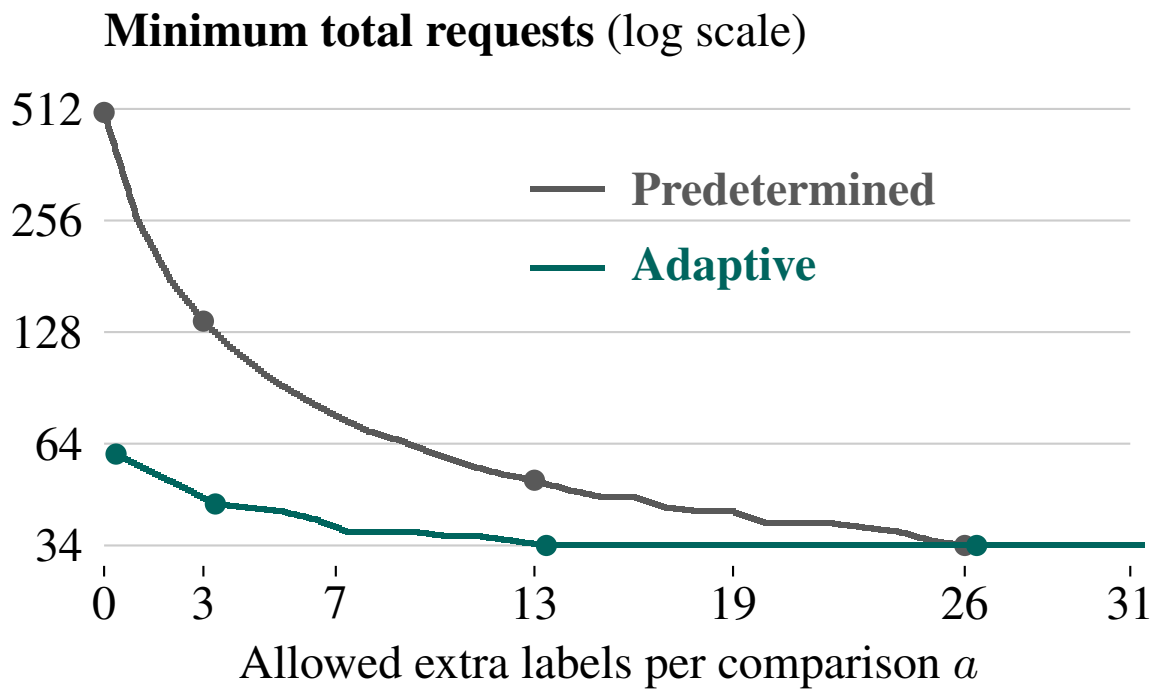

\begin{table}[t]
\caption{Requests at zero excess. Each row fixes predictions, order and payment. Plan is the minimum for predetermined schedules, proved for the first two rows. Dashes denote unreported comparisons. Controls in the last row are retrospective.}\label{tab:sets}
\centering\small
\begin{tabular*}{\columnwidth}{@{\extracolsep{\fill}}lrrrrr@{}}
\toprule
Paths & Labels & Plan & Reuse & Local & Full\\
\midrule
6 original &965&501&---&---&60\\
8 replication &1,081&810&108&72&54\\
48 transfer &8,585&---&769&515&417\\
24 final &2,956&---&340&196&157\\
\bottomrule
\end{tabular*}
\end{table}

On six UCI sources chosen before fitting, full search attained all six LR--RF minima (Table~\ref{tab:sets}). We verified all attainable stops using 82 prefixes and Lemma~\ref{lem:mainmove}. We also bounded the earliest possible decision at each unresolved prefix up to the cap. These retrospective proofs give the tradeoff in Figure~\ref{fig:cost}. Allowing three excess labels per comparison changes 501 versus 60 rounds to 137 versus 44. With no excess requirement, fixed width 32 takes just 34 rounds at 1,088 labels. Simply shuffling the same six comparisons raises the zero-excess adaptive bill to 2,352 labels and 102 rounds. Order matters. We selected the activity example after the replay. Appendix~\ref{sec:exactrounds} reports each path and the proof protocol.

We next tested LR--RF on eight additional sources chosen before acquisition. Full search reached all eight zero-excess minima, beating local search on seven and tying once. ECG5000 and WiFi account for 645 of the 756 rounds saved over predetermined schedules. Removing both leaves 135 predetermined, 33 local and 24 full requests. All eight winners were RF. At allowance three full search took 45 rounds against a minimum of 44. We used the exception, ECG5000, to develop the mixed procedure. In the wider replication grid two of 3,600 runs suspended, both zero-excess controls on one shuffled Obesity path. All completed verdicts passed arithmetic checks (Appendix~\ref{app:replication}).

\hd{Transfer to different models.}
The 48 transfer paths use the original six sources, both pairs involving 5NN and four new permutations. Full search beat local moves on 46 paths, tying twice. On 64 additional disagreement-first paths involving 5NN on the replication sources, full search reduced 950 local requests to 783 at 10,733 labels. These comparisons share records. We consider the time to compute each schedule in Section~\ref{sec:cost}.

\subsection{How often does a stronger proof save a round?}
For binary labels we can remove the search heuristic entirely. We solved the three proof formats on 306 paths from six sources, each at caps 8, 32 and 128. Single, mixed and contingent proofs used 16,847, 16,844 and 16,842 rounds respectively at the same payments. Thus of the five rounds lost to the single-tail restriction, mixing recovered three and conditioning recovered the remaining two. At caps 8 and 32 the schedules always coincided. At 128 mixing changed 17 single-tail schedules but saved one round on only three, all on HTRU2 with LR versus 5NN. Appendix~\ref{app:binarchive} gives the exact game checks. A wider request can leave the next boundary unchanged.

\hd{Testing finite searches on new sources.}
We screened eight further sources against earlier records. Five are observational and three simulated. We fixed the protocol and policy locally before running the comparison. For every model pair we tested full search and two extensions. The single-tail extension attempts larger widths with a bank of candidate completions and the head count relaxation $D$. The mixed extension may combine those same candidates under the same relaxation. Two further arms give each extension the same first-request partition on up to two answers. These arms can condition on part of the head and are separate from the unconditional mixed test.

The primary contrast was mixed versus single on 24 paths. Two seeds, two orderings and allowances zero and three give 192 configurations in all, including the primary 24. The five arms chose identical boundaries throughout. All completed. On the primary paths they each used 157 rounds and 2,956 labels. Summed median times were 7.194, 7.246 and 7.244 seconds for full, single and mixed. Of 555 larger widths tried by the mixed arm across all configurations, 485 failed an initial count check. For the remaining 70 a common adverse count vector ruled out a mixture before weight optimization. This experiment measures no benefit from mixing and gives no timing for the full game LP.

The last row of Table~\ref{tab:sets} is a separate retrospective comparison. Full search improved over local moves on 19 paths and tied on five. The reduction was from 128 to 105 rounds on observational sources and 68 to 52 on simulations. Appendix~\ref{app:last} reports source totals, acquisition and search limits.

\begin{table}[t]
\caption{Retrospective bounds on the final eight sources. Each row sums 48 configurations. A legal single-tail schedule matches each individual lower bound. Online counts apply to each of the five tested policies.}\label{tab:minima}
\centering\small
\begin{tabular*}{\columnwidth}{@{\extracolsep{\fill}}lrrrr@{}}
\toprule
Order & $a$ & Online & Minimum & Attained\\
\midrule
Disagreements first &0&317&317&48\\
Disagreements first &3&248&248&48\\
Shuffled &0&650&648&46\\
Shuffled &3&606&606&48\\
\midrule
Total &&1,821&1,819&190\\
\bottomrule
\end{tabular*}
\end{table}

\subsection{Could better mixtures have helped?}
A finite bank might simply lack useful tails. We therefore asked a stronger question after the replay. Can \emph{any} legal schedule beat the best single-tail schedule on these paths? We bounded progress by Eq.~\eqref{eq:progress} and exhibited single-tail schedules meeting those bounds, allowing exact one-step fallback off each path. All 192 bounds closed (Table~\ref{tab:minima}). Even unlimited mixtures could save no rounds over complete single-tail search on these cases. At allowance three this concerns rounds alone. The two online misses were shuffled RF--5NN comparisons on CBF and Anuran Calls, one round each. We did not credit those repairs to the online methods. In the notation of Proposition~\ref{prop:format}, the full search accumulated two extra rounds from search and zero from either proof restriction.

\section{Two different obstacles to a longer batch}\label{sec:cases}
Two recorded prefixes both require protecting 28 unchecked labels. One exposes the restriction to a single tail. The other exposes the cost of letting classes reuse a row. Both diagnoses are retrospective.

\hd{ECG5000, prefix 238.}
To buy 32 labels at allowance three, the best exact single-tail bound on LR minus RF is $+0.00011889$. No single tail suffices. Two equally weighted tails give an upper bound of $-0.00090820$ even with relaxed head assignments. One tail works for the reverse sign. The two mixture components agree on five rows predicting class 2. They send the other 241 rows to classes 2 and 3 respectively. Depending on the head, a different tail can block LR. This moves the next boundary from 268 to 270. The replay still takes 18 rounds at 500 labels. The tested extension also needed a different first request to reach 17 rounds at 499 labels on this development path (Appendix~\ref{app:ecg}).

\hd{Anuran Calls, prefix 467.}
To buy 29 labels at zero excess, consider RF minus 5NN. Among the 28 head rows are two disagreements, $(2,3)$ and $(3,2)$, and a single $(1,1)$ agreement. At class counts $(0,26,1,1)$, classes 2 and 3 each claim one disagreement. Class 1 would prefer 26 rows avoiding $(1,1)$. This is possible in the relaxation, yet jointly impossible. A common relaxed choice scores positively against \emph{every} tail, defeating every mixture under this relaxation. Enforcing one truth per row lets a single tail certify the step. The relaxed bound stays above $5.95\times10^{-6}$. A price of $-82/10^6$ in full score units on just the $(1,1)$ row recovers the exact maximum of about $-7.49\times10^{-5}$ for that tail (Appendix~\ref{app:frog}).

\section{When is another search worth its cost?}\label{sec:cost}
A schedule that saves rounds can take longer to compute. Let $c$ denote the cost of one label and $d$ the cost of one round, expressed in seconds of equivalent delay. For a serial service with no overlap and additive costs, compare
\[
           \text{compute time}+c\,\text{labels}+d\,\text{rounds}.
\]
A request incurs the same fixed delay whether it contains one label or 32. We measured only the compute time and the two counts. We use hypothetical values for $c,d$ to identify decisions that would change with the service.

\begin{table}[t]
\caption{Eight replication paths, LR versus RF. Compute time sums within-path medians over three serial runs. The last three methods check their winners but impose no limit on excess. The predicted plan and width use 109 earlier comparisons and a planning cost of one label per request (Appendix~\ref{sec:transfer}).}\label{tab:cost8}
\centering\small
\begin{tabular*}{\columnwidth}{@{\extracolsep{\fill}}lrrrr@{}}
\toprule
Policy & $a$ & Labels & Rounds & Seconds\\
\midrule
Reuse &0&1,081&108&0.109\\
Local &0&1,081&72&1.100\\
Full &0&1,081&54&1.243\\
Full &3&1,097&45&0.820\\
\midrule
Predicted width &---&1,145&70&0.019\\
Predicted plan &---&1,141&49&0.026\\
Fixed 32 &---&1,248&39&0.012\\
\bottomrule
\end{tabular*}
\end{table}

\hd{With a hard zero-excess constraint.}
On the eight replication paths (Table~\ref{tab:cost8}) label costs cancel. Full search took 1.134 additional compute seconds over reuse and saved 54 rounds. Their crossover is about 21 ms per request. Local search never minimizes the cost among these three on this set. On the 48 transfer paths, reuse, local and full search used 0.777, 5.083 and 7.668 seconds. Here local search minimizes cost between about 17 and 26 ms per request. At 20 ms, for example, the three times excluding label cost are 16.16, 15.38 and 16.01 seconds. The choice depends on the comparison set and hardware.

\hd{If excess labels are acceptable.}
On the replication paths, the predicted nonuniform plan took five fewer requests and about 1.22 fewer compute seconds than full search at zero excess. It bought 60 additional labels. If the evaluator prices a request at one second, the latter policy beats this plan once a label costs more than about 0.104 seconds. Even then, an allowance of three may be attractive. Relative to full search at zero excess it trades 16 extra labels for nine fewer requests and a lower compute cost. These are pairwise comparisons under stated prices. They give no estimate of real annotation latency.

\hd{Which part of the solver matters?}
The endpoint and block tests use the same objective, but a stronger endpoint routine cannot move the first mathematically decisive label. On all 144 transfer paths we found a pair-price certificate at the first strict stop, 136 of them using independent classes or a scalar price alone. This was a retrospective check. In contrast, bounding a head can affect whether the evaluator reaches that stop in one request or several. The Anuran Calls repair in Section~\ref{sec:cases} changes a head bound even when the final verdict and bill remain fixed.
\section{Scope and conclusion}
The first possible verdict determines the next safe batch. Each additional label of allowance raises the width that needs no lookahead, up to the cap. This gives the sharp long-path penalty for requiring common tails. On the last eight sources the entire measured shortfall came from search. A perfect mixture solver could not improve the optimal single-tail round counts.

The guarantees assume fixed predictions, accurate labels and irreversible purchases. Our correlated replays do not estimate how often these effects occur in deployment. We do not optimize query order, allow cancellations or model labels shared across comparisons. If one cannot tolerate excess labels, the strongest practical alternative depends on both waiting time and the cost of verifying the next request. If excess is inexpensive, fixed widths remain a serious competitor.
\label{mainend}
\section*{Impact Statement}
Early stopping can reduce repeated requests for labels. It can also leave subgroup performance unresolved. A certain winner on a fixed batch need not be safe for deployment. A wrong reference label or a wrongly excluded legal answer can invalidate a certificate.

\section*{AI Disclosure Statement}
Codex contributed to problem formulation, literature searches, mathematical derivations, proof checks, software, experiments, quantitative analysis and manuscript preparation. Claude reviewed earlier derivations and an earlier draft. Claude has not reviewed the current dynamic programs, the mixed-completion results, the new experiments or this manuscript. Separate Codex checks tested derivations against exact confusion counts, enumerated small instances and replayed archived decisions. The authors reviewed the research and manuscript and take responsibility for the contents.

\clearpage
\appendix
\onecolumn
\section{What can a distribution over tails certify?}
\label{app:mixproof}

Fix a prefix and divide the unread rows into a head of length $h$ and a tail of length $r$. With no excess allowed, a request of width $w$ has $h=w-1$. The tail includes the last requested row. Write $g(z,t)$ for the completed macro-F1 of $A$ minus that of $B$ under head labels $z$ and tail labels $t$. Each unread row admits every class. Recall the three values for this orientation,
\[
 L=\max_z\min_t g(z,t),\qquad
 V=\min_\mu\max_z \EE_{t\sim\mu}g(z,t),\qquad
 U=\min_t\max_z g(z,t).
\]
Here $U$ denotes the single-tail value. We require a nonpositive value for each of $g$ and $-g$, allowing separate choices for the two signs. A distribution $\mu$ may depend on the paid prefix but must work for the entire head. Its support can include every tail. The order $L\le V\le U$ follows by taking a minimum before an average for each $z$, then observing that point masses are feasible.

\subsection{Strict inclusions with one unchecked answer}
\label{app:mixexamples}

Consider the four observed triples $(A,B,\text{truth})=(1,0,1),(1,0,0),(0,0,0),(1,1,1)$ with the multiplicities below. Three unread rows all have predictions $(1,1)$. Take $h=1$ and $r=2$. If $c_j$ is the completed gap when exactly $j$ of the three truths are zero, then the two rows of the payoff matrix are $(c_0,c_1,c_2)$ and $(c_1,c_2,c_3)$. Columns count zeros in the tail.
\begin{center}
\begin{tabular}{@{}lrrrr@{}}
\toprule
Observed multiplicities & $c_0$ & $c_1$ & $c_2$ & $c_3$\\
\midrule
$(16,6,1,16)$ & $7/20520$ & $-364/369675$ & $21/76960$ & $140/40953$\\
$(9,5,2,9)$ & $112/107019$ & $-7/11040$ & $112/76725$ & $14/2145$\\
\bottomrule
\end{tabular}
\end{center}
Every column has a positive entry, and the last column is positive on both rows, so it suffices for the reverse orientation. In the first example a uniform mixture of the first two columns is negative on both rows. Thus $V<0<U$. In the second, each row has a negative entry, but averaging the two rows gives a positive number in every column. Every mixture of columns must therefore have a row with positive mean, giving $L<0<V$. No completion in either example gives a tie.

\subsection{Seven requests versus a growing number at zero excess}
\label{app:mixrounds}

\begin{prop}\label{prop:seven}
For each $m\ge8$ there is a binary disagreement-first path from the empty prefix with $N=35m+7$, $b=3m+3$, $a=0$ and $(R_L,R_V,R_U)=(7,b+5,b+5)$.
\end{prop}
\begin{proof}
Take an integer $m\ge8$, let $N=35m+7$ and put
\[
 d=14m,\qquad p=3m+1,\qquad R=18m+6,\qquad s=3m+2,\qquad b=s+1.
\]
In order, the prediction pairs consist of $d$ copies of $(1,0)$, $p$ copies of $(0,0)$, then $R$ copies of $(1,1)$. On the realized path the disagreement answers are $0^{3m}1^{9m}0^{2m}$, followed by zeros on all agreements.

Let $H$ count disagreement answers equal to zero. Let $x,y$ count errors on the $(0,0)$ and $(1,1)$ rows respectively. The true zero count is $p+H-x+y$, and the models predict $p$ and $p+d$ zeros. Their error counts are $e=H+x+y$ and $e+d-2H$. Setting $u=2p+H-x+y$ gives
\[
 g=\frac{N S}{u(2N-u)(u+d)(2N-u-d)},\qquad
 S=(d-2H)u(2N-u)+de(2u+d-2N).
\]
Both models predict both classes, so the denominator is positive.

\hd{Reaching the last block.}
Make five requests of sizes $3m,3m,3m,3m,2m$. For the first, assign exactly $3m$ zeros to the disagreements after the request and ones to the rest. For each subsequent request, given the realized earlier answers, assign ones to all later disagreements. Even allowing the entire current request to vary, these choices ensure $3m\le H\le6m$.

With $x=p,y=0$ we have $S=-m(6m+1)(104m+64)<0$ at $H=3m$. With $x=0,y=R$, both terms in $S$ are positive at $H=6m$ since $2u+d-2N=4m+2$. Increasing $H$ weakly decreases $g$ as each changed answer switches a hit from $A$ to $B$. These fixed completions work throughout the interval. In particular we can fix the last answer of each request to obtain a tail for each orientation.

Now $H=5m$. At $y=s$, substitution gives $S=-8m-m(784m+164)x-32mx^2<0$. At $y=R$, $S$ is concave in $x$, positive at zero and equal to $m(26m+7)(120m+28)>0$ at $x=p$. Thus we can request either $p$ or $p+1$ labels next, using a single tail in each direction.

\hd{Seven requests suffice with contingent tails.}
After $d+p$ realized answers, $x=0$. Write $v=y-s$. The gap becomes
\[
 g_v=\frac{4mN(6v^2-v-2)}{D(v)},\qquad
 D(v)=(14m+4+v)(56m+10-v)(28m+4+v)(42m+10-v).
\]
Among integers $-s\le v\le R-s$, only $v=0$ gives a $B$ win. All other values give an $A$ win. Whatever the first $s$ answers in this block, their zero count is at most $s$ and $R-s>s$ rows remain. We can extend them to $y=s$ or $y>s$. Hence a seventh request of $s+1$ after a sixth of $p$ is safe. It receives $s+1$ zeros and forces $A$ for the first time. Thus $\tau=d+p+s+1=20m+4$. Capacity alone requires $\lceil\tau/b\rceil=7$ requests.

\hd{Why even an arbitrary distribution costs more.}
Every adjacent pair $g_v,g_{v+1}$ has positive sum. Only pairs touching zero need checking. The numerator factors at $v=-1,0,1$ are $5,-2,3$. At zero, $u$ and $u+d$ are both below $N$, so $D(-1)<D(0)$. Also $D(1)/D(0)\le(19/18)(33/32)<3/2$.

Averaging over the two answers of a single unchecked row in the last block now gives a strictly positive gap for each assignment of the other rows, provided the first $d+p$ answers are the realized ones. Averaging further over any common distribution of tails leaves a positive mean. At least one of the two head choices must then defeat that distribution. This also forbids a request starting earlier from jumping past position $d+p+1$. In such a head fix all intervening answers through $d+p$ to the realized ones and vary only the next answer.

Consequently $d+p+1$ must be a paid endpoint. Each of the next $s$ labels requires its own request. This costs at least $\lceil(d+p+1)/b\rceil+s=6+s=b+5$ rounds. The first five requests above, a sixth of $p+1$ and $s$ singletons attain this bound even with one tail per sign. At an unresolved singleton the head is empty and a blocker exists on each side. Both schedules extend to policies valid on every path by testing the verdict at paid endpoints and switching to exact singleton requests if any answers depart from the designated path.
\end{proof}

\subsection{A sharp rate for every cap and allowance}
\label{app:budget}
\begin{proof}[Proof of Theorem~\ref{thm:mixgap}]
Let $\delta=\min\{b,a+1\}$. At any unresolved prefix both signs have blockers. A request for $\delta$ labels, clipped to the remaining length, has empty head. Iterating gives
\[
 R_U\le\lceil\tau/\delta\rceil\le\lceil b R_L/\delta\rceil.
\]
This bound holds for any score under the same stopping rule. Dividing by $R_L\ge n$ gives the upper bound $b/\delta+1/n$. If $\delta=b$, the three minima are equal on every path. The upper bound for a fixed realized path can also be attained or improved while paying exactly $\tau$ by clipping the last request there and switching to exact singleton checks off that path. This last argument chooses a policy separately for each path.

\hd{A critical interval.}
Consider the same three successive prediction pairs as in Proposition~\ref{prop:seven}, with multiplicities $d,p,R$. Write $K=d+p$. Fix a realized prefix of length $K$ and let $g_y$ be the gap when $y$ of the final $R$ labels are zero. Suppose $R>2s$ for an integer $s>0$ and
\begin{equation}\label{eq:isolated}
 g_s<0,\qquad g_y>0\ (y\ne s),\qquad
 g_y+g_{y+1}>0\quad(0\le y<R).
\end{equation}
Take the remaining realized answers all zero and put $q=s+1$. Every labeling of the first $s$ rows of this block can be extended to $s$ or more than $s$ zeros. The first $q$ realized zeros force $A$, so $\tau=K+q$. This also rules out an earlier verdict anywhere in the first $K$ rows. Buying those $K$ answers singly and then dividing the next $q$ into requests of length at most $b$ gives
\[
 \lceil(K+q)/b\rceil\le R_L\le K+\lceil q/b\rceil .
\]
Indeed, each head ends by position $K+s$. After any deviation from this path we check for a verdict and use exact singletons if unresolved.

No mixed proof can have a head containing a position in $[K+1,K+q]$. Fix all other head answers to their realized values and average that one bit uniformly. For each tail the two scores are adjacent in~\eqref{eq:isolated}, hence have positive mean. Averaging over any common distribution leaves a positive mean, so it fails for at least one head. This argument also applies to a request starting before $K$. Only the last $\min\{w,a+1\}\le\delta$ entries of a request lie outside its head. Before the first request touching the interval there are at least $\lfloor K/b\rfloor$ completed rounds by capacity. Thus
\[
 R_U\ge R_V\ge \lfloor K/b\rfloor+\lceil q/\delta\rceil.
\]
It suffices to realize~\eqref{eq:isolated} with $K=o(q)$ and $q\to\infty$.

\hd{Realizing the interval without ties.}
For integer $m\ge1$ let
\[
 j=8m-3,\quad t=(j^2-1)/8,\quad p=(t-1)/2,\quad d=2t+j,\quad
 N=d(dt-1)/2-1,\quad R=N-d-p .
\]
Both $t$ and $d$ are odd. Put $\ell=(d-1)t-(d+1)/2$ and $s=\ell-t$. Here $t\ge3$ and $d\ge2j+1\ge11$. Thus $\ell\ge(5d-7)/2\ge2d$, $s>0$, and
$R=d^2t/2-3d/2-1-p>(d/2-1)dt>4dt$.
In particular $R>2s$ and $\ell+d<N$.

Take one zero followed by $d-1$ ones on disagreements, then $p$ zeros. In the notation of Proposition~\ref{prop:seven}, $H=1,x=0$, $u=t+y$ and $e=u-2p$. For $v=y-s$, $u=\ell+v$, the score difference is $NS/D(u)$ where
\begin{align*}
 D(u)&=u(2N-u)(u+d)(2N-u-d),\\
 S&=(d+2)u^2+(d^2-4pd-4N)u+2pd(2N-d)\\
  &=(d+2)v^2+(2j+2-d)v-j-1.
\end{align*}
At $v=-1,0,1$ the last expression gives $2d-3j-1\ge j+1$, $-j-1$ and $j+3$. Convexity gives strict positivity at all other integers. The two pairs touching zero satisfy the last condition of~\eqref{eq:isolated} since $D(\ell-1)<D(\ell)$ and
\[
 \frac{D(\ell+1)}{D(\ell)}<
 (1+1/\ell)^2<1+3/\ell<1+2/(j+1).
\]
Thus no extension of the specified $K$ answers ties. As $m$ grows, $K=\Theta(m^2)$, $q=\Theta(m^4)$. For every fixed $a,b$, the displayed round bounds give $R_L\to\infty$ and $R_V/R_L,R_U/R_L\to b/\delta$. This proves sharpness and shows that a universal equality of minima requires $\delta=b$.
\end{proof}

\hd{Finite paths can exceed the limiting factor.}
For $m=1$ we have $N=175,K=12,s=21,\tau=34$. Take $b=17$, $a=15$. Two requests of width 17 each protect a single bit. Either first answer permits exactly one disagreement zero, and either answer at position 18 still permits $y=21$ or $22$. Thus $R_L=2$. A two-request schedule must use both full widths, but the second head is ruled out for mixtures by the adjacent sums in~\eqref{eq:isolated}. Widths $16,16,2$ have empty heads, so $R_V=R_U=3$. The ratio $3/2$ exceeds $17/16$. In contrast, if $\delta$ divides $b$, the unrounded factor $b/\delta$ is already a universal upper bound.

\hd{An exact finite example at cap 32.}
At $m=2$ we have $d=55$, $p=10$, $N=31{,}734$, $K=65$, $q=1{,}086$ and $\tau=1{,}151$. For every integer $a\ge0$ at $b=32$,
\[
 R_L=36+\ind\{a\le 2\},\qquad
 R_V=R_U=2+\lceil 1086/\delta\rceil .
\]
\begin{center}
\begin{tabular}{@{}lrrrrrr@{}}
\toprule
Excess allowance $a$ & 0 & 1 & 3 & 7 & 15 & 31\\
\midrule
Contingent $R_L$ &37&37&36&36&36&36\\
Mixed $R_V$ and single $R_U$ &1,088&545&274&138&70&36\\
\bottomrule
\end{tabular}
\end{center}
Here are direct certificates. Write $S(H,x,y)$ for the numerator factor in Proposition~\ref{prop:seven}. Substituting $x=0,\ldots,10$ gives
\[
 \begin{array}{c|rrr}
 (H,y)&(28,0)&(28,R)&(1,s)\\ \hline
 \max_x S &-100552340&-970436432&-14
 \end{array}
 \qquad
 \begin{array}{c|rr}
 (H,y)&(27,R)&(1,R-s)\\ \hline
 \min_x S &1005302142&49564022380
 \end{array}
\]
For $H=28$, convexity in $y$ and the two endpoint bounds force a $B$ win. Increasing $H$ can only decrease the gap. Thus a hypothetical first 28 zeros limit the first width to $w_1=\min(32,28+a)$. Take this width, followed by $w_2=27$ at $a=0$ and $32$ otherwise. In the first head at most 27 disagreements are exposed. For the second, including the paid zero, at most 27 disagreement zeros are possible. To block $A$, fix one remaining disagreement zero if none is paid yet and use $y=s$. To block $B$, set all remaining disagreements to one and take $y=R$. The inequalities hold for all $x$, so these are single tails, one per sign.

After these requests, 55 to 64 rows are paid and $H=1$. With contingent tails, divide the remaining rows through $\tau$ into blocks of at most 32. Any head exposes at most $s$ final-block rows in total, so we can reach $y=s$ or $R-s$. This takes $2+\lceil(\tau-w_1-w_2)/32\rceil$ rounds overall, matching $1+\lceil(\tau-w_1)/32\rceil$. For single tails and $a\le30$ the third request can reach $K+\delta$ within the cap. Its head ends at $K$, so $y=s$ and $y=R$ suffice. Finish with widths at most $\delta$ to attain the mixed lower bound. At $a\ge31$ every head is empty.

This example varies the proof at a fixed order. Figure~\ref{fig:cost} varies the schedule's ability to react to paid answers, a different restriction.

\subsection{A polynomial linear program for the mixed test}
\label{app:mixlp}

\begin{prop}\label{prop:mixlp}
With unrestricted labels, $V$ has a rational linear program of size
$O(C^2((h+1)^5+(r+1)^5))$, counting rows, variables and nonzero coefficients. It can be solved exactly in polynomial bit time for explicitly listed rows and classes. Both players have optimal distributions supported on at most $\max\{1,3C\min(h,r)\}$ labelings.
\end{prop}

\begin{proof}
\hd{Graphs of feasible actions.}
Build one directed acyclic graph for each block, using both programs of Appendix~\ref{app:boundary}. Orient the head to maximize $A-B$ and the tail to maximize $B-A$. In each graph use only that block's rows for supplies, but use the entire batch for prediction counts. Add a common source branching to the different programs and guesses, and connect all accepted terminal states to a common sink. An arc appends one class option. Keep every transition into each counter state, including parallel arcs for different options, and trim arcs outside accepted paths. Each path recovers a legal labeling by Lemma~\ref{lem:boundary-flow}. For a block of length $u$, the transition count in Appendix~\ref{app:boundary} gives $O(C^2(u+1)^5)$ arcs.

\hd{Pointwise dominance.}
An optimal response to each fixed opponent would be insufficient here. We show that every omitted action has a retained replacement that weakly improves the player's oriented payoff against \emph{all} opposing labelings simultaneously.

Remove second-only hits on disagreements and put joint hits in canonical form as in Appendix~\ref{app:boundary}. These changes improve the oriented gap weakly for every opponent. Among canonical actions dominating the given action, maximize the sum of the oriented payoffs over all opposing labelings, then minimize the neutral count $K$. This choice serves only to prove existence. Every improving exchange in Lemma~\ref{lem:mixed} preserves truth counts, adds first-model hits and leaves second-model hits unchanged. It therefore improves the oriented gap strictly for each opponent. If needed, restore canonical form after the exchange. The same contradiction proves that a mixed class forces the target conditions in Eq.~\eqref{eq:target}.

If the target program does not cover the chosen action, the pivot proof applies. At fixed local truth count $m$, the slope in neutral departures $s_i$ on a nonsingleton interval is
\[
 \frac{2}{C}\,
 \frac{p_i-q_i}{(p_i+n_i+m+j)(q_i+n_i+m+j)},
\]
where $j$ is the opposing truth count in this class and prediction counts are in the player's orientation. Both denominators are positive because the interval requires an agreement. The sign is independent of $j$. The feasible endpoint moves of Appendix~\ref{app:boundary} thus improve every payoff or reduce $K$ at equality. Consequently the chosen action has a retained path. Applying the replacements to both players preserves the game value.

\hd{Flow and potentials.}
Return to the original model order. Put a nonnegative unit flow on the tail graph. For arcs assigning class $i$ count $j$, let $\eta_{ij}$ be their total flow and $\alpha_{ij},\beta_{ij}$ their flow-weighted sums of $A,B$ hits. A head arc assigning count $m$ and hits $x,y$ in this class contributes
\[
 \frac{2}{C}\sum_{j=0}^{r}
 \left[
 \frac{(a_i+x)\eta_{ij}+\alpha_{ij}}{p_i+n_i+m+j}
 -
 \frac{(b_i+y)\eta_{ij}+\beta_{ij}}{q_i+n_i+m+j}
 \right].
\]
Here $n_i,a_i,b_i$ are paid truth and hit counts, and a fraction with zero denominator contributes zero. For each $(i,m)$ store the three coefficients of $1,x,y$ as linear functions of the flow summaries. This uses $O(C(h+1)(r+1))$ nonzeros in addition to the linear-sized flow and arc equations.

Give the head graph free node potentials with source potential zero. Across each arc require an increase at least its expected contribution, with zero on connectors. Minimize the sink potential. For fixed flow the smallest attainable value is the longest path score, attained by longest path distances. Unit flows are mixtures of paths, and each path has a legal realization. Thus varying the flow yields precisely $V$. Coefficients have $O(\log(N+2)+\log(C+2))$ bits. Rational linear programming followed by flow decomposition gives the bit bound.

\hd{Small supports.}
A pure action has a vector with three entries per class and count, the count indicator and the two hit counts times that indicator. Omit the two necessarily zero hits at count zero. The payoff is bilinear in the two vectors. For the shorter block of length $u>0$, the $C(3u+1)$ coordinates satisfy $C-1$ independent equalities of class masses. The total count equals $u$ times one class mass, giving another independent homogeneous equality. Thus the linear span has dimension at most $3Cu$. Fixing one class mass at one reduces the affine dimension to at most $3Cu-1$. Carath\'eodory's theorem represents the shorter player's optimal mean with at most $3Cu$ actions.

For the other player consider payoff vectors evaluated against all shorter-block actions. They lie in the column space of the matrix whose rows are the shorter-block vectors. That space contains the constant-one vector by summing the indicators of one class. Expectation under an optimal shorter-block strategy is therefore a nonzero functional on it, even when $V=0$. In equilibrium every action in the other player's support gives the same expectation, so these payoff vectors lie in an affine space of dimension at most $3Cu-1$. A second application of Carath\'eodory preserves the payoff vector with at most $3Cu$ actions. If either block is empty, pure optimal actions suffice.
\end{proof}

\hd{A prescribed pool of tails.}
For $k$ proposed tails, simplex weights replace the tail flow. One can further relax the head by allowing each class to select its own rows subject only to a total count $h$. At a fixed class count, the four hit patterns have a common order across tails. An $A$-only hit ranks first and a $B$-only hit last. A joint hit outranks a miss exactly when $q_i>p_i$, with equality giving a tie. Thus the best local reward under a mixture is the same mixture of the local best rewards. A path through the classes accumulating the count to $h$ gives the relaxed response. Sharing rewards across arcs gives size $O(C(h+1)^2+kC(h+1))$ after local scores have been computed. A nonpositive optimum certifies the orientation. A positive optimum may reflect the limited pool or the extra head choices allowed by the relaxation.

\subsection{A single unchecked row can require nearly \texorpdfstring{$C$}{C} tails}
\label{app:mixsupport}

\begin{thm}\label{thm:mixsupport}
For $h=1$ there exists an optimal distribution on at most $C$ tails. For infinitely many $C$, a realizable instance with $h=r=1$ passes both mixed tests and requires at least $C-2$ tails for one orientation even to attain a nonpositive bound. That many suffice.
\end{thm}
\begin{proof}
For the upper bound use the finite matrix game directly. At an optimal vertex with $s$ positive tail weights, the $s$ weights and the value variable require at least $s$ tight head inequalities in addition to normalization. There are only $C$ head answers.

\hd{A realizable prefix.}
Take $q=8000+9000\ell$ for a sufficiently large nonnegative integer $\ell$, put $K=q/5$, and use $K$ active classes and two auxiliaries $x,y$. The free prediction pairs are $(x,x)$ for the head and $(y,y)$ for the tail. Define
\[
 X=(q+1)(q+4),\qquad Y=q(q+5)=X-4,\qquad
 d=Y/5-4K,\qquad N=Y+3+Kq/2.
\]
Set $P_i=p_i+n_i$ and $Q_i=q_i+n_i$, using the full prediction counts and paid truth counts. Take the following counts and paid hits.
\begin{center}\small
\renewcommand{\arraystretch}{1.15}
\begin{tabular}{@{}lccccc@{}}
\toprule
Class & $P_i$ & $Q_i$ & $a_i$ & $b_i$ & $n_i$\\
\midrule
Each active & $q+4$ & $q$ & $q/8+1$ & $q/8$ & $27q/40$\\
$x$ & $X+d$ & $X$ & $7(X+d)/18$ & $7X/18+K(q+1)/2-3q/4+1$ & $101Y/200$\\
$y$ & $4Y/5$ & $Y$ & $42Y/125$ & $21Y/50+3q/4-1$ & $Y+1-101Y/200-7Kq/40$\\
\bottomrule
\end{tabular}
\end{center}
All entries are integers since $1000\mid q$, $9\mid(q+1)$ and $d=q(q+1)/5$. The $P,Q,n$ columns sum to $2N-2,2N-2,N-2$, respectively.

Let $e_i=1$ on the auxiliaries and zero elsewhere. After fixing the diagonal of $A$'s paid confusion matrix, the off-diagonal margins are $R_i=n_i-a_i$ and $S_i=P_i-n_i-e_i-a_i$ with common total $M=N-2-\sum_i a_i$. Use $Q,b$ in place of $P,a$ for $B$. In both cases $a_i,R_i,S_i,M-R_i-S_i$ are positive for all sufficiently large $q$. Indeed, on active classes $(a_i,R_i,S_i)/q$ tends to $(1/8,11/20,1/5)$ for both models. The limits of $M/q^2$ are $817/3000$ and $299/1800$, respectively. On the auxiliaries the limits of $(R_i,S_i,M-R_i-S_i)/q^2$ by substitution are
\[
\begin{array}{c|cc}
 & x & y\\ \hline
 A & (23/600,137/600,17/3000) & (31/250,1/250,433/3000)\\
 B & (29/1800,11/1800,259/1800) & (1/25,3/25,11/1800).
\end{array}
\]
Match the remaining truth and prediction slots while forbidding equal classes. Truth slots in class $i$ see $M-S_i$ slots and any two classes together see all $M$. The inequalities suffice by Hall's theorem. Pair the two models' predictions arbitrarily within each true class to obtain the same paid prefix.

\hd{The active classes.}
Omit the positive factor $2/C$. For head $i$ and tail $j$ let $u_k$ count occurrences of class $k$ among the two answers and let $w_k$ count new common hits there. The payoff is
\[
 W_{ij}=\sum_k\left(\frac{a_k+w_k}{P_k+u_k}-\frac{b_k+w_k}{Q_k+u_k}\right).
\]
An active class initially contributes $1/[2(q+4)]$. Its first and second increments are
\[
 H=\frac{3}{2(q+1)(q+4)(q+5)},\qquad
 J=\frac{q-4}{2(q+1)(q+2)(q+5)(q+6)}.
\]
For distinct active $i,j$ this gives $W_{ij}=4/(XY)>0$ and $W_{ii}=4/(XY)+J-H$. Against a uniform active tail every active row has mean
\[
 \frac{4}{XY}+\frac{J-H}{K}
 =-\frac{q^2+28q+82}{(q+2)(q+6)XY}<0.
\]

\hd{The auxiliary classes.}
The initial sum $4/(XY)-2H$ and both active increments are $O(q^{-3})$. For an auxiliary class $k$, let $(\alpha,\beta,P,Q)$ denote the limits of $(a_k/P_k,b_k/Q_k,P_k/q^2,Q_k/q^2)$. An answer in class $k$ with common hit indicator $v$ changes the payoff, after multiplication by $q^2$, by a quantity tending to $(v-\alpha)/P-(v-\beta)/Q$. This limit is unchanged by a previous answer in the same class. The four parameters are $(7/18,22/45,6/5,1)$ for $x$ and $(21/50,21/50,4/5,1)$ for $y$. Thus for any active $i$,
\[
 q^2(W_{xi},W_{yi},W_{ix},W_{iy},W_{xy},W_{yy})
 \longrightarrow
 \left(-\frac1{540},-\frac{21}{200},\frac{89}{540},
 \frac{29}{200},\frac{29}{200}-\frac1{540},\frac8{200}\right).
\]
The first two signs extend the uniform mixture to both auxiliary rows. The last two signs together with $W_{iy}>0$ give the reverse certificate using tail $y$ alone. Finally, omitting any active tail leaves its own row positive on every remaining column. This proves the lower bound for all sufficiently large members of the progression.
\end{proof}
\section{For two classes, solve the stronger problem directly}
\label{app:batchbinary}
\begin{proof}[Proof of Theorem~\ref{th:binary}]
On disagreements set all head truths to $A$'s predictions, and all tail truths to $B$'s. These choices dominate pointwise because changing the truth between the two predictions helps the model gaining a hit in both affected classes. Relabel to give predicted zero totals $p\le q$ and let $\delta=q-p$. With all free agreements correct, let the truth zero count and error counts be $r_0,a_0,b_0$. Put $\Delta=b_0-a_0$. Write $x,y$ for head mistakes on agreements $00,11$ and $u,v$ for tail mistakes. These four counts independently range from zero to $X,Y,U,V_1$ respectively. Set
\[
 R=r_0-x-u+y+v,\quad e=a_0+x+u+y+v,\quad D_p=(p+R)(2N-p-R).
\]
For nonzero denominators $\score(A)=1-Ne/D_p$, and
\[
 g=\frac{N S}{D_pD_q},\qquad
 S=\Delta D_p+\delta e(2R+p+q-2N).
\]
When $\delta=0$ the sign is that of $\Delta$, including the tied singularities. If $\delta=N$ all rows are disagreements and, after relabeling, $p=0,q=N$. In that case $e=R$ and the sign is that of $N-2R=\Delta$ by direct evaluation. Hence take $0<\delta<N$. The endpoint $p=R=0$ gives a strict $A$ win and $\Delta=\delta$ while $q=R=N$ gives a strict $B$ win and $\Delta=-\delta$. Indeed the perfect constant scores $1/2$ and the imperfect model scores less.

In the interior put $f=(2R+p+q-2N)/D_p$. With $z=p+R-N$, the derivative in $R$ has numerator $2(N^2+z^2+\delta z)>0$. Since $e\le\min(p+R,2N-p-R)$ and $|2z+\delta|<N+|z|$, we have $|ef|<1$. Thus $|\Delta|\ge\delta>0$ fixes the sign. In the remaining cases the test is $S\ge1$ for victory or $S\ge0$ for nonloss.

\hd{Case $0\le\Delta<\delta$.}Decreasing $x+u$ preserves success. While $f<0$ it increases $f$ and decreases $e$, and while $f\ge0$ the sign rule is immediate. At $\Delta=0$, $e>0$ since the models cannot both be perfect. Take $x=0,u=U$. As a function of $w=y+v$, $S$ is convex with quadratic coefficient $2\delta-\Delta$. The bad integers form an interval. Some interval $[y,y+V_1]$ avoids them exactly when one of $y=0,Y$ works. Test each minimum at the nearest integer to the vertex clipped to its interval.

\hd{Case $-\delta<\Delta<0$.}Success requires $f>0$, so increasing $y+v$ preserves success. Take $y=Y,v=0$. Now $S$ in $w=x+u$ is concave with quadratic coefficient $-2\delta-\Delta$. Its minimum over $[x,x+U]$ is at the endpoint further from its vertex $\xi$. Choose $x$ nearest to $\xi-U/2$ clipped to $[0,X]$. This maximizes the minimum. Both cases require only a constant number of evaluations and rounded divisions. All intermediate integers have magnitude polynomial in $N$.
\end{proof}

\hd{Implementation.}
Cap the integer inputs $a,b$ at $N$ before the scan. Test both signs. With $h=0$ the test decides whether a strict win is already forced. For the single-tail test exchange the blocks and use nonloss. Scan proposed widths until the first failure or the cap. Each new position changes four-bin histograms in constant work. Each successful width increment and the possible failed increment can be charged to the purchased rows. A single preliminary prediction scan supplies the totals. The companion files \textsf{binary/scan.py} and \textsf{binary/exact.py} implement this constant-workspace scan and a version using $O(N)$ prefix histograms to bisect in $O(1+\log b)$ tests per round, plus processing the answers.
\section{When can classes be optimized separately?}\label{sec:model}
In the static optimization appendices $U$ denotes the free row count and $L(S,\pi)$ a price bound. The block game uses $L,V,U$ only in the context of Eq.~\eqref{eq:guard}. The batch has $N\ge1$ rows and $C\ge2$ possible labels. Let $p_i,q_i$ be the numbers of predictions of class $i$ by models $A,B$ on the whole batch. Write $n_i,a_i,b_i$ for its revealed truth count and the two revealed hit counts. Unread rows of type $j=(A_j,B_j)$ share the same ordered predictions. Let $h_j$ be their number, $U=\sum_j h_j$, and $G$ the number of positive supplies. Every class is a possible truth for every unread row unless we explicitly introduce lists of admissible labels.

An allocation $Z$ has a row $z_i$ per true class. Its entries count items of each type assigned to that class, with $t_i=\sum_j z_{ij}$. Define the unscaled class difference
\[
 f_i(z_i)=\frac{a_i+\sum_{j:A_j=i}z_{ij}}{p_i+n_i+t_i}
          -\frac{b_i+\sum_{j:B_j=i}z_{ij}}{q_i+n_i+t_i}.
\]
Empty denominators give zero. We use the fixed class list. Write $F(Z)=\sum_i f_i(z_i)$, $c(Z)=\sum_i z_i$ and $\eta=2/C$. Let $\B$ contain all integer tables with $0\le z_{ij}\le h_j$. A table represents a common truth exactly when $c(Z)=h$. Consequently
\[
 E=\eta\max_{Z\in\B:\,c(Z)=h}F(Z)
\]
is the largest feasible score of $A$ minus that of $B$. We may announce $B$ precisely if $E<0$. We test the opposite direction by swapping the models.

\subsection{Prices and counts}
At fixed truth counts the denominators are fixed. An exact baseline solves one transportation problem per count vector. To avoid these coupled assignments, let each class choose its own rows and charge $\pi_j$ for each use of type $j$. The available supply contributes a single credit.
\[
 L(S,\pi)=\eta\big[h\cdot\pi+
  \max_{Z\in S}\{F(Z)-c(Z)\cdot\pi\}\big].
\]
Every genuine assignment cancels its charges \citep{geoffrion,guignard}. With $\T=\{Z\in\B:\sum_i t_i=U\}$, define
\begin{align*}
 D&=L(\T,0),& M&=\min_\pi L(\B,\pi),\\
 H&=\min_\pi L(\T,\pi),& J&=\min(D,M).
\end{align*}
Let $P$ restrict $M$ to a scalar price shared by all types and $I=L(\B,0)$. A scalar cancels on $\T$, so
\[
 E\le H\le J\le P\le I .
\]
Given $t_i$, a class takes the highest $t_i$ priced gains with multiplicities, a familiar primitive in F-measure optimization \citep{demb,wang}. To evaluate $D$, combine these class curves by maximizing their sum at total $U$. For $M$ at a proposed price each class can maximize over counts independently. Any verified negative upper bound suffices.

\subsection{A simultaneous price criterion}
The following statement applies more broadly. For each vector $R$ of \emph{full} truth counts, suppose that a class contribution is affine in its allocation with coefficients $v_{ij}(R)$. The coefficients may depend on the predictions and $R$. Their differences within a class must stay unchanged as labels are revealed at that same $R$. Constants can change. We use the native classwise decomposition throughout.

Call a price \emph{uniform} if it is exact after revealing any subset of the unread rows with arbitrary answers, including no revelations. Exactness means that relaxing the type supplies at that price preserves the optimum at each feasible vector of remaining true counts. This definition ranges beyond prefixes of the query order. Ordinary transportation duality lets the price depend on the particular problem. Here we ask for a single vector before the revelations.

\begin{thm}[Two-row test]\label{thm:uniform}
For each two distinct present types $j,k$, put $d_i=v_{ij}(R)-v_{ik}(R)$. Use the units of the class contributions defining the price relaxation. A price is uniform if and only if
\begin{equation}\label{eq:interval}
 \min(d_i,d_l)\le\pi_j-\pi_k\le\max(d_i,d_l)
\end{equation}
for every integer $R\ge n$ totaling $N$ and every distinct $i,l$ with $R_i>n_i$ and $R_l>n_l$.
\end{thm}
\begin{proof}
Keep one item of each type $j,k$. Reveal all others to leave one slot each in classes $i,l$ at $R$. A price outside the interval makes both classes strictly prefer the same item. No common allocation can achieve both maxima.

Conversely, fix any later state and counts. Take an optimal common allocation. If class $i$ could improve its priced row, it could exchange one held item $j$ for $k$ at a strict gain. Indeed, pair the units removed and added by any better row. Their gains sum to a positive number and each single exchange respects the box. Some other class $l$ must hold a $k$. Then $d_i<\pi_j-\pi_k\le d_l$. Exchanging the two items improves the common objective by $d_l-d_i>0$, a contradiction. Every class thus attains its own maximum and prices cancel.
\end{proof}

Each upper inequality is a directed difference constraint. Taking the smallest upper bound per ordered pair gives a graph with a feasible price exactly when there is no negative cycle. Summing around a cycle proves necessity. Shortest distances from an added zero-cost source give feasible prices otherwise.

\hd{Two classes.}
For macro-F1 let $\delta=q_0-p_0$. A uniform price is
\[
 \pi_{01}=\pi_{10}=0,\quad
 \pi_{00}=-\pi_{11}=\frac{\delta}{2(N^2-\delta^2/4)}.
\]
The two preferences between agreement types cross at the same true count. Fixed nonnegative weights on classwise $F_{\beta_i}$ also admit a uniform price. For ordinary binary macro-F1, a direct sign test needs at most two candidate completions per direction after aggregation (Appendix~\ref{sec:two}).

Class weights that depend on truth counts can break uniformity. Take predictions $00,10,10,11$, and weight each F1 by its true frequency. Read the two $10$ rows. For this example the coefficients include the entire weighted F1 contribution, with no outside scaling. For one remaining truth of each class, both marginal differences for $00$ versus $11$ are $1/8$ when the full zero count is one, and $2/15$ when it is two. These observation states require different price differences. The calculation does not exclude prices chosen separately at each state.

In fact, restricting revelations to prefixes of the displayed order changes the conclusion. Set $(\pi_{00},\pi_{10},\pi_{11})=(1/8,0,0)$. At the empty prefix and full zero count $r=1,2,3$, the priced class-zero order is $00\ \ge\ 11\ >\ 10$. Class one prefers $10$ and is indifferent between the two agreements at $r=1$. Hence both classes can attain their maxima together. With a single occupied class the allocation is forced. After observing the first row, only $10$ and $11$ remain and the two classes have opposite weak preferences. Thus this price works for all prefixes even though it fails for arbitrary subsets.

For any prescribed family of observation states, an exact test is still available. At each state and count vector take one optimal transportation table $Z^*$ without prices. Impose
\[
 \pi_j-\pi_k\le v_{ij}(R)-v_{ik}(R)
 \quad\text{if } z^*_{ij}>0,\quad z^*_{ik}<h_k,\quad j\ne k ,
\]
using the remaining supplies. If the relaxation is exact, every row of $Z^*$ attains its own priced maximum because the prices cancel and no row can compensate for another's shortfall. Conversely, the inequalities forbid every profitable unit exchange within a row. Pairing removed and added units as above proves optimality of each row. Thus the constraints suffice even if the family includes only prefixes. Generating their full list can be expensive.

Appendix~\ref{app:restore} gives a separate strict failure for $H$, with the weights evaluated at the counts of each table in $\T$.

\subsection{Which labels would restore exactness?}
For fixed positive weights on $F_{\beta_i}$, with $\beta_i>0$, the coefficient at $R_i>0$ is a positive multiple of
\[
 \frac{[A_j=i]}{p_i+\beta_i^2 R_i}
 -\frac{[B_j=i]}{q_i+\beta_i^2 R_i}.
\]
For each pair of types, the sign of $d_i$ is fixed. Every nonzero magnitude strictly decreases in $R_i$. This follows by taking a single reciprocal, a sum, or a difference with constant numerator over the product of denominators.

\begin{thm}[Conflicts and queries]\label{thm:deletion}
Call two types conflicting if two distinct classes both strictly prefer one of them at positive counts. Zero prices are uniform exactly when no conflict remains. If $C,U\ge3$, any uniform price must be constant on present types. A smallest set of labels to reveal to guarantee zero-price uniformity for every answer can be selected in $O(C+G)$ operations given indexed type counts.
\end{thm}
\begin{proof}
The zero-price criterion follows from~\eqref{eq:interval}. Only $A_j,B_k$ can give $d_i>0$. If two classes give positive differences, assign one extra truth to each and the rest to a third class. The required price difference is at least the smaller positive value. Now give $U-1$ extra truths to that minimizing class and one to the third class. The upper bound is strictly smaller. Reverse the types for two negatives. Without a conflict there are two nonnegative and two nonpositive classes, possibly overlapping. Applying the test to each pair forces equality of prices.

It remains to retain as many unread items as possible without a conflict. Two distinct disagreements must share their first prediction, share their second, or be reversals. Hence a compatible collection of disagreements lies in an incoming star, an outgoing star, or a reversed pair. A diagonal type $(i,i)$ with $p_i=q_i$ is always compatible. Other diagonals must all have the same sign of $q_i-p_i$ and be incident to every retained disagreement. Enumerating the heaviest of these possibilities takes one pass over the types (Appendix~\ref{app:restore}). Revealing a proper subset of a type never removes its conflicts. The complement of a heaviest compatible support is therefore optimal.
\end{proof}

The query objective here is deliberately strong. In the activity example it costs 190 labels to restore exactness at \emph{every} subsequent count, yet 134 labels on the specified order certify the actual winner. Optimizing a structural guarantee can cost more than answering the evaluation question.
\section{Explicit prices and the binary decision rule}\label{sec:two}
For a fixed count $t$ of unread true zeros, start with the weights for assigning each row to class 1 at the prescribed denominators. Take the $t$ largest gains from switching to class 0. Only four prediction pairs occur, so after aggregation this exact baseline costs $O(U+1)$ arithmetic operations across counts. The next price is independent of the observed labels. A single price works for \emph{all} counts, even before any labels have been read.

\begin{thm}[One price for every observation state]\label{thm:binary}
For $C=2$ put $p=p_0$, $q=q_0$, $\delta=q-p$ and
\[
 \lambda=\frac{\delta}{N^2-\delta^2/4},\;
 \pi_{00}=-\pi_{11}=\lambda/2,\; \pi_{01}=\pi_{10}=0 .
\]
Then $L(\T,\pi)=H=E$ for every revealed subset and every assignment of its labels. The equality also holds when all three optimizations are restricted to any given $t\in\{0,\ldots,U\}$.
\end{thm}

\begin{proof}
For $t=0,U$, capacities force a genuine partition, covering all zero denominators. Otherwise write $r=r_0+t$, $a=p+r$, $b=q+r$, $c=2N-a$, $d=2N-b$. At these fixed counts, subtracting prices gives the following net values per unread row, apart from observed constants.
\[
\begin{array}{c|cccc}
  &01&00&11&10\\ \hline
 0&\frac1a&\frac1a-\frac1b-\frac\lambda2&\frac\lambda2&-\frac1b\\[2pt]
 1&-\frac1d&-\frac\lambda2&\frac1c-\frac1d+\frac\lambda2&\frac1c
\end{array}
\]
Relabeling both classes preserves the price rule and lets us assume $\delta\ge0$. Since $a,d\le2N-\delta$,
\[
 \lambda/2=\frac{2\delta}{(2N-\delta)(2N+\delta)}
 <\frac1{2N-\delta}\le\min(1/a,1/d).
\]
Pair 01 ranks first and 10 last for class 0. Class 1 reverses these extremes. For the remaining two pairs, the weight of 00 minus that of 11 is
\[
 \frac{\delta}{ab}-\lambda \quad(i=0),\qquad
 \frac{\delta}{cd}-\lambda \quad(i=1).
\]
Both vanish for $\delta=0$. Otherwise the first decreases and the second increases in $r$. Both vanish at $r=N-(p+q)/2$, even if the crossing lies between integers.

Sort by decreasing class 0 weight, breaking ties by increasing class 1 weight. Giving the first $t$ rows to class 0 and the rest to class 1 achieves both local optima simultaneously. The prices cancel on this partition. Maximizing over $t$ gives the claim.
\end{proof}

The order can change with $t$. The key property is that the two classes always admit opposite orders at the same prices. Appendix~\ref{sec:weighted} extends this result to any fixed nonnegative weighted sum of classwise $F_{\beta_i}$ scores, with possibly different $\beta_i>0$.

\subsection{Testing the sign directly}
For a strict decision we can eliminate the search over counts entirely. The following result uses the equal class weights of macro-F1. It also permits a sensitivity analysis when an upper bound on common mistakes is available.

\begin{prop}\label{prop:sign}
For two classes, after the predictions and observations have been aggregated, testing whether $B$ wins under every completion takes constant arithmetic work and at most two candidate completions. This holds also with a nonnegative integer cap $K$ on erroneous unread agreements.
\end{prop}
\begin{proof}
Assign every unread disagreement to $A$'s prediction. Switching its truth from $B$ to $A$ makes one hit for $A$ and removes a false negative in the other class. Each effect weakly improves $A$'s score and the converse holds for $B$. The cap is unaffected.

Name classes so $\delta=q-p\ge0$. Initially fill the $h$ unread common zeros and $\ell$ common ones correctly. Let $r_*$ be the resulting number of true zeros and $a,b$ the respective error counts. Set $\Delta=b-a$. With $x,y$ mistakes on common zeros and ones, the true zero count and error counts become
\[
 r=r_*-x+y,\qquad e=a+x+y,\qquad e_B=e+\Delta .
\]
Take $K=h+\ell$ when unconstrained. The integer domain is $0\le x\le h$, $0\le y\le\ell$, $x+y\le K$.

Put $D_p=(p+r)(2N-p-r)$. Each class has $e$ false positives and false negatives combined, so $A$ scores $1-Ne/D_p$. This is the Rogot--Goldberg agreement coefficient in Table 2 of \citet{warrens} whenever both factors are positive. When $D_p=0$, one class is absent and the score is $1/2$. Apply the same rule to $B$.

For $\delta=0$ the sign is that of $\Delta$, including a tie at singularities. Otherwise, $D_p-D_q=\delta(2r+p+q-2N)$. At regular points, multiplying the score difference by $D_q/N$ yields
\[
 \Delta+\delta e\,g(r),\qquad
 g(r)=\frac{2r+p+q-2N}{D_p}.
\]
Since $e\le\min(p+r,2N-p-r)$ and the numerator lies strictly between $-(2N-p-r)$ and $p+r$, we have $|e g(r)|<1$. At $p=r=0$, $A$ wins and $\Delta=\delta$. At $q=r=N$, $B$ wins and $\Delta=-\delta$. Thus if $|\Delta|\ge\delta$, $\Delta$ determines the sign without testing a completion.

For $|\Delta|<\delta$ all points are regular. The derivative of $g$ has positive numerator $2(N^2+v^2+\delta v)$ for $v=p+r-N$. Put $L=\min(\ell,K)$. We need only preserve the existence of a nonnegative sign.

If $\Delta\ge0$, replace $x$ by zero at fixed $y$. The count $r$ increases weakly and $e$ decreases weakly. This preserves nonnegativity whether $g$ starts positive or negative. Multiplying the expression by $D_p$ on this edge gives a quadratic in $y$ with leading coefficient $2\delta-\Delta>0$. Test $y=0,L$.

If $\Delta<0$, any nonnegative point has $g>0$. Set $y'=L$ and $x'=\min(x,K-L)$. Both $r$ and $e$ increase weakly. On this edge the cleared quadratic in $x'$ has leading coefficient $-2\delta-\Delta<0$. Test the integer nearest its vertex after clipping to $[0,\min(h,K-L)]$. Either nearest integer suffices in a tie.
\end{proof}

A vertex can matter even without a cap. Observe $(1,0,0)$ twice and $(1,0,1),(1,1,1)$ once each. Leave seven common zeros and one common one unread. All four corners favor $B$, yet $(x,y)=(1,1)$ gives $A$ a lead of $3/760$. The test uses $O(\log(N+1))$-bit integers, including integer division. Reading the initial predictions still costs linear time.

\subsection{A fixed price for weighted class scores}\label{sec:weighted}
The proof uses two facts. Disagreements can be kept at opposite extremes, and the two preferences between agreements can be made to cross together. The latter property extends beyond equal weights.

\begin{prop}\label{prop:weighted}
Replace macro-F1 by $\sum_i w_i F_{\beta_i}$, where $w_i\ge0$ are fixed and $\beta_i>0$ can differ across the two classes. Some fixed price vector still satisfies $L(\T,\pi)=H=E$ for every observation state and every fixed feasible count.
\end{prop}
\begin{proof}
For $N=1$ the zero vector suffices. Otherwise consider the full true zero count $r=1,\ldots,N-1$. Write $(n_0,n_1)=(r,N-r)$. In the contribution of class $i$, the coefficients of hits for $A$ and $B$ are respectively $\alpha_i$ and $-\gamma_i$, where
\[
 \alpha_i=\frac{w_i(1+\beta_i^2)}{p_i+\beta_i^2 n_i},
 \qquad
 \gamma_i=\frac{w_i(1+\beta_i^2)}{q_i+\beta_i^2 n_i}.
\]
Name classes so $p_0\le q_0$. The differences $s_0=\alpha_0-\gamma_0$ and $s_1=\gamma_1-\alpha_1$ are nonnegative. The former decreases weakly with $r$ and the latter increases weakly. Thus
\[
 \theta=\max_r\min\{s_0(r),s_1(r)\}
\]
lies between $s_0$ and $s_1$ at every $r$. Indeed, if $r'$ attains this maximum, then for $r\le r'$ we have $s_0(r)\ge\theta$, and for $r\ge r'$ we have $s_1(r)\ge\theta$.

Let $a=\min_r\alpha_0(r)$ and $b=\min_r\gamma_1(r)$. For each $r$,
\[
 \min(s_0,s_1)\le (r/N)\alpha_0+(1-r/N)\gamma_1\le a+b .
\]
For the last inequality, multiplying by $n_i/N$ makes each coefficient at most its value with $n_i$ replaced by $N$. Choose
\begin{align*}
 \pi_{00}&=\theta,& \pi_{11}&=0,\\
 \pi_{01}&=\min(\theta,a),&\pi_{10}&=\min(\theta,b).
\end{align*}
The net weight differences between 00 and 11 are $s_i-\theta$ for the two classes, hence have opposite weak signs. The inequalities $0\le\theta-\pi_{01}\le b$ and $0\le\theta-\pi_{10}\le a$, together with $\pi_{01}\le a$ and $\pi_{10}\le b$, keep 01 first and 10 last in class 0 and the reverse in class 1. At fixed counts the objective is affine, so the partition argument in Theorem~\ref{thm:binary} applies, including the forced endpoints. The prices use the full range of interior counts and the original predictions. They need no observed labels.
\end{proof}

Binary search finds the crossing or a maximizing endpoint. Support weights that depend on the unknown class counts fall outside the proposition.
\section{Pricing, support and the query rule}\label{app:restore}

\hd{Signs and incompatible types.}
For positive class weights a type $j$ has a positive coefficient at $A_j$ if it is a disagreement or $p_{A_j}<q_{A_j}$. A negative coefficient at $B_j$ is present if it is a disagreement or $p_{B_j}>q_{B_j}$. A diagonal can have only one sign. For an ordered pair $j,k$, two classes strictly prefer $j$ precisely when $j$ has its positive coefficient, $k$ has its negative one and
\[
 A_j\ne A_k,\qquad B_j\ne B_k,\qquad A_j\ne B_k.
\]
Indeed only $A_j,B_k$ could prefer $j$. If those are distinct, a shared first prediction or shared second prediction cancels one benefit or reverses it. Under the three inequalities both comparisons are strict exactly with the indicated signs. A missing class in a particular completion is irrelevant because the two competing classes can each be given one truth.

\hd{Maximizing retained mass.}
Read disagreement pairs as directed edges. Two different edges are compatible exactly when they share a tail, share a head or reverse each other. A reverse pair excludes all other edges. Two edges with one tail and different heads force every additional edge to have that same tail. In fact an edge with a different tail must either be a reversal of one or share both heads, neither of which can satisfy both comparisons. The same proof holds for incoming stars. Two unbalanced diagonals clash precisely when they have opposite signs. An unbalanced diagonal clashes with every edge disjoint from it.

Retain every balanced diagonal. Among unbalanced diagonals let $b_i$ denote the available mass of $(i,i)$, taking zero for a balanced or absent type here. Consider the following possible additional retained masses.
\begin{enumerate}
\item For no edges take the larger of the two diagonal masses aggregated by sign.
\item For a star take the total outgoing or incoming disagreement mass at the center $i$, plus $b_i$.
\item For each unordered pair with an edge take both directions if available and the larger of the two sign totals on its endpoints.
\end{enumerate}
These cases include stars of size one and a single edge with two compatible diagonals. The largest value is attainable and exhaustive. All quantities are obtained from row totals, column totals and reverse-edge lookups. With indexed counts this takes $O(G+C)$ operations. Dense initialization including aggregation costs $O(N+C^2)$. Writing the actual query list takes time proportional to its length given lists of row indices per type. Since the answer values cannot affect a conflict, no policy can guarantee this structural property with fewer queries, even by changing its order after each answer. This claim applies to the property in Theorem~\ref{thm:deletion}.

\hd{Monitoring a given order.}
Keep separate type counts for types with a positive coefficient and types with a negative coefficient, by tail, head and ordered pair. Count ordered conflicts. When $j$ disappears, its outgoing contribution is the number of negative types excluding tail $A_j$ and heads in $\{A_j,B_j\}$. Its incoming contribution uses positive types excluding head $B_j$ and tails in $\{A_j,B_j\}$. Subtract these contributions only when $j$ has the corresponding role. Inclusion--exclusion using two row or column intersections takes constant time. A type still present after a query leaves the count unchanged. Thus after initialization the criterion can be updated in $O(1)$ per revealed label.

\hd{A parameter for computation.}
Let the minimum number of deletions be $k$. One can branch on the $C^k$ hypothetical labels of those rows without buying any of them. At every leaf $D$ is exact. For a prescribed local count, the per-item coefficients assume at most four values, so each class curve takes $O(U+1)$ arithmetic operations after aggregation. A max-sum recursion over the integer total uses $O(C(U+1)^2)$ work per leaf. Taking the largest value is exact. This is useful as a structural bound when the number of rows that prevent separability is small. It does not imply $k$ is small near the first strict stop.

\hd{Checks.}
We compared retained mass with exhaustive selection for all $2^9$ supports and $3^3$ diagonal sign patterns with three classes, using fixed unequal multiplicities. We checked 1,200 further seeded examples with up to ten classes and 14 types. A direct comparison of coefficient signs checked the conflict count after every type removal. Some abstract sign patterns need not arise from predictions. The six original LR--RF inputs give deletion counts 14, 198, 190, 230, 89 and 190 in the order of Table~\ref{tab:exactrounds}. Their disagreement counts are 181, 94, 23, 197, 82 and 329. Neither quantity determines the number of labels needed to certify the winner.

\hd{State-specific failure for frequency weights.}
Use weights equal to the completed class frequencies. Observe triples $000,100,001,101,111$ with multiplicities $105,7,2,7,110$ respectively. Four $00$ rows and one $11$ remain unread. For the ten genuine count allocations let $x$ be the number of unread $00$ rows assigned zero and $y$ the number of unread $11$ rows assigned one. Put $N=236$, $p=111$, $q=125$, $r=113+x-y$, $e=14-x-y$ and $s(r)=(q-p)r/[(p+r)(q+r)]$. Maximizing $(e/N)[s(N-r)-s(r)]$ gives $E=-7/380608646$. Now use equal probabilities for
\[
 \begin{pmatrix}0&1\\3&1\end{pmatrix},
 \qquad
 \begin{pmatrix}4&0\\1&0\end{pmatrix}.
\]
The rows index true classes and columns index $00,11$. Each table respects all boxes and the total. Their mean supplies are correct. Their values using each table's frequencies are $-6507/25869376$ and $39782/158157937$. At every price the maximum dominates their priced average, in which charges cancel. Thus even the optimized $H$ is at least $30847/138693123377536>0$. This uses two different count vectors, in contrast to the four-row conflict.
\section{Enforcing a common labeling}\label{sec:domain}
A failed price test leaves a combinatorial problem. One might expect unrestricted multiclass comparison to be hard because the number of truth-count vectors is $\binom{U+C-1}{C-1}$. The following result uses a different representation.

\begin{thm}[Unrestricted labels]\label{thm:free}
On explicitly listed rows and classes, one can find $E$ and an attaining completion in
\[
 O\big(N+C^2(U+1)^5\big)
\]
arithmetic and table operations, with polynomial bit cost. The algorithm allows $C$ to vary.
\end{thm}

\hd{Why a third label matters.}
A row where the models disagree need never be assigned to $B$'s prediction at a maximum. Changing that answer to $A$'s prediction helps $A$ and hurts $B$ weakly in each affected class. Assigning every disagreement to $A$ can still fail. With observed triples $(A,B,y)=(0,1,0),(0,2,2)$ and one unread prediction $(0,1)$, the three possible gaps in label order are $-1/15,-7/18,-1/18$. The worst truth for $B$ is 2, which neither model predicted.

\hd{A flow representation.}
Group unread rows by $A$'s prediction. In group $i$ write $U_i$ for its size, $G_i$ for agreements and $d_{ij}$ for disagreements with $B$ predicting $j$, with $d_{ii}=0$. An assignment is neutral on a row if both models miss. Let $s_i$ count neutral departures from group $i$ and $r_i$ neutral arrivals to true class $i$. The remaining $U_i-s_i$ items are hits for $A$. At fixed departures, take as many of these hits as possible from disagreements. This reduces shared hits and weakly enlarges the feasible set for neutral assignments. Define
\[
 f_{ij}=(s_i-U_i+d_{ij})_+,\qquad F_j=\sum_i f_{ij}.
\]
These are local counts of excluded assignments, distinct from the scores $f_i$. At most $s_i-f_{ij}$ neutral rows of group $i$ can go to $j\ne i$. To see sufficiency, set aside the shared hits. Each remaining item can fill every destination slot except one. An agreement cannot be a disagreement hit and a disagreement cannot have its second prediction as neutral truth. Two distinct slot types therefore see every remaining item. A matching exists once the individual slot counts meet their bounds. A second flow matches groups to classes.

Write $K=\sum_i s_i=\sum_i r_i$. Because $\sum_j f_{ij}\le s_i$, any two destinations other than $i$ together can accept all its supply. Hence only singleton and pair cuts remain.
\begin{align*}
 S_j&=s_j+r_j+F_j\le K,\\
 P_{jk}&=r_j+r_k+f_{jk}+f_{kj}\le K\qquad(j\ne k).
\end{align*}
For the full truth count $R_i=n_i+U_i-s_i+r_i$ the local contribution is
\[
 V_i=\frac{a_i+U_i-s_i}{p_i+R_i}
 -\frac{b_i+(G_i-s_i)_+}{q_i+R_i}.
\]
The only coupling left in maximizing $\sum_i V_i$ is feasibility. Enforcing all cuts one by one would still require a growing number of counters.

\hd{Why four counters suffice.}
Call $i$ mixed if it receives neutral rows and sends out at least one neutral disagreement. Suppose $(i,b,h)$ is such a disagreement and $(a,c,i)$ is an arrival, writing truth last. If $c\ne h$, swap their truths. All class counts stay fixed, $A$ gains at least one hit, and $B$ gains none. Thus every arrival must have second prediction $h$. Now consider any neutral row with neither prediction equal to $h$. If its truth were $k\ne h$, the arrival property would give $k\ne i$. Reassign the three truths, in order, to $i,k,h$. This again improves the objective at fixed counts. Consequently every such row must go to $h$.

Further exchanges show all mixed classes share that destination and force
\[
 S_h=K,\qquad f_{hj}=0,\qquad r_j f_{jh}=0\quad(\text{all } j).
\]
These restrictions imply all the other cuts. Guessing $h$ now requires just two additive counters, $\sum_i(s_i-r_i)$ and $S_h-\sum_i r_i$, both zero at termination. The remaining tests involve one class at a time.

If no class is mixed, pair cuts follow from singletons. Move the excluded counts to their destination and use loads $L_i=S_i-\sum_j f_{ij}$. They are nonnegative, total $2K$, and checking $L_i\le K$ suffices. Guess the first class where the cumulative load reaches $K$. It is enough to bound the loads before, at and after this pivot by $K$ each. The four counters are total departures, departures minus arrivals, load before the pivot and load at the pivot. For each key keep the largest accumulated score. Future options depend only on the key.

Why does the exponent stop at five? Fixing the truth count fixes $s_i-r_i$. If $s_i>G_i$, nonmixing forces $r_i=0$. On the remaining interval $V_i$ is affine in $s_i$ with slope of sign $p_i-q_i$. Outside the first program, any obstruction to a profitable one-step change would imply a tight singleton that the first program already covers. Breaking score ties in favor of the smallest $K$ thus leaves one endpoint per count. With $C$ pivot guesses and $C$ layers, each of $O((U+1)^4)$ keys has only $U+1$ possible next counts. Appendix~\ref{app:boundary} proves both exchanges, the endpoint reduction and the operation bound. The algorithm establishes polynomial complexity in the listed input. The bound is pseudopolynomial for binary-encoded multiplicities.

At a fixed pivot the counter increments are piecewise affine in the local truth count. Searching along these directions reduces the update to maximizing a sum over a diagonal band. Appendix~\ref{app:range} proves an alternative upper bound
\[
 O\big(N+C(C+g)(U+1)^4\log(U+2)\big),
\]
where $g\le\min\{C(C-1),\sqrt{2CU}\}$ counts distinct positive disagreement multiplicities separately for each first prediction. When $C=O(N)$ this gives $O(N^6\log(N+2))$ operations. The elementary fifth-power algorithm also covers fixed nonnegative weights on classwise $F_\beta$ and intersection over union (Appendix~\ref{app:general-dp}).

\subsection{When some labels are ruled out}
\begin{thm}[Admissible lists]\label{thm:lists}
With a separate list of legal truths for each unread row and $C$ part of the input, deciding $E<0$ is coNP-complete even if both predictions are allowed and either
\begin{enumerate}
\item every unread row is an agreement with two options, or
\item every unread row is a disagreement with three options.
\end{enumerate}
For disagreements with only the two predictions as options, assigning each to $A$ is optimal.
\end{thm}

The reduction uses restricted exact cover \citep{gonzalez}. Every incidence chooses between an element and a triple. A common linear price makes each element prefer exactly two of its three incidences, and each triple prefer either all or none. These preferences can hold simultaneously precisely under an exact cover. The reduction has a strict gap on both sides. In fact, a mixture attains the same positive joint price bound $H$ on both kinds of input (Appendix~\ref{app:lists}). This changes which labels are legal, even though the score and observation process stay fixed. General degree constraints can also encode hard graph problems \citep{general}. Here the local preferences must arise from ordinary macro-F1 counts for two classifiers.

\subsection{An alternative for few classes}
\begin{thm}[Fixed classes]\label{thm:grid}
For fixed $C\ge3$, even with nonempty admissible lists, the exact endpoint and one compressed witness take, after aggregation, $O_C((U+1)^{C-2})$ arithmetic operations on $O_C(\log(N+2))$-bit integers.
\end{thm}

Each feasible count vector admits an optimal allocation on a transportation tree. Fix $C-3$ counts and call the last three $y,x,R-y-x$. The tree flows are affine by the cut formula, so feasible integers on each row $y$ form an interval. On its interior the score is a sum of affine ratios. Clearing denominators in the forward difference gives a bounded-degree polynomial. Its positive runs determine the only candidates needed in that row.

Binary search would introduce a logarithm. Instead we reuse the previous row's sign runs. At each integer column the sign can change only a bounded number of times as $y$ varies. Appendix~\ref{app:grid} converts this observation into a deterministic linear scan for three classes, including ties and singular boundaries. The number of trees depends steeply on $C$. For unrestricted labels, Theorem~\ref{thm:free} gives polynomial dependence on both parameters.
\section{At most four counters for unrestricted labels}
\label{app:boundary}

We give a constructive proof for arbitrary $C\ge2$. Every unread row may take any class. Write $E$ for the maximum macro-F1 difference $A-B$ over completions, with $0/0=0$. Put $u=U+1$. The algorithm below computes $E$ and an attaining assignment in
\[
 O\bigl(N+C^2+C^2(U+1)^5\bigr)
\]
arithmetic and table operations. This bound uses elementary table updates. The argument concerns the explicit batch encoding, with $N$ rows, $U$ unread rows and a listed class set.

\subsection{Local choices and their compatibility}

A disagreement $(i,j)$ need never receive truth $j$ at a maximum. Moving that truth to $i$ gives $A$ a hit and removes a false negative in class $j$, with the reverse effects for $B$. Each change weakly improves the difference, including for an empty class. Truth outside $\{i,j\}$ remains allowed.

Write $p_i,q_i$ for the two prediction counts, and $n_i,a_i,b_i$ for the observed truth count and two observed hit counts in class $i$. In this section $r_i$ will denote an \emph{unobserved} count. Let $d_{ij}$ be the unread multiplicity of $(i,j)$ for $i\ne j$, set $d_{ii}=0$, and let $G_i$ count unread $(i,i)$ rows. Put $D_i=\sum_jd_{ij}$ and $U_i=D_i+G_i$.

For rows with first prediction $i$, let $x_i$ count unread disagreement hits for $A$ and $z_i$ count unread joint hits. All remaining $s_i=U_i-x_i-z_i$ rows must go to classes where neither model hits. Call these assignments neutral and let $r_i$ be the number of neutral arrivals into class $i$. All counts are integers, with $0\le x_i\le D_i$, $0\le z_i\le G_i$ and $0\le r_i\le U$. Define
\begin{align*}
 f_{ij}&=(d_{ij}-x_i)_+,& F_j&=\sum_i f_{ij},\\
 S_j&=s_j+r_j+F_j,&
 P_{jk}&=r_j+r_k+f_{jk}+f_{kj}.
\end{align*}
These local symbols $S_j,P_{jk}$ denote cut loads.

\begin{lemma}\label{lem:boundary-flow}
Local choices admit a common labeling if and only if
\begin{equation}\label{eq:boundary-cuts}
 \sum_i s_i=\sum_i r_i=K,\quad
 S_j\le K,\quad P_{jk}\le K
\end{equation}
for every $j$ and all distinct $j,k$.
\end{lemma}
\begin{proof}
Fix $i$ and remove $z_i$ joint hits. Assign its remaining items to $x_i$ home slots and $y_{ij}$ neutral slots per $j\ne i$, with $\sum_{j\ne i}y_{ij}=s_i$. An agreement forbids only the home type. A disagreement forbids only the type of its second prediction. Any two distinct slot types together see every item. Hence the matching inequalities reduce to $x_i\le D_i$ and $y_{ij}\le U_i-z_i-d_{ij}$ for $j\ne i$. Since $y_{ij}\le s_i$, the latter constraints amount to $y_{ij}\le s_i-f_{ij}$.

Globally, send supplies $s_i$ to demands $r_j$ with these capacities and no self-edges. The cut test for a set $T$ of destinations is
\[
 \sum_{j\in T}r_j\le\sum_i
 \min\left\{s_i,\sum_{j\in T\setminus\{i\}}(s_i-f_{ij})\right\}.
\]
Indeed, each source node can be placed on the cheaper side of the cut. Since $\sum_j f_{ij}\le D_i-x_i\le s_i$ (subtracting $x_i$ from each positive part removes at least $x_i$ in total), two nonself destinations always suffice for the entire supply at $i$. Sets of size at least three give no restriction. For a singleton the right side is $K-s_j-F_j$, and for a pair it is $K-f_{jk}-f_{kj}$. Integer capacities give integral flows in both steps.
\end{proof}

At fixed $s_i,r_i$, increasing $x_i$ at the expense of $z_i$ preserves the number of $A$ hits, reduces the $B$ hits and can only decrease $f_{ij}$. The lemma therefore permits
\[
 z_i=(G_i-s_i)_+,\qquad x_i=U_i-s_i-z_i.
\]
Henceforth each class chooses only $s_i,r_i$ with $0\le s_i\le U_i$ and $0\le r_i\le U-s_i$. The upper bound on $r_i$ follows from $S_i\le K\le U$. With $t_i=n_i+U_i-s_i+r_i$, we have
\begin{align}
 f_{ij}&=(s_i-U_i+d_{ij})_+,\nonumber\\
 V_i&=\frac{a_i+U_i-s_i}{p_i+t_i}
       -\frac{b_i+(G_i-s_i)_+}{q_i+t_i}.
 \label{eq:boundary-value}
\end{align}
The objective is $(2/C)\sum_i V_i$.

\subsection{A target forced by an improving exchange}
\label{app:mixed}

Call assignments using these local choices canonical. Call class $i$ mixed if $r_i>0$ and $s_i>G_i$. These inequalities mean that a neutral row arrives at $i$ and a disagreement from $i$ is assigned a neutral truth. Write a row as $(A,B,\text{truth})$.

\begin{lemma}\label{lem:mixed}
If a maximizing canonical assignment has a mixed class, there is a class $h$ such that
\begin{equation}\label{eq:target}
 S_h=K,\qquad f_{hj}=0,\qquad r_j f_{jh}=0
 \quad\text{for all }j .
\end{equation}
\end{lemma}
\begin{proof}
Let $i$ be mixed, choose a neutral disagreement $u=(i,b,h)$ and an arrival $v=(a,c,i)$. Here $i,b,h$ are distinct and $a,c\ne i$. If $c\ne h$, change the truths of $u,v$ to $i,h$. Truth counts are unchanged, $B$ gains no hit, and $A$ gains at least one. Thus every neutral arrival at $i$ has second prediction $h$. An agreeing arrival, if present, must be $(h,h,i)$. Since the same arrival works for every choice of $u$, all neutral disagreements from $i$ have one target $h$.

Every unread neutral row whose two predictions both differ from $h$ must have truth $h$. Otherwise let $w$ be such a row with truth $k\ne h$. We have $k\ne i$ by the arrival property, and the three rows are distinct. Change the truths of $u,v,w$ to $i,k,h$ respectively. Again all truth counts stay fixed, $A$ gains a hit and $B$ gains none.

For each $j\ne h$, at least $f_{jh}$ rows of type $(j,h)$ must be neutral. Suppose more are neutral. Some disagreement $(j,\ell,j)$ with $\ell\ne h$ must then be a home hit, since fewer than $x_j$ hits use type $(j,h)$. Choose a neutral $(j,h,k)$. Give truth $j$ to $(j,h,k)$ and truth $h$ to $(j,\ell,j)$, and give $u$ truth $i$. If $k=i$, these three changes suffice. Otherwise also give $v$ truth $k$. The chosen neutral $(j,h,k)$ differs from $u$ because its second prediction is $h$. All changed rows are distinct unread rows, truth counts and $B$ hits are preserved, and $A$ gains at least one hit. This contradiction proves equality. Exactly $s_j-f_{jh}$ rows from $j$ therefore go to $h$. Summing gives $r_h=K-s_h-F_h$.

The target $h$ cannot itself be mixed. In that case take a neutral disagreement from $h$ to its target $k$. If $k=i$, the two disagreements form a cycle. Otherwise the row $v=(a,h,i)$ must have $a=k$ by the preceding property for target $k$. This gives a cycle $i\to h\to k\to i$ of neutral disagreements. In either cycle, changing each truth to its first prediction strictly improves the difference at fixed truth counts. Since $r_h>0$, we have $s_h\le G_h$, so all $f_{hj}=0$.

No mixed class $j$ can have a different target $\ell$. Indeed $j\ne h$, and every neutral arrival at $j$ has second prediction $\ell$. Its first prediction must be $h$ by the property for target $h$. Such an arrival would be a neutral disagreement from $h$, already excluded. All mixed classes thus send their neutral disagreements to $h$, so none of these rows has second prediction $h$. This forces $f_{jh}=0$ at each mixed $j$. At a nonmixed $j$ with $r_j>0$ we have $s_j\le G_j$, giving the same conclusion.
\end{proof}

\subsection{Two dynamic programs}

Put $\Delta=\sum_i(s_i-r_i)$ and $R=\sum_i r_i$. Each program requires $\Delta=0$ at the end, so $K=R$ need never be guessed.

\paragraph{Target.}
Guess $h$ and impose the local zero products and zero row in Eq.~\eqref{eq:target}. Accumulate the two additive counters $\Delta,S_h-R$ and require both to vanish. This suffices for feasibility. Indeed, $P_{hi}=r_h+r_i+f_{ih}\le K$ since at most one of $r_i,f_{ih}$ is positive and each is bounded by $K-r_h$. For $i\ne h$,
\[
 S_i\le r_i+K-s_h-(F_h-f_{ih})=P_{hi}.
\]
Here we used $f_{hi}=0$ and $f_{\ell i}\le s_\ell-f_{\ell h}$ for $\ell\notin\{h,i\}$. Any pair outside $h$ has load at most $K-r_h+\sum_{\ell\ne h}(s_\ell-f_{\ell h})=K$.

\paragraph{Pivot.}
By Lemma~\ref{lem:mixed}, it remains to cover a maximum with no mixed class. Impose $r_i(s_i-G_i)_+=0$ locally, so $r_i>0$ implies $f_{ij}=0$ for all $j$. Singleton feasibility now implies every pair cut. If both arrivals are positive, both outgoing $f$ rows vanish. If neither is positive, $P_{ij}\le s_i+s_j$. If just $r_j>0$, $P_{ij}=r_j+f_{ij}\le S_j$.

Set $L_i=S_i-\sum_j f_{ij}$. These loads are nonnegative and sum to $2K$. If $r_i>0$ then $L_i=S_i$. Otherwise $S_i\le K$ already because $F_i\le K-s_i$. Thus $L_i\le K$ for every $i$ is equivalent to all singleton tests. Guess a pivot $h$ in a fixed class order. The four additive counters are
\[
 \Delta,\qquad \sum_i s_i,\qquad
 \sum_{i<h}L_i,\qquad L_h .
\]
Require the total load before $h$, at $h$, and after $h$ to be at most $K$ each, obtaining the last from $2K$ by subtraction. This implies every individual test. Conversely the first pivot at which the cumulative load reaches $K$ works whenever the individual tests hold. If $K=0$ any pivot works. A local option contributes $s_i+r_i-\sum_j f_{ij}$ to its own position and $f_{ij}$ to every position $j$. Prefix sums of each row give constant-time updates.

\paragraph{One pivot option per count.}
Among canonical maxima take one minimizing $K$. If the target program covers it we are done. Otherwise it has no mixed class. Moreover, every class $i$ with $s_i\le G_i$ must satisfy $S_i<K$, since equality would give Eq.~\eqref{eq:target}.

Fix the unread truth count $m=U_i-s_i+r_i$ of a class. If $m<D_i$, we must have $s_i>G_i$, hence $r_i=0$ and $s_i=U_i-m$. Otherwise nonmixing gives
\[
 \max(0,U_i-m)\le s_i\le G_i,\qquad
 r_i=m-U_i+s_i .
\]
The slope of $V_i$ in $s_i$ on this interval has the sign of $p_i-q_i$, by Eq.~\eqref{eq:boundary-value}. For a nondegenerate interval both denominators are positive since $G_i>0$. The following moves show that we need only the upper endpoint for positive slope and the lower endpoint otherwise.

If the slope is positive and $s_i<G_i$, raise $s_i,r_i$ by one. All $f$ entries stay fixed, $K$ increases by one, and the only singleton load to increase is $S_i$, by two. Its strict slack suffices. Indeed $s_i<G_i$ gives $K<U$, so the new local sum is at most $K+1\le U$. If the slope is nonpositive and $s_i$ exceeds its lower endpoint, then $s_i,r_i>0$. Lower them together by one, leaving the $f$ entries fixed. No other singleton $j$ can block this decrease of $K$. Indeed, if $S_j=K$, it must have $s_j>G_j$ and $r_j=0$, whence
\[
  \sum_{\ell\ne j}s_\ell=F_j=\sum_{\ell\ne j} f_{\ell j}.
\]
This forces $s_i=f_{ij}=0$, a contradiction. Both moves preserve nonmixing, so all pair tests still follow. The lower move improves the objective or reduces $K$ at equal objective. Hence the stated endpoint choices are sufficient. When enumerating these candidates for $0\le m\le U$, discard any outside the original local bounds.

\subsection{Recurrence and cost}

For each guess start with value zero at the zero key and all other entries absent. Append one local option per class, updating the counters and adding $V_i$. For each resulting key keep the largest value and a backpointer. The permitted future transitions and terminal tests depend only on the key, so induction gives the exact maximum over accepted choices. Taking the best accepted value over all guesses and scaling by $2/C$ gives $E$. Backtracking followed by the two flows in Lemma~\ref{lem:boundary-flow} recovers a legal completion.

Discard partial keys with $\Delta<-U$, since these cannot reach zero. This bounds every partial arrival sum by $2U$. All counters have magnitude $O(u)$ for $u=U+1$. Prefixes of $f_{ij}$ over $j$ for every $i,s_i$ take $O(C(C+U))$ work. Each of $C$ target guesses has $O(u^2)$ keys per layer and at most $(C+U)u$ options summed over the classes. Each of $C$ pivot guesses has $O(u^4)$ keys per layer and at most $u$ options per class. Thus, including initialization, the number of arithmetic and table operations is
\[
 O\bigl(N+C^2+C^2u^5\bigr).
\]
Unit augmentations on $O(C^2)$ edges with at most $U$ augmentations in each flow stage fit the same bound. Denominators in partial choices are bounded by $3N$. Products over at most $2C$ nonzero denominators give $O(C\log(N+2)+\log(C+2))$-bit partial scores, so bit cost is polynomial for explicitly listed rows. For binary-encoded multiplicities alone this gives only a pseudopolynomial guarantee.
\section{Faster updates by searching rectangles}\label{app:range}

The pivot program in Appendix~\ref{app:boundary} admits a faster arithmetic bound. Put $u=U+1$, let $g_i$ be the number of distinct positive multiplicities among the $d_{ij}$ for fixed $i$, and put $g=\sum_i g_i$ (distinct from the local counts $G_i$). The bound for exact $E$ and one attaining completion is
\[
 O\!\left(N+C^2+C(C+g)u^4\log(2u)\right),
 \qquad g\le\min\{C(C-1),\sqrt{2CU}\}.
\]
Indeed, $g_i(g_i+1)/2\le D_i$ and $\sum_i D_i\le U$. The display follows from the updates below and Cauchy--Schwarz. For $C=O(N)$ this is at most $O(N^6\log(2N))$. The representation still lists the rows explicitly. This is a worst-case bound, with no claim that dense table updates beat sparse enumeration in practice.

\paragraph{Affine segments.}
Fix the guessed pivot and the class $i$ being appended. For the selected option of unread truth count $m$, the pivot rule gives
\[
 s_i=\max\{0,U_i-m,G_i\ind_{\{p_i>q_i\}}\},\qquad
 r_i=m-U_i+s_i .
\]
Reject infeasible local options as before. Split $[0,U]$ at changes of branch of these formulas and of $(G_i-s_i)_+$. Each $f_{ij}=(s_i-U_i+d_{ij})_+$ changes branch at most once, and equal multiplicities give the same split. On each segment the local bounds are linear and nonmixing can be enforced by the branch with $r_i=0$ or the one with $s_i\le G_i$. Thus the surviving integer options are a union of $O(1+g_i)$ intervals. The counter update on each takes the form
\[
 z'=z+c+wm,\qquad c_0=U_i,\qquad w_0=-1,
\]
since the balance changes by $s_i-r_i=U_i-m$. The other coordinates add linear combinations of $s_i,r_i,f_{ij}$ and constants. Their slopes can grow with the number of distinct destinations. The search below does not enumerate the intercepts of a surrounding box in transformed coordinates.

\paragraph{Curvature.}
After isolating $m=0$ if a denominator vanishes, the gain in Eq.~\eqref{eq:boundary-value} has the form
\[
 v(m)=\gamma+\frac{\alpha}{d+m}-\frac{\beta}{e+m}.
\]
The constants $\alpha,\beta$ may be signed. Its second forward difference is
\[
 \frac{2\alpha}{(d+m)(d+m+1)(d+m+2)}
 -\frac{2\beta}{(e+m)(e+m+1)(e+m+2)} .
\]
The ratio of denominator products is monotone because its three positive factors are monotone in the same direction. The second difference thus changes sign at most once. Each interval splits into a constant number of discrete concave or convex subintervals. Short intervals and ties cause no difficulty. Scanning adjacent gain differences suffices, and overlap at an endpoint is harmless under maximization.

\paragraph{Grouping states into lines.}
For a resulting interval $[l,h]$, translate every present predecessor $z$ to $z+c$. Group translated predecessors and candidate output keys by the common identifier
\[
 I(v)=v+w v_0 .
\]
The first coordinate of $I(v)$ is zero. Within a group use $x=-(z+c)_0$ for the translated predecessor and $y=-z'_0$ for the output. Equality of identifiers gives $z'=(z+c)+w(y-x)$, so the required count is exactly $m=y-x$. Enumerate only the original bounded output box, clipping inadmissible balances, and only the present predecessor keys. Sorting by identifier and then by position costs $O(u^4\log(2u))$ per interval, since there are $O(u^4)$ input and output keys in total. Each line has at most $O(u)$ keys on either side, even when the slope is large. Each position in a group names a unique key on its side. A singleton interval can instead use direct translation. For sparse verification, the sorted predecessors also generate all reachable rows by merging the ordered intervals $[x+l,x+h]$ and clipping to the balance window. Distinct rows on distinct lines give distinct keys. This enumerates at most the same order of outputs, since a legal local increment adds $O(u)$ in each coordinate.

\paragraph{Rectangle searches.}
In one group let $A_x$ be the stored predecessor score. For each $y$ we seek the maximum of
\[
 A_x+v(y-x) \qquad (y-h\le x\le y-l).
\]
Index columns by the sorted present $x$'s. A row has one contiguous range of eligible column indices, possibly empty. Build a balanced binary tree on the column indices. Decompose each row range into the maximal contained tree nodes and append the row to each such node, processing rows in increasing order. Each node now represents a full rectangle of eligible entries. For $n$ columns and $q$ rows, the sum of rectangle heights is $O(q\log(2u))$ by the interval decomposition. The sum of widths is $O(n\log(2u))$ because each column has only that many ancestors. Binary searches for the two cutoffs and bookkeeping fit the same bound. No artificial values are used outside the band.

For columns $x_1<x_2$ on a concave interval, the difference between the second and first entries is nondecreasing in $y$. Indeed the change on increasing $y$ by one is the forward difference at $y-x_2$ minus that at $y-x_1$. The predecessor scores cancel from this change. For a convex interval reverse the column order to obtain the same property. Consequently leftmost row maximizers are nondecreasing in every submatrix. The totally monotone matrix search of \citet{smawk} returns these maximizers with work linear in height plus width. Taking the best candidate across all rectangles and intervals for each output, including a predecessor and $m$ for backtracking, therefore costs $O(u^4\log(2u))$ per interval across all groups. Alternatively scan the middle row of each rectangle and recurse above and below, restricting columns to the ranges allowed by its maximizing index. At each depth the column ranges overlap only at their boundaries, giving at most one additional factor $\log(2u)$.

\paragraph{Total cost.}
For each of $C$ guesses the pivot program processes $O(C+g)$ intervals over all classes. Segment preparation can use the prefix sums of Appendix~\ref{app:boundary} and a scan through $m=0,\ldots,U$ per class. The two-counter target program retains its elementary $O(C(C+U)u^3)$ bound, which fits the displayed cost since $C+U\le Cu$. Witness recovery is unchanged. The integral identifiers use $O(\log(C+2)+\log(N+2))$ bits, and score comparisons have the same polynomial bit bound as in the original recurrence.
\section{Other fixed class scores}
\label{app:general-dp}

The elementary algorithm of Appendix~\ref{app:boundary} extends to fixed nonnegative class weights $w_i$ with classwise $F_{\beta_i}$ or intersection over union (IoU). For a prediction count $p$, true count $t$ and hit count $a$, use respectively
\[
 w_i\frac{(1+\lambda_i)a}{p+\lambda_i t},
 \qquad w_i\frac{a}{p+t-a},
 \qquad \lambda_i=\beta_i^2>0 .
\]
Each score sums over classes and uses $0/0=0$. For mean IoU take $w_i=1/C$. Both models use the same weights and parameters, fixed independently of the completion. For rational $w_i,\lambda_i$ the number of arithmetic and table operations remains $O(N+C^2+C^2(U+1)^5)$.

\paragraph{Exchanges and ties.}
Both scores are weakly increasing when a false positive becomes a hit or when a false negative is removed, including a removal leaving the class empty. The reverse changes weakly decrease the score. Thus the removal of $B$-only hits on disagreements still works. At fixed $p,t$, each score is nondecreasing in the hits, so taking as many $A$-only hits as possible at fixed $s_i,r_i$ is still valid. It does not change $K$.

Choose a canonical maximum of least $K$ from the outset. In Lemma~\ref{lem:mixed} each exchange preserves all true counts, weakly improves every hit difference by increasing only $A$ hits, and reduces the number of neutral rows. In particular exchanging a home hit with a neutral row preserves the number of home hits on that pair of rows, while $u$ becomes an additional hit. No exchange produces a $B$-only assignment. Reinstating the canonical choice within each class retains the reduced $K$. Thus even an exchange affecting only zero-weight classes contradicts the choice of maximum. All flow conditions and the target program are unchanged.

\paragraph{Local maxima at a fixed count.}
In the pivot case retain the forced choice for $m<D_i$. For $m\ge D_i$ consider the integer interval
\[
 \max(0,U_i-m)\le s\le G_i,\qquad r=m-U_i+s.
\]
Use the local weighted score difference $v(s)$ at $t=n_i+m$, with hits $A_0-s$ and $B_0-s$, where $A_0=a_i+U_i$ and $B_0=b_i+G_i$. Keep a point $s$ only if $v(s)>v(s-1)$ whenever the left neighbor exists and $v(s)\ge v(s+1)$ whenever the right neighbor exists. Then discard choices violating the original local bounds. Indeed, for a least-$K$ maximum outside the target case, the one-step moves of Appendix~\ref{app:boundary} are feasible whenever the corresponding neighbor exists. In particular, for an upward move $s_i<G_i$ implies $K<U$ and $S_i<K$ implies $s_i+r_i\le U-2$. A tie on the left would reduce $K$. A singleton interval always retains its point. If the interval has two or more points, $G_i>0$ implies $p_i,q_i>0$, so all the local denominators on it are positive. The hit counts on the interval never exceed the corresponding prediction or true counts.

For $F_{\beta_i}$ the difference is affine in $s$, with slope of sign $w_i(p_i-q_i)$, leaving a single endpoint. For IoU put $a=p_i+t-A_0$ and $b=q_i+t-B_0$. The forward difference is
\begin{align*}
 v(s+1)-v(s)={}&\frac{w_i(q_i+t)}{(b+s)(b+s+1)}\\
               &-\frac{w_i(p_i+t)}{(a+s)(a+s+1)} .
\end{align*}
After positive denominators are cleared its sign is that of a polynomial of degree at most two. The strictly positive differences therefore form at most two runs. Only the lower endpoint and the points immediately following such runs can pass the tests. If all differences are zero, only the lower endpoint survives. A direct scan costs $O((C+U)(U+1))$ operations over all classes and counts since $G_i\le U_i$. The pivot program now has at most $3(U+1)$ options per class. The target program still uses all locally admissible choices subject to its zero restrictions.

With at most $b_*$ bits per rational numerator and denominator, each nonzero local fraction has $O(b_*+\log(N+2))$ bits. The exact partial sums have $O(C(b_*+\log(N+2))+\log(C+2))$ bits. This is a polynomial bit bound for explicit inputs. The proof does not cover weights that vary with the unknown true counts or restrictions on individual unread labels.
\section{Proof of Theorem~\ref{thm:lists}}\label{app:lists}
We reduce from restricted exact cover by triples \citep[Theorem A.1]{gonzalez}. The universe has $n$ elements with $3\mid n$, each in exactly three triples. There are $n$ triples by incidence counting. Use classes for each element $e$, each triple $S$, and two additional symbols $K,Z$. Each incidence $e\in S$ contributes one unread row. For a proposed $B$ victory maximize $A-B$ and omit the positive factor $2/C$. Observed records below give predictions followed by the truth.

\begin{center}
\begin{tabular}{llll}
\toprule
Version & Unread row and options & Observations per element & Element value with $t$ home hits\\
\midrule
Agreement & $(e,e),\ \{e,S\}$ & $15(e,K,Z),16(K,e,Z)$ & $f(t)=t/(18+t)-t/(19+t)$\\
Disagreement & $(e,K),\ \{e,K,S\}$ & $544(e,K,Z),(K,e,Z)$ & $f(t)=t/(547+t)$\\
\bottomrule
\end{tabular}
\end{center}

In the second version any assignment to $K$ can be changed to $e$ with a strict improvement. This removes a hit of $B$ in a class where $A$ has none, and increases $f$. With all incidences assigned to their elements or triples, the two special classes contribute zero. For each triple add the observations
\[
 2(S,S,S),\qquad 10(K,S,S),\qquad 10(S,K,Z),\qquad 24(K,S,Z).
\]
The triple has 12 observed truths, 12 and 36 predictions and 2 and 12 hits. If $z$ incidences go to it its value is $g(z)=2/(24+z)-12/(48+z)$. Put
\[
 s=\frac{g(3)-g(0)}3=\frac1{204}-\frac1{324},\qquad
 \epsilon=\frac1{1024}-\frac1{1025}.
\]
Implement a constant offset $-n[f(2)+g(0)+s]+\epsilon$. For each positive unit fraction $1/d$ use a fresh class $w$ and add one $(w,K,w)$ and $d-2$ copies of $(w,K,Z)$. Interchange the predictions for a negative unit fraction. Use $1/6-1/204+1/324$ per element plus $-1/210$ in the first version or two copies of $-1/549$ in the second. The last two fractions implement $\epsilon$. The construction uses linearly many rows and classes.

The next four entries in each row show the only possible priced values.
\begin{center}
\begin{tabular}{lcccc}
\toprule
Argument &0&1&2&3\\
\midrule
Agreement $f(t)-st$ &0&$427/523260$&$109/96390$&$37/35343$\\
Disagreement $f(t)-st$ &0&$7/754596$&$1/83997$&$1/126225$\\
$g(z)-sz$ &$-1/6$&$-202/1225-s$&$-53/325-2s$&$-1/6$\\
\bottomrule
\end{tabular}
\end{center}
Every nonmaximal entry loses more than $2\epsilon$ against its row maximum. The subtracted slopes sum to a constant $3ns$. Restoring it and the offset yields at most $\epsilon$, with equality exactly when each element keeps two incidences and each triple receives either three or zero. This is precisely an exact cover. Without a cover the best value is below $-\epsilon$. In the disagreement construction, even in a yes instance, assigning any unread row to $K$ loses more than $2\epsilon$, since the first correction increases the element contribution by at least $547/(549\cdot550)$. A completion witnessing nonnegative difference is checkable in polynomial bit time. This proves the strict coNP-completeness claims without requiring a convention for ties in the reduction.

\hd{A relaxation insensitive to the cover.}
Index columns by incidences and keep list eligibility, integer boxes and the total $3n$ while relaxing column equality. Each element and each triple can claim at most three slots. Thus the affine majorants in the table still apply. Any usage of $K$ contributes nonpositively and displaces a positive slope. At zero prices the upper bound is at most $2\epsilon/C$. To meet it in expectation, choose $n/3$ triples uniformly and give each all three slots. Independently give every element two of its slots uniformly. Every outcome uses $3n$ slots. Each incidence is claimed once in expectation since its two claim probabilities are $1/3$ and $2/3$. Thus price terms cancel on average and every outcome attains the affine majorants. This proves $H=D=2\epsilon/C$ for both versions irrespective of the existence of a cover.
\section{Integer scans at fixed class count}\label{app:grid}
\hd{Trees and rational functions.}
For prescribed unread truth counts the problem is linear in $Z$. A zero denominator occurs only on a zero-flow row whose corresponding numerator vanishes. We may replace it by one. For $U>0$, use the complete bipartite graph on classes and positive types. Alternating perturbations around a cycle of positive cells preserve margins. At an optimum the slope along the cycle vanishes, so one can eliminate a cell and continue. Join the resulting forest with zero edges to make a tree. Deleting an edge expresses its flow as a signed sum of the margins on one side. Hence all flows are integral, even when some basic entries vanish. A finite number of trees depending only on $C$ need be considered since $G\le C^2$. For $U=0$ compute the score directly.

With nonempty legal lists group rows by the two predictions and the list, giving $G\le C^2(2^C-1)$. Eliminate cycles on positive allowed edges as before. Extend the forest in the complete graph, permitting forbidden edges only as zero-flow connectors. For every forbidden tree edge impose an additional equality setting its affine flow to zero. For fixed $y$ below each such equality leaves the integer interval unchanged, makes it a singleton or empties it. The same scan and operation bound follow. This dependence on $C$ is essential to the argument.

Fix $C-3$ margins, write the others as $y,x,R-y-x$, and check the three boundary edges of the simplex directly in $O_C(R+1)$ work per tree. For each interior row $y$, intersect nonnegativity constraints for the affine tree flows with $1\le x\le R-y-1$. This yields a single integer interval, possibly empty. Put
\[
 W=\prod_\ell D_\ell,\qquad V=\sum_\ell H_\ell\prod_{j\ne\ell}D_j,\qquad
 Q(y,x)=V(y,x+1)W(y,x)-V(y,x)W(y,x+1).
\]
The $H_\ell$ are signed affine numerators and $D_\ell$ are the $2C$ affine denominators with identically vanishing terms treated as above. The objective is $V/W$ up to a positive factor. On feasible interior edges the sign of $Q$ gives the sign of its forward difference. Only four denominators depend on each variable. The degrees of $W,V$ in each are at most four and five respectively, and $Q$ has bounded degree. Define the polynomial on the full square, including infeasible cells, without division or clipping denominators. The lemma below recovers the sign runs without visiting every cell. Only after finding the sign runs do we clip them to feasible edges. Check the left endpoint and the point immediately following each positive run. On intervening nonincreasing edges the maximum is already attained on the left. Flat pieces and singleton intervals require no perturbation.

\hd{A grid lemma.}
For a bivariate polynomial $Q$ of bounded degrees, the runs of $Q(y,x)>0$ for $x=0,\ldots,M$ over any increasing subsequence of integer rows $y=0,\ldots,L$ take $O(M+L+1)$ arithmetic operations, with constants depending on the degrees. A univariate polynomial of degree $d$ has at most $d$ Boolean transitions on a finite ordered grid. To include zeros, subtract a sufficiently small positive constant for this counting argument only. Each transition now brackets a distinct root. A constant polynomial has no transitions.

Process each requested row from the highest forward difference in $x$ down to order zero. Keep the previous row's run lists at all orders. Short grids can be evaluated directly. The top difference is constant in $x$. At each lower order the current higher-order runs partition the row into a bounded number of monotone intervals. To make the intervals disjoint, assign each transition vertex to the interval on its right. The last interval includes the final vertex. On a monotone interval, the current Boolean pattern $s$ is a threshold of known orientation. Test the endpoints to detect constant patterns.

For the other patterns let $o$ be the previous row restricted to this interval. Choose a threshold pattern $b$ with the current orientation closest in Hamming distance to $o$. It suffices to inspect the ends and old run boundaries, since moving the threshold changes the distance at a constant rate within each old run. Then
\[
 |\operatorname{threshold}(b)-\operatorname{threshold}(s)|=
 d_H(b,s)\le d_H(b,o)+d_H(o,s)\le2d_H(o,s).
\]
Walk from the proposed threshold until the true transition is found. The work is $O(1+d_H(o,s))$. The first requested row costs $O(M+1)$. At each fixed column and difference order, the polynomial in $y$ has bounded degree. Thus each column changes sign status a bounded number of times over all requested rows. Summing over disjoint intervals, rows and orders proves the lemma.

Apply it with $M=L=R$. There are $O_C((U+1)^{C-3})$ outer choices. All formal quantities are fixed-degree expressions in $O_C(N+1)$ counts with $O_C(\log(N+2))$-bit integers. This proves Theorem~\ref{thm:grid}. If only strict victory matters, signs of $V$ itself suffice on feasible points. This simpler check gives the same worst-case arithmetic bound and can return a nonnegative witness early.

\hd{Implementation.}
The timed implementation uses unrestricted labels. Its sweep starts each segment with a primal and dual feasible tree. The list extension above relies on the full tree enumeration with zero constraints on forbidden edges. Tree potentials make basic reduced costs zero. Each remaining reduced cost is a signed sum of reciprocals, so clearing positive denominators gives another bounded-degree polynomial. Advance to the first integer where a flow would become negative or a reduced gain positive, retaining ties. At that point solve again with a deterministic anti-cycling pivot rule. For a tree there are a bounded number of such sign components per row. The linear scan stores sign runs per tree and polynomial, accessing rows for each key in increasing order. The version that reorders slices by an upper bound instead uses recursive univariate difference runs and binary search within monotone intervals, adding a logarithm. Both retain all feasible ties.
\section{Experimental protocol and computational checks}\label{app:implementation}

\hd{Exact arithmetic tests.}
The check of Theorem~\ref{thm:free} included 1,819 binary histograms and 9,138 three-class histograms, 200 seeded examples with three through seven classes and three selected stress cases. We evaluated each legal truth assignment directly and checked the dynamic program's recovered truth labels separately. The target branch alone attained the optimum on 21 inputs and the pivot branch alone on one. Both attained it on 11,138 inputs. A separate enumeration of 10,120 prediction histograms included 58,860 undominated canonical mixed assignments at fixed counts. The exchange conditions held in each. For the extensions we checked 1,606 weighted F-score cases against 46,890 completions and 1,666 weighted IoU cases against 82,800. The checks include zero weights.

For Appendix~\ref{app:range} we compared two implementations of the pivot update with direct evaluation. One recursively bisects a full rectangle at its middle row. The other uses a tree of intervals and totally monotone matrix search. Both matched all 282,922 stored scores across 4,010 layers of 224 inputs. The second ran 364,226 rectangle searches, 57,314 with both dimensions larger than one. It also matched direct maximization on 1,000 constructed bands with missing columns, ties and changes in curvature. The checks use exact arithmetic, sparse states and explicit copies of the chosen paths. They test the transitions. We have no end-to-end speed estimate for the high-dimensional bound.

\hd{Three-class control.}
The 52 directions used $1\le U\le3060$. We used aggregated states at the archived first decisive prefix. We rotated algorithm order across three repetitions and compared their within-state median times. Time includes packing, native operations and checking the returned witness in Python with rational arithmetic. Each count below is for one execution per state. All algorithms agreed on values. Screening uses upper bounds that ignore the shared supplies but preserve the total. A feasible matching score closes the bound. Otherwise a remaining slice is processed when its bound can beat the incumbent. The parameter sweep in the table uses univariate sign search. A separate timing run compared this implementation with the linear scan.
\begin{center}
\begin{tabular}{lrrr}
\toprule
Method & Transport calls & Median ms & Sum of state medians, ms\\
\midrule
Enumerate all counts &21,901,198&0.197&1,243.85\\
Parametric sweep &109,924&0.178&93.97\\
Screen then enumerate &3,441,475&0.0205&194.60\\
Screen then sweep &13,104&0.0201&12.95\\
\bottomrule
\end{tabular}
\end{center}
In 41 directions one transport solve reached the bound. The combined method was slower than full enumeration in one direction. Eighteen directions with $U\ge300$ accounted for about 99.6\% of enumeration time. On the same inputs with screening and four rotated repetitions the sums of state medians were 31.17 ms for the linear scan and 12.93 ms for the binary-search variant. These measurements concern three classes with $N\le16{,}384$ in the native implementation. They give no runtime estimate for the high-dimensional dynamic program.

\hd{Inputs.}
We used the UCI data sets \href{https://archive.ics.uci.edu/dataset/158/poker+hand}{Poker Hand}, \href{https://archive.ics.uci.edu/dataset/198/steel+plates+faults}{Steel Plates Faults}, \href{https://archive.ics.uci.edu/dataset/240/human+activity+recognition+using+smartphones}{Human Activity Recognition Using Smartphones (HAR)}, \href{https://archive.ics.uci.edu/dataset/249/first+order+theorem+proving}{First-order Theorem Proving}, \href{https://archive.ics.uci.edu/dataset/697/predict+students+dropout+and+academic+success}{Predict Students' Dropout and Academic Success} and \href{https://archive.ics.uci.edu/dataset/846/accelerometer}{Accelerometer}, with $10,7,6,6,3,3$ classes respectively. We required one active fault indicator for Steel Plates, excluded the subject identifier for HAR, used the supplied six-way heuristic outcome for theorem proving, and used the recorded three-way weight configuration as the target for Accelerometer. The last is a chosen classification task. We pooled source partitions before permutation. In particular, these comparisons do not evaluate subject transfer.

Within each source a permutation with seed 20261218 reserved 512 records for evaluation. Training used the next 2,000 records, or the remaining 1,429 for Steel Plates. A median imputer and standardization were fitted on training data. All three classifiers used these features. Logistic regression had a limit of 3,000 iterations, the random forest used 100 trees and the nearest-neighbor rule used five neighbors. We used scikit-learn 1.7.2. The original six-source study shuffled with seed 20261213. The six sources had been reserved for evaluating the combined adaptive policy after search design on earlier examples. We later reused these same six sources for the new model-pair study. No fresh labels were acquired.

\hd{Activity illustration.}
Using zero-based sorted class codes, the reference completion gives LR minus RF approximately $0.01077$. After the 23 disagreements, keep every common prediction correct except those of class 4, which are assigned truth 0. The gap becomes $-856339625509/584033113404000$. This supplies the opposite outcome using the same revealed answers.

\hd{Batch protection.}
The decision routine carries feasible completions forward, tests simple fills, evaluates price bounds and escalates unresolved cases to a bounded search or count checks. It may suspend. Its pricing search can propose an inexact price, since a direct rational verification of the bound at that price suffices. On the active head of a proposed block the local priced value at any truth count is the constant from observations plus the corresponding number of largest adjusted gains. We scan these counts. For a scalar price one can also take the upper concave hull of each class curve and merge slopes in descending order up to the total. This maximizes the sum of the piecewise-linear envelopes, since each class has decreasing marginal slopes. Any supporting slope at the cutoff is a valid common price, by the supporting-line inequality with equality on all used segments.

For each orientation, start by assigning each tail disagreement to the favored model. Try the common prediction on agreements, a common destination for all agreements, and a variant keeping selected agreements correct according to the current prediction and truth-count denominators. Retain the lowest bound among tested proposals or stop on a valid one. In each local pass, for a group with $m$ hypothetical labels of one class, try moving all, one, or a power of two less than $m$ to each other class. Evaluate the two changed local maxima at the current price. Apply an improving move if found and recompute the bound after each pass. Stop on success, no improvement, or five passes. Search first at capacity minus the allowance, clipped to remaining length, then probe smaller widths by bisection. Successful proofs are sound even if this limited search misses a longer safe block. Failed probes are not impossibility proofs.

\hd{Scope of computation.}
The exact endpoint solver provides a possible fallback for free labels and a reference definition of the stopping time. The timings for the online search do not include a high-dimensional exact solve at every prefix. Offline optimality checks can inspect complete archived paths and hypothetical histories. Their outputs were not made available to the controller.

\subsection{Performance of exact endpoint algorithms}
We verified the two-program algorithm against direct enumeration on 11,160 small instances covering 353,922 assignments. Both the optimum and a reconstructed completion agreed in every case. A three-class example shows why the mixed case matters. Read ten copies of $(2,0,0)$, one of $(1,2,2)$ and 21 of $(1,0,1)$. Leave $(2,2)$ and $(0,1)$ unread. Only the answer $(0,2)$ prevents a strict $B$ win. It gives $1/5418$, while the best nonmixed assignment gives $-2/5031$.

For runtime we used the 26 three-class comparisons among 73 development pairs. At the earliest decisive prefix of each stored order we computed both directions with the same transportation implementation. We varied whether the code skipped count vectors along a tree and whether it ruled out whole slices by a total-count bound. The combined version solved 13,104 transportation problems versus 21,901,198 under full enumeration. Its median paired speedup was $9.30\times$ over 52 directions, with one slowdown. The fastest tested configuration used binary search within slices. Maintaining the sign runs for the linear bound cost more on 50 of the 52 inputs in this timing study.
\section{Schedules fixed before observing any labels}\label{sec:blind}

Fix the predictions, class list, query order and a cap of $b$ labels per delivery. For complete labels $y$, let $\tau(y)$ be the earliest prefix forcing a strict winner. Set $\tau(y)=N$ if there is no such prefix, handling identical predictions separately at zero. Write $T(p)=\min_{y\text{ extending }p}\tau(y)$ for a revealed prefix $p$. A policy with allowance $a\ge0$ must finish by $\tau(y)+a$ on \emph{every} completion. We consider integer $a$.

A predetermined schedule chooses all potential delivery endpoints $0=e_0<e_1<\cdots<e_s=N$ from predictions and any external development data. Gaps are at most $b$. Observed labels can terminate the schedule early. They cannot change its next endpoint conditional on continuing. This permits unequal widths and arbitrary computation. We assume an exact decision at delivery boundaries. For a total policy with a sound but incomplete decision rule, all lower bounds below still apply.

\begin{prop}\label{prop:blind}
Let $S=\{\tau(y):y\text{ is legal}\}$. A predetermined schedule meets the allowance exactly when its endpoints intersect each integer interval
\begin{equation}\label{eq:blindwindow}
[t,\min(t+a,N)],\qquad t\in S.
\end{equation}
One schedule minimizes the delivery count simultaneously on all paths. From endpoint $k$ use the smallest of $k+b$, $N$ and the right ends of the intervals whose left ends exceed $k$.
\end{prop}
\begin{proof}
For a completion with first stop $t$, the first endpoint at least $t$ determines its bill. This proves the criterion. Passing the right end of any as yet unreached interval in one step would miss it. The proposed update therefore makes the largest legal advance, and hits every interval when it first reaches its left end. The update is nondecreasing in $k$. By induction its endpoint after any given number of deliveries is at least as far as that of any competing schedule, until the path stops. This is a characterization given $S$. Computing the full set may itself be difficult.
\end{proof}

\hd{Lower bounds using partial information.}
Fix one realized path with first stop $t_0$. A hypothetical prefix of length $r\le t_0$ forcing a strict winner and a completion tying or reversing it at the common prefix of length $\ell-1$ prove there is some $t\in S\cap[\ell,r]$. The realized path must pay for at least one endpoint in $[\ell,\min(r+a,N)]$. Indeed, the first scheduled endpoint at least $t$ occurs no later than the first at least $t_0$. Also, for each $0\le k<t_0$ there must be a paid endpoint in $[k+1,\min(k+b,N,t_0+a)]$, by capacity and the allowance. Pairwise disjoint intervals in this collection require distinct deliveries. A maximum packing is obtained by selecting the smallest right end, discarding all intervals containing that end and repeating. The selected intervals are disjoint and the selected ends hit every interval, proving optimality for the collection. The collection may omit attainable stops. For randomized plans subject to the guarantee for every random seed, fix the seed throughout.

\hd{A balanced binary separation.}
Let $N=2m$ with $m\ge1$. Use $m$ predictions $(0,1)$ followed by $m$ predictions $(1,0)$. Each model predicts both classes equally often. If $r$ true labels are zero and the two error counts are $u_A,u_B$, then the macro-F1 difference is
\[
 \frac{u_B-u_A}{2}\left(\frac{1}{m+r}+\frac{1}{3m-r}\right).
\]
Thus every answer gives one vote to exactly one classifier and strict certification requires $m+1$ votes for one side. Every $t\in\{m+1,\ldots,2m\}$ is attainable by giving a side $m$ votes among the first $t-1$ and its next vote at $t$. Alternate the winning side of each row for the first $N-2$ answers, then give both remaining votes to $A$. This path has a strict final winner and $\tau=N$.

Take $b=N$. Equation~\eqref{eq:blindwindow} forces at least $\lceil m/(a+1)\rceil$ deliveries on this path since a single endpoint covers at most $a+1$ possible stops. An adaptive policy can use zero allowance. At any unresolved prefix of length $k$ with vote counts $v_A,v_B$, it queries through $T(p)=k+m+1-\max(v_A,v_B)$ because all remaining votes could favor the current leader. On the specified path $\max(v_A,v_B)=\lceil k/2\rceil$ before stopping, so the number $q=N-k$ still unread becomes $\lfloor(q-1)/2\rfloor$. At most $\lceil\log_2 N\rceil$ deliveries suffice. This is an adaptivity gap for the stated pathwise guarantee even in a majority problem embedded in macro-F1. The growing batch cap matters.

\subsection{Transfer checks and prediction-based schedules}\label{sec:transfer}

We reused six collections of 512 predictions per classifier. The original logistic regression (LR) versus random forest (RF) results were known at design time. We locked the new policies and replay protocol before the added runs. For each source we compared LR and RF separately with the stored five-nearest-neighbor classifier (5NN), and kept LR versus RF as an order check. With NumPy's default generator and seeds 172901 through 172904, we used both each permutation and its stable partition putting disagreements first. Our main transfer comparison consists of the 48 disagreement-first paths involving 5NN. These are correlated paths on six sources. We charge separately per path.

The controller received the predictions and class list, followed by copies of only the requested blocks. All arms used the same bidirectional decision routine. With cap $b=32$, the reuse rule retains previous blocking completions and tries the allowed maximum then smaller widths from $16,8,4,2,1$. The local variant also attempts to improve a rejected tail by reallocating labels within a prediction pair. The full method additionally changes the starting tails and width search. For each we evaluated $a=0,3$. A protected method suspends if it cannot justify its next request. The other nine arms use fixed widths $4,8,32$ or one of the six estimated schedules below. Their stopping decisions must remain sound, but their widths need not satisfy either allowance.

\hd{Development data.}
We used 109 earlier strict model comparisons with two first stops each, one per order type. We found no common source by name or known UCI identifier with these six sources. We did not test row-level independence. Write $p,q$ for normalized prediction histograms, $d$ for the disagreement count and $n$ for batch size. Retrieve 24 nearest development comparisons of the same order type in Euclidean distance on
\[
 (2d/n,\ \|p-q\|_1,\ \log_2(C)/3,\ \log_2(n)/8,\
 C(\min_i p_i+\min_i q_i)/2,\ (\max_i p_i+\max_i q_i)/2).
\]
Transfer each stop proportionally to the target length for shuffled orders. For disagreement-first orders, rescale its position within its own segment, either disagreements or agreements. Round to the nearest integer in $[1,n]$. Use mass $0.9$ uniformly over the 24 transferred observations and $0.1$ uniformly over all positions.

\hd{Schedules.}
Let $s_k$ be the resulting probability of a first stop later than $k$. For each delivery cost $\lambda\in\{1/4,1,4\}$ in label units, one policy chooses the best constant width from $1$ to $32$ under this distribution. The other minimizes the same estimated bill over all endpoint sequences by backward recursion,
\[
 V_n=0,\qquad V_k=\min_{k<j\le\min(k+32,n)}\{s_k(j-k+\lambda)+V_j\}.
\]
Each edge is paid exactly if the first stop has not yet occurred. Both schedules are committed before the first answer. Separately, for an actual first stop $t$, a width $w$ with exact decisions uses $\lceil t/w\rceil$ rounds and pays $\min(n,w\lceil t/w\rceil)$ labels. We computed these points for all widths, including an infeasible comparator allowed to choose a different constant width after seeing each path. To minimize total labels under a joint round budget we combined the per-path costs by min-plus convolution.

\begin{table}[ht]
\centering
\caption{Additional orders at zero excess. Entries are sums over 24 paths per row. The first three policies use the same number of labels. The predetermined schedule at $\lambda=1$ can buy excess labels.}
\label{tab:transferorders}
\small
\begin{tabular}{@{}llrrrrrr@{}}
\toprule
Order & Pair & Labels & Reuse rounds & Local rounds & Full rounds & Plan labels & Plan rounds\\
\midrule
Disagreements first & LR--RF  & 3,742 & 420 & 264 & 215 & 3,940 & 170\\
 & LR--5NN & 4,303 & 400 & 259 & 211 & 4,520 & 186\\
 & RF--5NN & 4,282 & 369 & 256 & 206 & 4,430 & 204\\
Shuffled & LR--RF  & 9,434 & 531 & 405 & 358 & 9,754 & 369\\
 & LR--5NN & 9,658 & 533 & 402 & 358 & 9,853 & 364\\
 & RF--5NN & 10,504 & 475 & 427 & 383 & 10,749 & 415\\
\bottomrule
\end{tabular}
\end{table}

\hd{Audit and costs.}
Across 144 paths and 15 arms there were 2,160 final decisions, 10,851 guarded requests with two tails and 696 requests justified by a current blocker alone. We checked the final signs and certificates, the group capacities, each guard's price and the predicted schedules' objectives. The three zero-excess methods established the same first stops. No run paused or returned a wrong decision. Rounds for the full method fell below local adjustment alone on 46 of the 48 main paths and tied on two. We did not seek optimal round counts on these new paths.

\hd{Finding a certificate versus its existence.}
At the 144 first stops under full protection, 43 endpoint proofs used independent classes and 93 used a scalar price. For the eight others we ran a post hoc rational column-generation check. In each case a vector of pair prices gave a strictly negative upper bound and one feasible completion attained it. We verified each price by enumerating all local counts and sorting the reduced gains. Thus pair prices sufficed in all 144 cases, including one where the online code instead checked 21 residual count vectors individually. These results concern the stopping test. The delivery schedules differ in when they request the next labels.

Using macOS on arm64, CPython 3.9.6, NumPy 2.0.2 and SciPy 1.13.1, we ran each path and arm three times in different arm orders. Decisions and request logs agreed. Summed within-path medians include ordering, computation of schedules and certificates, copying answers and logging. They exclude training, library construction, file compression and offline checks. The three zero-excess methods took respectively 0.777, 5.083 and 7.668 seconds on the main paths. Relative to reuse, the full search traded 6.892 extra seconds for 352 fewer deliveries. Comparing just these two policies gives a break-even delay of 19.6 milliseconds per delivery. Local moves improve on both near this crossing. With no compute charge and $\lambda=4$, the predicted nonuniform plan costs 10,229 label units, below the full zero-excess method's 10,253. The full method with $a=3$ costs 10,016. Neither human waiting times nor annotation costs were measured.

\hd{Alternatives at cap 32.} Table~\ref{tab:new} gives the primary transfer totals. Predicted schedules in this table use $\lambda=1$.
\begin{table}[htbp]
\caption{Transfer comparison over 48 paths. Times sum medians of three runs per path. Excess is the largest number of extra labels paid on any one realized path.}\label{tab:new}
\centering\small
\begin{tabular*}{0.85\textwidth}{@{\extracolsep{\fill}}lrrrr@{}}
\toprule
Method & Labels & Rounds & Excess & Sec.\\
\midrule
Reuse tails &8,585&769&0&0.78\\
Local moves &8,585&515&0&5.08\\
Full search &8,585&417&0&7.67\\
Full search, $a=3$ &8,668&337&3&4.25\\
\midrule
Predicted width &9,088&340&28&0.09\\
Predicted plan &8,950&390&24&0.17\\
Fixed 32 &9,344&292&31&0.07\\
\bottomrule
\end{tabular*}
\end{table}
\section{Exact delivery costs on the recorded paths}\label{sec:exactrounds}

We give a retrospective audit of delivery counts. The controller sees two fixed prediction vectors, the class list and the order. Every reference label in that list is possible at every unread position. A tie blocks strict certification. All delivery costs below count irrevocable requests in that order. We compare policies subject to the same excess allowance $a$ on every possible sequence of answers. Only the number of deliveries is minimized. Labels actually paid, computation, and the choice of order are separate quantities.

\subsection{Which positions can be the first stop?}

By Lemma~\ref{lem:mainmove}, the attainable set $S$ is therefore a suffix within the occurrence list of each prediction pair, possibly empty. It takes at most $C^2$ starting indices to encode it. This does not imply that $S$ is an interval in the full order or that finding these indices is efficient.

\hd{Certifying full intervals.}
On the six disagreement-first LR versus RF orders in Table~\ref{tab:exactrounds}, $S$ is exactly $[m,512]\cap\mathbb{Z}$. At the empty prefix we fixed two tails beginning at $m$. Against all labels through $m-1$, one tail keeps the first classifier from losing, and the other does the same for the second. This excludes all earlier strict stops. For each prediction pair occurring from $m$ onward we certified the first such occurrence $t$ by supplying a strict price bound at $t$ and a complete tie or reversal at $t-1$ with the same preceding answers. Lemma~\ref{lem:mainmove} covers the rest. The package expands the 82 supplied pivots and checks all 2,595 resulting positions across the six sources. All these labels are hypothetical. The full attainable sets depend on predictions and order alone.

We searched for disagreement pivots by starting with one classifier's labels and changing disagreements in order or under a seeded permutation, towards the other prediction or a third class. We also perturbed labelings close to a sign change. For agreement pivots we used the first occurrence of each pair after all disagreements and moved this row to the front of the remaining agreements in the search. The intervening labels could then be filled from a blocking completion. The validity check uses the actual order throughout. These searches used the observed stops to focus the initial exploration. The certificates require no assumption about search optimality.

\hd{The optimal predetermined schedule.}
Write $\tau$ for the realized first stop and take $0\le a<b$. With dense $S$ from $m$ onward, Eq.~\eqref{eq:blindwindow} gives a minimum delivery count of
\[
 s+\left\lceil\frac{[\tau-\min(sb,m+a)]_+}{a+1}\right\rceil,
 \qquad s=\lceil m/b\rceil,\quad [x]_+=\max(x,0).
\]
The earliest possible stop requires at least $s$ deliveries. Their maximal useful endpoint is $\min(sb,m+a,N)$. Before reaching $m$, use full batches until the batch crossing $m$, then clip it to this endpoint. After any later endpoint $k<N$, the attainable stop $k+1$ limits the next advance to $a+1$. Always taking this advance, clipped at $N$, satisfies every interval. The schedule may terminate at any paid endpoint once a strict winner is certain. This establishes the formula even when the widths can be unequal and customized to each prediction array before the first answer.

\hd{Why the reporting rule matters.}
Suppose the first two observed triples $(A,B,\text{truth})$ are $(0,1,0)$ and $(1,0,0)$ and the final row is an agreement. The two classifiers already have identical prediction counts and hits. Either last answer preserves equality. With $b=1$, allowing early declarations of a forced tie would take two rounds here, although $\tau=3$. Our comparison requires all policies to continue until a strict verdict or the end.

\subsection{Adaptive budgets and two matching certificates}

Let $p_k$ be the realized prefix of length $k<\tau$, and $T_k=T(p_k)$ the earliest possible first stop among completions. The current prefix is unresolved, hence $k<T_k\le\tau$. By Theorem~\ref{thm:jump} the maximal legal endpoint is $\min(k+b,N,T_k+a)$. For counting deliveries we may clip progress at $\tau$, even when the final paid endpoint exceeds $\tau$.

\begin{prop}\label{prop:invert}
Fix $r\ge\lceil\tau/b\rceil$. The least nonnegative integer allowance for which an adaptive policy can finish this path in at most $r$ deliveries, subject to the universal guarantee, has the following two equivalent expressions.
\begin{align*}
 &\min_{0=k_0<\cdots<k_s=\tau}
       \ \max_{i<s}[k_{i+1}-T_{k_i}]_+,\\
 &\max_{0=q_0\le\cdots\le q_r<\tau}
       \ \min_{i<r:\,q_{i+1}<q_i+b}
          [q_{i+1}+1-T_{q_i}]_+ .
\end{align*}
In the first line $s\le r$ and every step has length at most $b$. All endpoints are integers.
\end{prop}
\begin{proof}
For the first expression, truncate any successful trajectory at $\tau$. Conversely, follow its prescribed steps while the received history agrees and fall back to exact checking with single requests on any deviation. Each issued step is safe for every possible reply. In the second expression the inner set is nonempty since $rb\ge\tau$. The first index with $k_{i+1}>q_{i+1}$ has $k_i\le q_i$ and $q_{i+1}<q_i+b$. Monotonicity of $T$ gives the lower bound. If the least allowance $a_*$ is positive, run the maximal-step policy at $a_*-1$ for $r$ steps. It has yet to finish. Its endpoints form a sequence $q$ attaining the lower bound, since every step shorter than $b$ ends at $T_{q_i}+a_*-1$. For $a_*=0$ nonnegativity suffices.
\end{proof}

\hd{Verification method.}
For every one of the 3,317 prefixes preceding the realized stops across both orders we certified $h_k=\min(k+32,T_k)$. Two fixed tails from $h_k$ block any strict verdict through $h_k-1$ for every possible answer string between $k$ and $h_k-1$. For the opposite inequality the cap or realized stop suffices when $h_k=\min(k+32,\tau)$. Otherwise we give hypothetical labels after $k$ and through $h_k$ that force a strict winner. These labels may differ between prefixes. Only the original observed answers enter the next prefix. A separate endpoint proof and the two tails at $\tau-1$ establish each realized $\tau$.

The checker maximizes each supplied scalar or pair-price bound by scanning all integer local counts, with rational arithmetic or upward rounding of signed hit coefficients to multiples of $10^{-12}$. For two difficult negative claims it retains the correct total, bounds partial choices by dynamic programming, and checks transportation dual row potentials on all 1,139 remaining count vectors. The rounding cannot create a spurious negative certificate. No optimization routine is needed to replay the proofs.

\begin{table}[htbp]
\caption{Exact delivery minima on six recorded disagreement-first paths at $b=32$. The first two numerical columns give the earliest attainable and realized first stops. The last two give labels actually paid by the archived adaptive procedure. Its delivery count matches the adaptive minimum in each cell. These are separate comparisons with separate bills.}
\label{tab:exactrounds}
\centering
\small
\begin{tabular}{lrr rr rr rr}
\toprule
& & & \multicolumn{2}{c}{Predetermined} & \multicolumn{2}{c}{Adaptive} & \multicolumn{2}{c}{Paid labels}\\
Source & $m$ & $\tau$ & $a=0$ & $a=3$ & $a=0$ & $a=3$ & $a=0$ & $a=3$\\
\midrule
Poker Hand & 97 &170 &77&22&9&7&170&170\\
Steel Plates &54&88&36&10&4&4&88&91\\
HAR &15&134&120&30&14&8&134&134\\
Theorem proving &108&179&75&21&8&7&179&181\\
Student &44&169&127&33&14&10&169&171\\
Accelerometer &165&225&66&21&11&8&225&225\\
\midrule
Total & &965&501&137&60&44&965&972\\
\bottomrule
\end{tabular}
\end{table}

\hd{Scope of the minima.}
For $1\le b\le32$ the supplied $h_k$ may replace $T_k$ in both expressions and in the maximal-step rule, since a step of length at most $b$ cannot exceed $32$. This covers all $0\le a<b$, giving $12\sum_{b=1}^{32} b=6{,}336$ path and budget combinations on twelve paths. We also checked both sides of Proposition~\ref{prop:invert} for 1,513 choices of path, cap and round limit, ranging from the capacity floor to the zero-excess minimum. At $b=32$ the six primary paths require a common allowance of at least 13 for adaptive schedules to reach the summed capacity floor of 34 deliveries, and at least 26 for predetermined schedules. Both bounds are attained by the corresponding ideal rules. On the shuffled orders the analogous adaptive floor is 76, attained first at allowance 25. The archived adaptive policy used 102 and 88 deliveries there at allowances zero and three, respectively, matching the minima. The calculations are post hoc. They establish neither optimality of the search heuristic on new inputs nor optimality of the order. The excess allowance controls worst-case overpayment on a whole path. It need not be spent.

\hd{Relaxing the label budget.} Table~\ref{tab:six} includes two unprotected schedules.
\begin{table}[htbp]
\caption{Total requests on six primary paths. The first four rows attain the minimum number of rounds at the specified allowance. Payments refer to the schedules shown. The last two have no imposed allowance.}\label{tab:six}
\centering\small
\begin{tabular*}{0.76\textwidth}{@{\extracolsep{\fill}}lrrr@{}}
\toprule
Policy & Allowance & Labels & Requests\\
\midrule
Predetermined optimum & 0 &965&501\\
Adaptive search & 0 &965&60\\
Predetermined optimum & 3 &973&137\\
Adaptive search & 3 &972&44\\
\midrule
Fixed width 8 & free &992&124\\
Fixed width 32 & free &1,088&34\\
\bottomrule
\end{tabular*}
\end{table}

How much of the gain comes from a weak choice of width? We examined all common fixed widths from 1 to 32 retrospectively, rounding each exact stop up to the next boundary. Width 30 took the same 34 requests as width 32 and paid for 1,020 labels. Under a ceiling of 44 requests, the best common width paid for 1,012. If each source can use its own width chosen \emph{after} observing its stop, only 968 labels suffice in 44 requests. This last comparison has access to future outcomes.
\section{Optimal binary schedules on the archived comparisons}\label{app:binarchive}
The six UCI sources are \href{https://archive.ics.uci.edu/dataset/17/breast+cancer+wisconsin+diagnostic}{Breast Cancer Wisconsin Diagnostic}, \href{https://archive.ics.uci.edu/dataset/161/mammographic+mass}{Mammographic Mass}, \href{https://archive.ics.uci.edu/dataset/264/eeg+eye+state}{EEG Eye State}, \href{https://archive.ics.uci.edu/dataset/94/spambase}{Spambase}, \href{https://archive.ics.uci.edu/dataset/176/blood+transfusion+service+center}{Blood Transfusion} and \href{https://archive.ics.uci.edu/dataset/372/htru2}{HTRU2}. The preparation used a permutation with seed 20261218, taking $\min(512,\lfloor n/2\rfloor)$ test records from $n$ rows and up to 2,000 further rows for fitting. We used training medians and scaling with the same three classifiers as in Appendix~\ref{app:implementation}. The original comparison specified the single and contingent extremes before fitting. Its primary LR--RF paths took 28 rounds and 431 labels in either format. We added the mixed comparison retrospectively.
\hd{Reducing the binary game.}After fixing the disagreement choices, group each block's mistakes by the difference $y-x$ (or $v-u$). For a fixed difference, every opposing choice induces a fixed truth count. The score gap then depends affinely on the sum of mistakes, including the zero-denominator convention. Every interior choice is exactly a convex combination of the two extreme feasible choices with weights independent of the opponent. Retain only these endpoints. There are at most $2(h+1)$ rows and $2(r+1)$ columns. This is a matrix size bound. Solving the resulting game takes additional work.

For each of three model pairs on each source we use a disagreement-first order and 16 unpartitioned permutations (seeds 20261213 through 20261228). The same 306 paths were replayed at caps 8, 32 and 128. All policies pay exactly $\tau$ on each path. At any state, a passing single-tail test proves mixed success, and a failing contingent test proves mixed failure. Where both greedy extremes have identical endpoints, the mixed policy is determined inductively. Only 22 schedules differ between extremes. On these, integer weights and exact fractions certify all 78 otherwise undecided orientation tests, with 65 feasible distributions and 13 strictly positive dual witnesses. Each dual witness is a distribution on heads that defeats every pure tail.

\begin{center}
\begin{tabular}{@{}lrrr@{}}
\toprule
Unrestricted search within each format & Single tail & Mixed & Contingent\\
\midrule
Total rounds over 918 configurations & 16,847 & 16,844 & 16,842\\
Schedules differing from single tail & 0 & 17 & 22\\
Configurations saving a full round & 0 & 3 & 5\\
\bottomrule
\end{tabular}
\end{center}
All three mixed improvements are HTRU2 logistic regression versus five-nearest neighbors at cap 128, with permutation offsets 4, 7 and 15 from seed 20261213. The remaining one-round losses to contingent decisions occur on Spambase and Blood Transfusion. At caps 8 and 32 even the single-tail and contingent schedules coincide throughout. These correlated configurations permit exact finite comparisons and give no population frequency estimate.

\hd{Checks.}Directly evaluating confusion counts verified strict and weak forcing on all 74,612 nonempty aggregated states up to $N=6$, plus 2,000 larger sampled cases. We also checked 900 online paths. A second implementation reconstructed 1,836 archived single-tail and contingent streams, checked 227 boundary tests and evaluated 99,597 opposing agreement-count choices for the mixed certificates. The multiclass graph checks cover 1,627 small instances. For 364 games they reconstruct rational primal and dual distributions and test them against all legal responses.

\hd{Interpretation.}A proof can increase a particular request without removing a future request. Even a strictly larger maximum width need not change the final number of rounds. Theorem~\ref{th:binary} makes the exact contingent policy inexpensive even when its round advantage is small.
\section{Replication of adaptive search on eight new sources}\label{app:replication}
We specified the datasets, comparisons and decision rule locally before
acquiring eight additional collections. We found no match to the earlier
development, pilot or evaluation sources by name, known alias or registry
identifier. These are five UCI datasets and three UCR time series datasets.
The split seed was 20261218. For UCI, a random permutation provided 512
evaluation rows followed by at most 2,000 training rows. For UCR, we sampled
the two partitions separately with the same limits. We kept all eight
datasets and froze the policies before replay. Our primary comparison
used logistic regression (LR) and random forest (RF), putting disagreements
first in a stable partition of permutation 20261213. The request cap was
32. The evaluator received answers only after committing to each batch.

\begin{table}[htbp]
\centering\small
\caption{Requests at zero excess. Labels are shared across the four columns
of policies within each comparison. Plan is the smallest count over all
predetermined boundaries. The last column reports the online search.
A separate lower bound matches it on every row.}
\label{tab:replication-eight}
\begin{tabular*}{\columnwidth}{@{\extracolsep{\fill}}lrrrrr@{}}
\toprule
Source & Labels & Plan & Reuse & Local & Full\\
\midrule
\href{https://archive.ics.uci.edu/dataset/325/dataset+for+sensorless+drive+diagnosis}{Drive} &39&6&6&4&2\\
\href{https://archive.ics.uci.edu/dataset/422/wireless+indoor+localization}{WiFi} &196&189&22&14&11\\
\href{https://archive.ics.uci.edu/dataset/525/crop+mapping+using+fused+optical+radar+data+set}{Crop} &9&3&5&3&3\\
\href{https://archive.ics.uci.edu/dataset/544/estimation+of+obesity+levels+based+on+eating+habits+and+physical+condition}{Obesity} &54&15&8&4&3\\
\href{https://archive.ics.uci.edu/dataset/864/room+occupancy+estimation}{Room} &3&1&2&2&1\\
\href{https://www.timeseriesclassification.com/description.php?Dataset=StarLightCurves}{StarLightCurves} &34&14&6&4&3\\
\href{https://www.timeseriesclassification.com/description.php?Dataset=ElectricDevices}{ElectricDevices} &249&96&17&16&12\\
\href{https://www.timeseriesclassification.com/description.php?Dataset=ECG5000}{ECG5000} &497&486&42&25&19\\
\midrule
Total &1,081&810&108&72&54\\
\bottomrule
\end{tabular*}
\end{table}

At equal payments, full search took fewer rounds than local search on
seven datasets and tied on Crop (Table~\ref{tab:replication-eight}).
The aggregate reduction was 25\%. The two largest gaps to the
predetermined optimum were on ECG5000 and WiFi. Removing both leaves 135
predetermined requests, 33 with local search and 24 with full search.
All eight primary winners were RF. The measurements compare request
counts under fixed predictions and orders. The records within each
dataset can be strongly dependent.

When the allowance rose to three labels per comparison, the best
predetermined schedules required 212 requests. Online search used 45
requests and 1,097 labels. The adaptive minimum was 44. The exception
was ECG5000, where search took 18 requests and a retrospective
construction took 17. Without an excess constraint, fixed width 32
used only 39 requests but paid for 1,248 labels.

We also compared each model with five-nearest-neighbor classification
under four additional permutations. Over the 64 disagreement-first
paths, local and full search paid for the same 10,733 labels and made
950 and 783 requests, respectively. Full search took fewer rounds on
53 paths and tied on 11. Including both orders, three model pairs,
five permutations and 15 methods gave 3,600 runs before timing
repetitions. Two runs suspended at a solver limit on the same shuffled
LR versus nearest-neighbor path on Obesity (seed 20261213). Reuse and local search at zero excess both paused after 384 labels. Full search finished at 388. All 3,598 completed verdicts passed
an independent arithmetic check. Paths reuse models and rows, and
these replays do not measure annotation latency.

\hd{Certificates of the two optima.}
In each primary comparison the first $m$ that could force a winner is certified on both sides. Lemma~\ref{lem:mainmove} expands 108 witnesses to 3,311 distinct (source, position) pairs across the full orders. Of these, 804 lie in the eight intervals $[m,\tau]$. Just 59 witnesses cover every position in those intervals. At zero excess, six additional requests before reaching $m$ on Drive, Obesity and ElectricDevices bring the predetermined total to 810. For ECG5000, excluding a verdict just before $m$ used a 13-leaf partition of the possible answers on one side. This is a retrospective bound. The intervals beyond $\tau$ do not affect the lower bound. Adding dense endpoints after the crossing gives an admissible schedule. For adaptive schedules we applied Eq.~\eqref{eq:progress} at the realized upper bounds on progress. We checked decisive continuations with rational arithmetic. At allowance three the one unmatched online path requires the additional construction in Appendix~\ref{app:ecg}.
\section{Matched tests of the mixed extension}\label{app:last}
We chose eight archives after screening 66 earlier source records. Input preparation and policy design proceeded separately. Source selection, fitting and the scheduling policy were locked locally in stages before evaluating the new policies. The fit used training-only median imputation and scaling, logistic regression, a 100-tree random forest and five-nearest neighbors. Each source contributes 512 evaluation rows. Three UCR collections are simulated. We drew separate train and test permutations with seed 20261218 and used up to 2,000 training examples. We retained the supplied UCR splits, including two short Melbourne records padded after checking the archive's other representations. \href{https://doi.org/10.24432/C5CC9H}{Anuran Calls} (Colonna, Nakamura, Cristo and Gordo, 2015) uses the family label, with the first 512 permuted rows for evaluation and the next 2,000 for fitting. Repeated individuals may occur across splits. A separate refit reproduced 12,288 predictions.

We compared all three model pairs. Within each order, the controller receives only two prediction arrays, the class count and labels already purchased. No winner is supplied. With cap 32 the primary order is a stable disagreement-first partition after a seeded shuffle (20261213), with zero excess. Secondary conditions add allowance three, unpartitioned shuffles and a second seed (172901). Each arm runs on 96 paths at two allowances. Counts are separate bills summed across pairs and orders.

\hd{Five arms.}Full search from Section~\ref{sec:data} is the common starting point. The single-tail extension tests larger widths from a deterministic bank using a dynamic program on head counts. The mixed extension can combine candidates from that very bank using the same head calculation. Two more arms add the same first-request partition to the single and mixed extensions. This partition was developed on the previous ECG5000 case. It tests a one-row extension for an all-disagreement head with at most eight classes. In each orientation it can branch on at most two occurrences of the first pair, under a shared 32-node budget. This is a limited form of conditioning.

\begin{center}
\small
\begin{tabular}{@{}lrrrrr@{}}
\toprule
& & \multicolumn{2}{c}{Zero excess} & \multicolumn{2}{c}{Allowance three}\\
\cmidrule(lr){3-4}\cmidrule(l){5-6}
Source, first seed, disagreements first & Classes & Labels & Rounds & Labels & Rounds\\
\midrule
\href{https://www.timeseriesclassification.com/description.php?Dataset=Symbols}{Symbols} &6&311&15&319&14\\
\href{https://www.timeseriesclassification.com/description.php?Dataset=MelbournePedestrian}{MelbournePedestrian} &10&217&19&226&14\\
\href{https://www.timeseriesclassification.com/description.php?Dataset=CinCECGTorso}{CinCECGTorso} &4&577&24&583&21\\
\href{https://www.timeseriesclassification.com/description.php?Dataset=SwedishLeaf}{SwedishLeaf} &15&454&22&460&19\\
\href{https://archive.ics.uci.edu/dataset/406/anuran+calls+mfccs}{Anuran Calls} &4&534&25&540&20\\
\emph{Five observational sources} &&2,093&105&2,128&88\\
\midrule
\href{https://www.timeseriesclassification.com/description.php?Dataset=CBF}{CBF} &3&170&14&175&9\\
\href{https://www.timeseriesclassification.com/description.php?Dataset=TwoPatterns}{TwoPatterns} &4&465&28&471&21\\
\href{https://www.timeseriesclassification.com/description.php?Dataset=Mallat}{Mallat} &8&228&10&234&8\\
\emph{Three simulated sources} &&863&52&880&38\\
\midrule
\textbf{All 24 comparisons} &&\textbf{2,956}&\textbf{157}&\textbf{3,008}&\textbf{126}\\
\bottomrule
\end{tabular}
\end{center}
\hd{All five arms chose identical endpoints throughout.}This holds on the 24 primary comparisons and all 168 secondary ones. Across both seeds and orders, each arm used 967 rounds and 23,410 labels at zero excess, or 854 rounds and 23,612 labels at allowance three. The latter trades 202 more labels for 113 fewer rounds. The locally recorded primary criterion required sound completed runs, the same labels, fewer total rounds for the mixed extension than the single extension and more sources with decreases than increases. It failed. Changing the allowance relaxes the guarantee.

The 24 primary comparisons ran serially in three timing cycles with rotated policy order. Summed within-path median seconds were 7.194 for the original, 7.246 for the single extension and 7.244 for the mixed extension. The single and mixed partition variants took 7.262 and 7.237 seconds. The runs exclude fitting and human wait time. All other timings involve shared workers. No speed advantage is inferred.
\subsection{Search protocol and numerical safeguards}
\hd{Tail candidates and certification.}Full search establishes an initial feasible width. For a larger trial width, candidate tails start from the opposing model's predictions. Alternatives send agreements to a common class, either throughout or selectively according to the prediction totals. Duplicate count-and-hit states are merged. Both extensions test the same tails, with the same count relaxation. The mixed extension adds count-vector constraints to a small optimization over weights, at most 16 iterations. Floating point only proposes a solution. The decision requires nonnegative integer masses summing to $10^6$ and a nonpositive dynamic-program bound computed by rounding signed contributions upward in units of $10^{-11}$ before weighting. Each orientation is checked separately. The search can miss feasible requests. The full graph LP in Appendix~\ref{app:mixlp} was tested on small problems only.

Across 192 new configurations the mixed extension probed 555 larger widths. A first count-vector check rejected 485, and the remaining 70 searches each found a common adverse count vector before calling an LP solver. Thus neither a successful mixture nor an LP speedup explains these results. The extra checks in the primary mixed arm took about 0.029 seconds summed across within-path medians. This component differs from the end-to-end timing difference.

\hd{Development history.}On eight previously used sources, mixing changed six of 192 schedules relative to the matching single extension. Mixing alone saved no whole round. With first-request branching enabled in both arms, six schedules changed and one saved a round. This was the motivating ECG5000 comparison at allowance three. On that path the first step rose from 14 to 15 under branching. With mixing alone the step $238\to268$ became $238\to270$, still 18 rounds at 500 labels. Combining both changes gave $239\to271$ and 17 rounds at 499 labels, with $\tau=497$. This is an online replay on a development example. Its outcome informed the partition design.

Across development and new sources the audit checked 1,920 stored decisions and 20,174 request steps. All 16 development steps using mixtures, counting both variants, used two components on one side. Each beat every individual candidate in its bank under the same unrounded count test. Three timing cycles supplied one stored decision history plus an instability check. All runs completed without observed differences across cycles. No human annotation process was timed.

\hd{Two retrospective repairs.}
On CBF (RF--5NN, first shuffle), replace widths 14 and two after 288 by a single request for 16. Enumerating 17,640 grouped head assignments per sign covers $3^{15}$ answers. This gives ten rounds at 304 labels. On Anuran Calls (RF--5NN, second shuffle), keep 15 requests through 467, then buy 29, six, one and one to reach 504 in 19 rounds.

\hd{A difficult lower bound.}For Mallat, logistic regression versus five-nearest neighbors, second shuffle, hypothesize two zeros after 276 or one zero after the realized 278. The upper bounds on the second model's advantage are below $-2.18\cdot10^{-5}$ and $-2.46\cdot10^{-4}$ using only the exact sum of remaining class counts and zero prices. These witnesses close the final gap at 13 rounds. These chains, combined with the online schedules or the two repairs, give the matched bounds in Table~\ref{tab:minima}.

\hd{What did the existing search buy?}A separate post hoc replay on the 24 primary paths took 340 rounds reusing completions, 290 using simple initializations, 196 for local repair and 157 for full search, all at 2,956 labels. Full search beats local repair in 19 comparisons and ties in five. Totals improve on all eight sources, from 128 to 105 on the five observational sources and from 68 to 52 on the three simulations.

\subsection{Reproducing the round counts}
The local anonymous supplement runs with \textsf{python3 -B run.py}. For the first eight replication paths in Appendix~\ref{app:replication}, the following counts connect the two optimality certificates. A pivot is a hypothetical first stop that can move to later rows with the same ordered prediction pair. The last four columns compare the full orders with the portion through each realized first stop.
\begin{center}
\begin{tabular}{@{}lrrrrrr@{}}
\toprule
 & & &\multicolumn{2}{c}{Pivots}&\multicolumn{2}{c}{Certified positions}\\
\cmidrule(lr){4-5}\cmidrule(l){6-7}
Source & $m$ & $\tau$ & All & Through $\tau$ & All & Through $\tau$\\
\midrule
Drive &35&39&25&5&478&5\\
WiFi &8&196&6&6&505&189\\
Crop &7&9&10&3&506&3\\
Obesity &41&54&17&9&472&14\\
Room &3&3&2&1&3&1\\
StarLightCurves &21&34&5&2&491&14\\
ElectricDevices &158&249&36&26&355&92\\
ECG5000 &12&497&7&7&501&486\\
\midrule
Total &&1,081&108&59&3,311&804\\
\bottomrule
\end{tabular}
\end{center}
For example, ElectricDevices requires a boundary at every position from 158 through 249 at zero excess. Four earlier requests are unavoidable to reach 158 with cap 32, giving $92+4=96$ rounds. The adaptive schedule used six widths of 32 followed by $31,14,5,3,2,2$. The verifier checks both orientations at every step, the final strict verdict and the progress bound that excludes an eleven-round schedule.

To verify the eight adaptive minima, cut each order at the union of the observed boundaries and the lower-bound chain's positions. Inside each resulting interval only the histogram of prediction pairs and answers matters. Permuting answers among equal pairs within the interval preserves every observed count used by the two certificates. Hypothetical continuations still face the actual order of predictions. Small groups may reveal individual labels, so redistribution needs a separate data review.

For the last eight sources the supplement reconstructs Table~\ref{tab:minima} from all five arms' request widths and a ledger of certified minima. The separate private replay checks those minima against the reference labels and individual witnesses. The anonymous supplement does not rerun training or certify those 192 entries from raw observations.
\clearpage
\section{Where two fixed tails beat every single tail}\label{app:ecg}
For the ECG5000 development example at paid prefix 238, set $A=$ LR and $B=$ RF. The tuples $(p_i,q_i,n_i,a_i,b_i)$ in class order starting at zero are
\[
(305,315,137,134,137),\quad (185,187,83,76,80),\quad (10,6,9,2,1),\quad (11,4,8,4,3),\quad (1,0,1,0,0).
\]
The next 28 rows consist solely of agreements, with 20 of type $00$, seven $11$ and one $33$. The 246 tail rows have 148 agreements on 0, 93 on 1 and five on 2. To check width 32 at $a=3$, we need only protect this head.

\hd{Lower bound against all single tails.}
Fix one of the following six heads. Exponents give multiplicities of true labels within the three groups.
\begin{center}
\begin{tabular}{@{}crrr@{}}
\toprule
Head & $00$ rows & $11$ rows & $33$ row\\
\midrule
1 & $2^{20}$ & $1^4 2^3$ & 2\\
2 & $3^{20}$ & $3^7$ & 1\\
3 & $0^6 1^{14}$ & $1^7$ & 1\\
4 & $2^{10}3^{10}$ & $3^7$ & 2\\
5 & $2^5 3^{15}$ & $3^7$ & 2\\
6 & $0^5 1^{15}$ & $1^7$ & 1\\
\bottomrule
\end{tabular}
\end{center}
Update the paid counts to $n_i',a_i',b_i'$ including this head. For a tail truth count $s_i$ and $m_i$ tail predictions of class $i$, the common hits $x_i$ lie between $\max(0,m_i+s_i-246)$ and $\min(m_i,s_i)$. At fixed count take the lower of the two endpoint contributions
\[
 \frac25\left(\frac{a_i'+x_i}{p_i+n_i'+s_i}-\frac{b_i'+x_i}{q_i+n_i'+s_i}\right).
\]
These choices need not be jointly possible, which only decreases the bound. For each of 30,628 pairs $(s_2,s_3)$ minimize the sum over classes 0, 1 and 4 by a minimum-sum dynamic program at total $246-s_2-s_3$. Maximize this lower bound over the six heads, then minimize over the pair. The bound is $241142843543/2028260931901650>0$ at $(121,125)$. Every tail therefore permits a strict LR win.

\hd{Matching witness and a mixed certificate.}
Let $t_j$ assign truth 2 to all five $22$ rows and $j-5$ other tail rows, and truth 3 to the rest. For $t_{121}$ maximize over the head with the same interval rule, now choosing upper endpoints and requiring total 28. Head 6 attains that upper bound, equal to the preceding lower bound. For an equal mixture of $t_5,t_{246}$ first average the contributions at each common head count, then maximize over head counts. The sign of each joint-hit coefficient depends only on $q_i-p_i$, so each class has a common maximizing subset. Head 4 attains the resulting bound
\[
 -46998905576869/51749549865210600<0 .
\]
This is the worst gap against that mixture. We do not need the optimal mixture. In the reverse direction a tail of all threes gives an upper bound of $-3387089486221/880798127888250$. The jump from 238 to 270 is thus safe. The 17-round schedule uses a different eighth endpoint, 239, and a separately verified jump to 271.

\hd{When a larger step saves a round.}
The following boundaries come from matched replays on this development path. The original full search coincided with the single extension. Each cell gives a cumulative number of paid labels.
\begin{center}
\begin{tabular}{@{}lrrrrrr@{}}
\toprule
Extension & Round 1 & Round 8 & Round 9 & Round 16 & Round 17 & Round 18\\
\midrule
Single &14&238&268&467&491&500\\
Mixed &14&238&270&469&493&500\\
Single with initial partition &15&239&269&468&492&500\\
Mixed with initial partition &15&239&271&475&499&---\\
\bottomrule
\end{tabular}
\end{center}
The first strict stop is 497. The second row gets to 493 by round 17, still four labels short. In the last row the first request changes the prefix for the later mixed proof. It also changes the subsequent trajectory. Round 17 buys positions 476 through 499, which is within the allowance. The separately constructed proof of the 17-round upper bound uses a 13-leaf partition for one sign on the first request. This offline partition and the limited branching in the development controller need not coincide.
\clearpage
\section{A shared agreement can defeat a count relaxation}\label{app:frog}
At prefix 467 on Anuran Calls let $g$ be RF minus 5NN. The known tuples $(p_i,q_i,n_i,a_i,b_i)$ starting at class zero are
\[
 (5,6,4,4,4),\quad(36,34,32,32,32),\quad
 (140,140,125,118,118),\quad(331,332,306,304,305).
\]
The 28-row head has twelve $22$, thirteen $33$ and one each of $11,23,32$. The tail has seven $22$, seven $33$ and one each of $00,11,12$.

\hd{One relaxed response defeats every mixture.}
At counts $(0,26,1,1)$, classes 2 and 3 take $23$ and $32$ respectively. Class 1 takes 26 misses, avoiding $11$ because its common hit has a negative coefficient. No joint assignment can do this. Removing both disagreements leaves only 26 rows, including $11$. The same relaxed action works against every tail. Enumerating all $4^3\binom{10}{3}^2=921{,}600$ grouped tail allocations covering $4^{17}$ labelings gives its minimum gap $26317/4420857600>0$. Averaging preserves this obstruction.

\hd{A deterministic repair.}
Give tail rows $11,22,33$ truth 0, give $12$ truth 2 and $00$ truth 3. The count relaxation reaches exactly the positive value above. Enforcing common rows gives maximum $-864503/11536761600$. Enumerate labels on the three singleton head types and counts on the remaining 25 rows. Class 2 joint hits cancel. Given $t$ class 3 truths among those 25, its joint hits range from $\max(0,t-12)$ to $\min(13,t)$ with fixed coefficient sign. This leaves $4^3\binom{28}{3}=209{,}664$ cases. For the other direction use tail truth 0 on $00$, 2 on $11$, and 1 elsewhere. The same enumeration gives $\min_z g(z,t)=306584255/4011380516088>0$ for this tail. Together these certificates justify the 29-label request.

\begin{prop}[Pricing one row]
At a fixed tail let $B_j$ denote the best total-count relaxation with one marked head row used by exactly $j$ classes. Use full gap units for both scores and prices. A price on that row gives a nonpositive bound exactly when $B_1\le0$ and
\[
             \max_{j\ge2}\frac{B_j}{j-1}\le\pi\le-B_0 ,
\]
omitting absent constraints.
\end{prop}
\begin{proof}
The price adds $(1-j)\pi$, zero on real labelings. Intersect the inequalities $B_j+(1-j)\pi\le0$.
\end{proof}

For the first tail, mark $11$. Combine the best class curves with and without this row, tracking total count and number of uses. At total 28 we obtain
\begin{center}
\begin{tabular}{@{}crr@{}}
\toprule
Uses $j$ & Best unpriced gap $B_j$ & Price adjustment\\
\midrule
0 & $26317/4420857600$ & $\pi$\\
1 & $-864503/11536761600$ & $0$\\
2 & $-135589/849196800$ & $-\pi$\\
3 & $-26461/94355200$ & $-2\pi$\\
4 & $-20796417/33225337600$ & $-3\pi$\\
\bottomrule
\end{tabular}
\end{center}
Only omission gives a positive gap. The price interval is $[-26461/188710400,-26317/4420857600]$. Taking $\pi=-82/10^6$ makes $B_1$ maximal and recovers the exact coupled value. Marking any other single row leaves $B_1>0$ for this tail.

\hd{Incomparability.}
Let $V_D$ use arbitrary mixtures with only the head total enforced and zero prices. Let $U$ enforce every head supply with a single tail. Appendix~\ref{app:ecg} gives $V_D<0<U$. Here $U<0<V_D$. Each example also supplies its reverse-sign blocker.

\begin{thebibliography}{22}
\providecommand{\natexlab}[1]{#1}
\providecommand{\url}[1]{\texttt{#1}}
\expandafter\ifx\csname urlstyle\endcsname\relax
  \providecommand{\doi}[1]{doi: #1}\else
  \providecommand{\doi}{doi: \begingroup \urlstyle{rm}\Url}\fi

\bibitem[Aggarwal et~al.(1987)Aggarwal, Klawe, Moran, Shor, and Wilber]{smawk}
Aggarwal, A., Klawe, M.~M., Moran, S., Shor, P., and Wilber, R.
\newblock Geometric applications of a matrix-searching algorithm.
\newblock \emph{Algorithmica}, 2:\penalty0 195--208, 1987.
\newblock \doi{10.1007/BF01840359}.

\bibitem[Ahmadinejad et~al.(2016)Ahmadinejad, Dehghani, Hajiaghayi, Lucier, Mahini, and Seddighin]{duels}
Ahmadinejad, A., Dehghani, S., Hajiaghayi, M., Lucier, B., Mahini, H., and Seddighin, S.
\newblock From duels to battlefields: Computing equilibria of {Blotto} and other games.
\newblock In \emph{Proceedings of the Thirtieth AAAI Conference on Artificial Intelligence}, pp.\  376--382, 2016.
\newblock \doi{10.1609/aaai.v30i1.10036}.

\bibitem[Behnezhad et~al.(2017)Behnezhad, Dehghani, Derakhshan, Hajiaghayi, and Seddighin]{blotto}
Behnezhad, S., Dehghani, S., Derakhshan, M., Hajiaghayi, M., and Seddighin, S.
\newblock Faster and simpler algorithm for optimal strategies of {Blotto} game.
\newblock In \emph{Proceedings of the Thirty-First AAAI Conference on Artificial Intelligence}, pp.\  369--375, 2017.
\newblock \doi{10.1609/aaai.v31i1.10620}.

\bibitem[Dembczy{\'n}ski et~al.(2011)Dembczy{\'n}ski, Waegeman, Cheng, and H{\"u}llermeier]{demb}
Dembczy{\'n}ski, K., Waegeman, W., Cheng, W., and H{\"u}llermeier, E.
\newblock An exact algorithm for {F}-measure maximization.
\newblock In \emph{Advances in Neural Information Processing Systems}, volume~24, 2011.

\bibitem[Erlebach et~al.(2023)Erlebach, Hoffmann, and de~Lima]{parallel}
Erlebach, T., Hoffmann, M., and de~Lima, M.~S.
\newblock Round-competitive algorithms for uncertainty problems with parallel queries.
\newblock \emph{Algorithmica}, 85:\penalty0 406--443, 2023.
\newblock \doi{10.1007/s00453-022-01035-6}.

\bibitem[Fathony \& Kolter(2020)Fathony and Kolter]{apperf}
Fathony, R. and Kolter, Z.
\newblock {AP-Perf}: Incorporating generic performance metrics in differentiable learning.
\newblock In \emph{Proceedings of the Twenty Third International Conference on Artificial Intelligence and Statistics}, volume 108 of \emph{Proceedings of Machine Learning Research}, pp.\  4130--4140. PMLR, 2020.
\newblock URL \url{https://proceedings.mlr.press/v108/fathony20a.html}.

\bibitem[Fern{\'a}ndez-Barrios et~al.(2026{\natexlab{a}})Fern{\'a}ndez-Barrios, Pastor-L{\'o}pez, Gonz{\'a}lez-Santocildes, and Garc{\'i}a~Bringas]{f1}
Fern{\'a}ndez-Barrios, R., Pastor-L{\'o}pez, I., Gonz{\'a}lez-Santocildes, A., and Garc{\'i}a~Bringas, P.
\newblock When disagreement labels do not identify {F1} rankings.
\newblock \emph{arXiv preprint arXiv:2611.01712v1}, 2026{\natexlab{a}}.

\bibitem[Fern{\'a}ndez-Barrios et~al.(2026{\natexlab{b}})Fern{\'a}ndez-Barrios, Pastor-L{\'o}pez, Gonz{\'a}lez-Santocildes, and Garc{\'i}a~Bringas]{tdc}
Fern{\'a}ndez-Barrios, R., Pastor-L{\'o}pez, I., Gonz{\'a}lez-Santocildes, A., and Garc{\'i}a~Bringas, P.
\newblock Sharp target-domain certificates for quantum-kernel advantage under distribution shift.
\newblock \emph{arXiv preprint arXiv:2610.00080v1}, 2026{\natexlab{b}}.

\bibitem[Geoffrion(1974)]{geoffrion}
Geoffrion, A.~M.
\newblock Lagrangean relaxation for integer programming.
\newblock \emph{Mathematical Programming Study}, 2:\penalty0 82--114, 1974.
\newblock \doi{10.1007/BFb0120690}.

\bibitem[Gonzalez(1985)]{gonzalez}
Gonzalez, T.~F.
\newblock Clustering to minimize the maximum intercluster distance.
\newblock \emph{Theoretical Computer Science}, 38:\penalty0 293--306, 1985.
\newblock \doi{10.1016/0304-3975(85)90224-5}.

\bibitem[Guignard(2003)]{guignard}
Guignard, M.
\newblock Lagrangean relaxation.
\newblock \emph{TOP}, 11\penalty0 (2):\penalty0 151--200, 2003.
\newblock \doi{10.1007/BF02579036}.

\bibitem[Kawase \& Sumita(2024)Kawase and Sumita]{randrobust}
Kawase, Y. and Sumita, H.
\newblock Randomized strategies for robust combinatorial optimization with approximate separation.
\newblock \emph{Algorithmica}, 86:\penalty0 566--584, 2024.
\newblock \doi{10.1007/s00453-023-01175-3}.

\bibitem[Kayal et~al.(2026)Kayal, Laplante, Larroque, Pr{\=u}sis, and Vihrovs]{kayal}
Kayal, C., Laplante, S., Larroque, {\'E}., Pr{\=u}sis, K., and Vihrovs, J.
\newblock Certification complexity of {Boolean} functions.
\newblock \emph{arXiv preprint arXiv:2609.26757v1}, 2026.

\bibitem[Kossen et~al.(2021)Kossen, Farquhar, Gal, and Rainforth]{kossen}
Kossen, J., Farquhar, S., Gal, Y., and Rainforth, T.
\newblock Active testing: Sample-efficient model evaluation.
\newblock In \emph{Proceedings of the 38th International Conference on Machine Learning}, volume 139 of \emph{Proceedings of Machine Learning Research}, pp.\  5753--5763. PMLR, 2021.

\bibitem[Kuboyama(2026)]{kuboyama}
Kuboyama, T.
\newblock How many labels does model choice need? {Certificates} and budgets for selective prediction.
\newblock \emph{arXiv preprint arXiv:2609.18622v1}, 2026.

\bibitem[Marx et~al.(2021)Marx, Sankar, and Schepper]{general}
Marx, D., Sankar, G.~S., and Schepper, P.
\newblock Degrees and gaps: Tight complexity results of general factor problems parameterized by treewidth and cutwidth.
\newblock In \emph{48th International Colloquium on Automata, Languages, and Programming}, pp.\  95:1--95:20, 2021.
\newblock \doi{10.4230/LIPIcs.ICALP.2021.95}.

\bibitem[Okanovic et~al.(2025)Okanovic, Kirsch, Kasper, Hoefler, Krause, and G{\"u}rel]{okanovic}
Okanovic, P., Kirsch, A., Kasper, J., Hoefler, T., Krause, A., and G{\"u}rel, N.~M.
\newblock All models are wrong, some are useful: Model selection with limited labels.
\newblock In \emph{Proceedings of the 28th International Conference on Artificial Intelligence and Statistics}, volume 258 of \emph{Proceedings of Machine Learning Research}, pp.\  2035--2043. PMLR, 2025.

\bibitem[Opitz \& Burst(2019)Opitz and Burst]{opitz}
Opitz, J. and Burst, S.
\newblock Macro {F1} and macro {F1}.
\newblock \emph{arXiv preprint arXiv:1911.03347}, 2019.

\bibitem[Subramanyam et~al.(2020)Subramanyam, Gounaris, and Wiesemann]{kadapt}
Subramanyam, A., Gounaris, C.~E., and Wiesemann, W.
\newblock {K}-adaptability in two-stage mixed-integer robust optimization.
\newblock \emph{Mathematical Programming Computation}, 12:\penalty0 193--224, 2020.
\newblock \doi{10.1007/s12532-019-00174-2}.
\newblock See also arXiv:1706.07097v2, Appendix B, Proposition B.4.

\bibitem[Tan et~al.(2025)Tan, Xu, and Nagarajan]{tan}
Tan, R., Xu, A., and Nagarajan, V.
\newblock A general framework for sequential batch-testing.
\newblock \emph{Operations Research Letters}, 63:\penalty0 107348, 2025.

\bibitem[Wang et~al.(2015)Wang, Xing, Asif, and Ziebart]{wang}
Wang, H., Xing, W., Asif, K., and Ziebart, B.~D.
\newblock Adversarial prediction games for multivariate losses.
\newblock In \emph{Advances in Neural Information Processing Systems}, volume~28, 2015.

\bibitem[Warrens(2008)]{warrens}
Warrens, M.~J.
\newblock On similarity coefficients for {$2\times2$} tables and correction for chance.
\newblock \emph{Psychometrika}, 73:\penalty0 487--502, 2008.
\newblock \doi{10.1007/s11336-008-9059-y}.

\end{thebibliography}
\end{document}